\documentclass[a4paper,twocolumn,11pt,unpublished]{quantumarticle}
\pdfoutput=1
\usepackage[utf8]{inputenc}
\usepackage[english]{babel}
\usepackage[T1]{fontenc}
\usepackage{amsmath,amssymb,amsthm,mathtools}
\usepackage{braket}
\usepackage{graphicx}
\usepackage{booktabs}
\usepackage{xcolor}
\usepackage{hyperref}
\usepackage{comment}
\usepackage{enumitem}

\newtheorem{theorem}{Theorem}[section]
\newtheorem{lemma}[theorem]{Lemma}
\newtheorem{proposition}[theorem]{Proposition}
\newtheorem{corollary}[theorem]{Corollary}
\newtheorem{fact}[theorem]{Fact}
\theoremstyle{definition}
\newtheorem{definition}[theorem]{Definition}
\newtheorem{remark}[theorem]{Remark}

\newcommand{\norm}[1]{\left\lVert #1 \right\rVert}
\newcommand{\abs}[1]{\left\lvert #1 \right\rvert}
\newcommand{\Lam}{\Lambda_S}
\newcommand{\dth}{\delta_\theta}
\newcommand{\dsym}{\delta_{\rm sym}}
\DeclareMathOperator{\spec}{spec}
\DeclareMathOperator{\tr}{tr}
\DeclareMathOperator{\diag}{diag}
\DeclareMathOperator{\sgn}{sign}
\newcommand{\R}{\mathbb{R}}
\newcommand{\Z}{\mathbb{Z}}
\newcommand{\eps}{\varepsilon}
\newcommand{\Qc}{\mathcal Q}
\newcommand{\Lc}{\mathcal L}

\begin{document}

\title{Eigenphase geometry and the query cost of block-encoded matrix functions}

\author{X. Gutiérrez}
\affiliation{Department of Applied Physics, University of the Basque Country EHU, 48013 Bilbao, Spain}
\affiliation{EHU Quantum Center, University of the Basque Country EHU, Apartado 644, 48080 Bilbao, Spain}
\author{L. Urquijo}
\affiliation{EHU Quantum Center, University of the Basque Country EHU, Apartado 644, 48080 Bilbao, Spain}
\affiliation{Department of Physical Chemistry, University of the Basque Country EHU, Apartado 644, 48080 Bilbao, Spain}
\author{M. Sanz}
\affiliation{EHU Quantum Center, University of the Basque Country EHU, Apartado 644, 48080 Bilbao, Spain}
\affiliation{Department of Physical Chemistry, University of the Basque Country EHU, Apartado 644, 48080 Bilbao, Spain}
\affiliation{Basque Center for Applied Mathematics (BCAM), Alameda de Mazarredo 14, 48009 Bilbao, Spain}
\affiliation{IKERBASQUE, Basque Foundation for Science, Plaza Euskadi 5, 48009, Bilbao, Spain}

\begin{abstract}
Quantum signal processing (QSP) and quantum singular value transformation (QSVT) have emerged as a unifying framework for quantum algorithm design, by connecting it with approximation theory. They implement a polynomial $p(A)$ of an
operator $A$ from its block-encoding, at a query cost set by the degree of $p$. We consider operators that satisfy a polynomial
identity $p(A)=0$, so that their spectrum lies in a known set $S$ of $d$ points,
the roots of $p$. Every function of $A$ is then a polynomial of degree
$d-1$ in $A$, which these methods implement with $O(d\Lambda)$ queries, where
$\Lambda$ is the Lebesgue constant of $S$: nearly optimal for Chebyshev nodes,
exponentially large for equispaced ones. Higher degree allows
polynomials bounded by one, at lower cost. We construct
positive-kernel approximants with controlled error, and exact interpolants from
super-resolution dual certificates. Matching upper and lower bounds show
that the query cost is $\Theta(1/\delta)$, where $\delta$ is the minimal
separation of the encoded eigenphases: it is set by eigenphase geometry, not by
algebraic degree. Since these phases depend on the
encoding, so does the cost; we illustrate this with the all-to-all XY model on the Johnson graph, for which we
give two encodings with query costs $\Theta(n^2)$ and $\Theta(n)$. We apply
this framework to Hamiltonian simulation, where black-box methods need
$\Omega(t)$ queries: for a Hamiltonian $H_0$ with known eigenphase separation
our constructions give a cost independent of $t$, so
that $H_0$ is fast-forwarded for all times whenever $1/\delta$ is polynomial in
the number $n$ of qubits. These methods are robust to
perturbations: for $H=H_0+\eta V$ the polynomial built for $H_0$ approximates
$e^{-itH}$ within $\eps$ for times up to order $\eps/\eta$. Finally, we show that the invariants deciding fast-forwarding are recovered
from the Chebyshev moments of the Hamiltonian, which makes the decision
classical and polynomial in the number of qubits for Hamiltonians in the
Bose--Mesner algebra of a distance-regular graph.
\end{abstract}
\section{Introduction}\label{sec:intro}

Implementing functions of operators is the common primitive behind quantum
simulation and many other quantum algorithms. Quantum signal processing,
qubitisation and the quantum singular value transformation (QSVT)
\cite{LC17,LC19,GSLW19} have become the standard way to implement a function
$f(A)$ of an operator that is accessed through a block-encoding. Their cost is,
up to a small constant, the degree of a polynomial that is bounded by one on
$[-1,1]$ and approximates $f$ on the rescaled spectrum. For Hamiltonian simulation for a time $t$ to accuracy $\eps$ this gives $O(\alpha t+\log\frac1\eps)$ queries, where $\alpha$ is the subnormalisation of the block-encoding, and considerable effort has gone into reducing $\alpha$:
through the one-norm of a linear combination of unitaries
\cite{CW12,BCCKS15,Babbush18,Lee21}, through symmetry shifts
\cite{Loaiza23,LI23}, or through the degree of a sparse-access encoding
\cite{GSLW19,Szegedy04}. However, a single operator $A$ admits infinitely many
block-encodings. They differ in $\alpha$, in a shift $A\mapsto A-cI$, in how
they are compiled, and even in the oracle through which $A$ enters, which may be
a walk operator or the evolution $e^{-i\tau A}$. The standard accounting sees
only $\alpha$, and only linearly.

For generic Hamiltonians the linear scaling in $t$ cannot be avoided: in
black-box models $\Omega(t)$ queries are necessary in the worst case
\cite{BACS07,AA17}, and optimal algorithms reach $O(t+\log\tfrac1\eps)$
\cite{LC17,GSLW19}. A family of Hamiltonians is called \emph{fast-forwardable}
when $e^{-itH}$ can be implemented at a cost sublinear in $t$. The known
examples, such as commuting local, quadratic fermionic and
permutation-invariant Hamiltonians, are diagonalised by efficient circuits
\cite{AA17,GSS21}. They are defined by \emph{exact algebraic} conditions, which
single out a fragile, measure-zero set that generic perturbations destroy. In
this regard, two observations motivate a different viewpoint. First, physics is
done at \emph{finite time}: we rarely need $e^{-itH}$ for exponentially large
$t$, but we do need it accurately over the window in which the dynamics of
interest unfolds. Second, the Hamiltonians of interest are often weak
perturbations of solvable ones, and the methods developed for exactly
fast-forwardable Hamiltonians can be applied to them up to a controlled error.

In this article we show that, for operators whose spectrum lies in a known
finite set, the standard accounting misses the quantity that actually fixes the
query cost of matrix functions: the minimal separation of the \emph{encoded}
eigenphases. We develop the theory for a general function $f$ on the spectrum,
and consider the particular case of Hamiltonian simulation for all $t$, i.e.\
fast-forwarding \cite{BACS07,AA17}. We give two alternative constructions: an
interpolant of minimal degree, and bounded polynomials of higher degree, either
approximants built from a positive kernel or exact interpolants built from dual
certificates; we also prove a matching lower bound. The algebraic degree $d-1$
of the annihilating polynomial turns out to be a shortcut whose price is the
Lebesgue constant $\Lambda$ of the encoded spectrum. As a consequence, the same
operator can be cheap or expensive to simulate depending on how it is encoded.

Our starting point is a purely \emph{spectral} mechanism for fast-forwarding,
which we formulate as two hypotheses. 
\medskip\noindent
\textbf{(H1)} If $p(H)=0$ for a polynomial $p$ of degree $d$, the evolution
reduces to a polynomial in $H$ of degree at most $d-1$.\\
\textbf{(H2)} This is not sufficient: the reduced polynomial must also be
implementable, e.g.\ from a block-encoding of $H$, with a success probability
that does not decay exponentially with the number of qubits.

Writing $S=\{\lambda_1<\dots<\lambda_d\}\subset[-1,1]$ for the real
root set of $p$, so that $\spec(H)\subseteq S$, we find that (H1) holds in a
stronger form: $f(H)=I_S[f](H)$ exactly for every $f$, where $I_S[f]$ is the
Lagrange interpolant of $f$ on $S$ (Lemma~\ref{lem:reduction}), so no
truncation error survives. (H2) holds for the degree-$(d-1)$ reduction, whose
implementability is governed by the bound
$\norm{I_S[f]}_\infty\le\Lam\max_S|f|$, where $\Lam$ is the Lebesgue constant of
$S$ (Theorem~\ref{thm:min}). For equispaced roots the reduced polynomial
$q_{t_\star}=I_S[e^{-it_\star x}]$ at the resonant time $t_\star$ has an
exponentially large sup norm (Proposition~\ref{prop:equi}), and the same holds
for every polynomial of degree $d-1$ that reproduces the phases approximately
(Corollary~\ref{cor:anydeg}). As we will see, implementability does hold when $p$ is a
Chebyshev polynomial $T_d$, and more generally whenever the roots of $p$ have a
small Lebesgue constant; that of the roots of $T_d$ is optimal up to an additive
constant (Corollaries~\ref{cor:cheb} and \ref{cor:families}).

This picture, however, misses two points. First, the obstruction in (H2) belongs
to the \emph{degree}, not to the spectrum: it disappears if the degree is
allowed to grow by a constant factor. For equispaced spectra a bounded
$\eps$-accurate interpolant exists at degree $\approx\frac\pi2d$, where
numerically the exact one has sup norm within a few per cent of one (Proposition~\ref{prop:half},
Fig.~\ref{fig:profile}), and a bounded exact interpolant exists in general at degree $O(1/\dth)$ (Theorem~\ref{thm:dual_f}), where $\dth$ is the minimal separation of the phases $\theta_j=\arccos\lambda_j$ (Definition~\ref{def:angles}). In the block-encoding model the quantity that decides the cost is the minimal gap between the eigenphases $\theta_j$ of the qubitised walk operator, not the type of the
annihilating polynomial (Corollary~\ref{cor:decides}), and Chebyshev roots are
special because they are equispaced in $\theta$. Second, since the
eigenphases are those of the \emph{encoded} spectrum, the cost depends on the
encoding (Sec.~\ref{sec:encoding}). Loosening the subnormalisation, shifting the
spectrum, or replacing the walk by a time-evolution oracle moves the phases, and
with them both the achievable cost and the lower bound. In a worked example
(Sec.~\ref{sec:johnson}) the necessary query count changes from $\Theta(n^2)$ to
$\Theta(n)$ between natural encodings of the same Hamiltonian.

Table~\ref{tab:routes} summarises the routes to $e^{-itH}$ and the lower
bounds. With generalised quantum signal processing on the qubitised walk, a
polynomial of degree $m$ and sup norm $B\le1$ costs $4m$ queries, and
$\approx2\pi mB$ after amplification if $B>1$; a polynomial with the symmetry
$q(-x)=\overline{q(x)}$, such as a truncation of $e^{-i\beta x}$, costs $2(m+2)$
for odd $m$ (Sec.~\ref{sec:facts} and App.~\ref{app:bookkeeping}).
Throughout, we count queries to a given encoding; the gate cost of building an
encoding, and hence the choice among encodings, is left open
(Sec.~\ref{sec:disc}).

\begin{table*}[t]\centering\footnotesize\setlength{\tabcolsep}{4pt}
\begin{tabular}{@{}llcclc@{}}
\toprule
route & degree $m$ & sup norm $B$ & accuracy & queries & statement\\
\midrule
minimal-degree reduction & $d-1$ & $\le\Lam$ & exact & $(2k+1)\,4m\approx2\pi m\Lam$ & Thm.~\ref{thm:min}\\
exact bounded reduction & $\max(128,2\lceil2\pi/\hat\delta\rceil)$ & $1$ & exact & $4m$ & Thm.~\ref{thm:dual_f}\\
positive-kernel approximant & $\lceil\pi^2V(S,t)/(2\eps)\rceil$ & $1$ & $\eps$ & $4m$ & Cor.~\ref{cor:exp_bounded}\\
aliasing (arithmetic $S$) & $O(1/\Delta+\log\frac1\eps)$ & $1$ & $2\eps$ & $2(m+2)$ & Prop.~\ref{prop:alias}\\
time-evolution oracle $e^{-i\tau A}$ & Laurent, $\max(128,2\lceil2\pi/\delta_\tau\rceil)$ & $1$ & exact & $2m$ & Prop.~\ref{prop:evol}\\
\midrule
lower bound, polynomials & \multicolumn{4}{l}{$mB\ge2(\sin\frac{D_j(t)}2-\eps)/\Delta\theta_j$ for every $j$} & Cor.~\ref{cor:exp_lower}\\
lower bound, any algorithm & \multicolumn{4}{l}{$N_{\rm q}\ge(|\sin\frac{t\Delta\lambda_j}2|-\eps)/\sin\frac{\Delta\theta_j}2$ for every $j$} & Cor.~\ref{cor:exp_lower}\\
lower bound, $e^{-i\tau A}$ oracle & \multicolumn{4}{l}{$N_{\rm q}\ge(|\sin\frac{t\Delta\lambda}2|-\eps)/|\sin\frac{\tau\Delta\lambda}2|$ for every pair} & Prop.~\ref{prop:evol}\\
\bottomrule
\end{tabular}
\caption{Routes to $e^{-itH}$ for $\spec(H)\subseteq S$, $|S|=d$. $m$ is the
degree of the implemented polynomial, $B$ its sup norm on $[-1,1]$, $N_{\rm q}$ the number of queries and $\Lam$ the Lebesgue
constant of $S$. A query is one use of $U_H$ or $U_H^\dagger$, controlled or not (Definition~\ref{def:be}); the counts are for a general block-encoding $U_H$, and $k=\lceil\pi/(4\arcsin(1/\Lam))-\frac12\rceil$ is the number of amplification rounds (Theorem~\ref{thm:min}). In every row $\eps$ is the error, in operator norm, of the block that the circuit encodes with subnormalisation one: the exact routes have $\eps=0$ and return the ancillas to $\ket0$, the two approximate routes succeed with probability $\ge(1-\eps)^2$ and $\ge(1-2\eps)^2$ (for their error as unitary circuits see App.~\ref{app:bookkeeping}), and the lower bounds hold both for block-encodings and for unitary circuits with error $\eps$ (Theorem~\ref{thm:query_f}). The aliasing route uses Proposition~\ref{prop:sym}, with $m$ odd (Remark~\ref{rem:sym}). The last route counts queries to $e^{\pm i\tau A}$. $\Delta$ is the spacing of an arithmetic spectrum,
$S\subseteq\lambda_1+\Delta\mathbb Z$. $\Delta\lambda_j$ and
$\Delta\theta_j$ are consecutive gaps in $\lambda$ and in $\theta=\arccos\lambda$,
and in the last row $\Delta\lambda$ is the difference of any pair of eigenvalues;
$\dth$, $\dsym$, $D_j(t)$ and the phase velocity $V(S,t)\le\min(|t|,\pi/\dth)$
are defined in Sec.~\ref{sec:framework}, $\hat\delta=\max\{\dsym,\delta^*\}$ in Theorem~\ref{thm:dual_f}, and $\delta_\tau$, the minimal
separation of the phases $\tau\lambda_j$ on the circle, in
Sec.~\ref{sec:encoding}. For an encoding with subnormalisation $\alpha$ and shift
$c$ every quantity refers to the encoded spectrum $(S-c)/\alpha$ and to the rescaled time $\alpha t$ (Lemma~\ref{lem:transfer}).}
\label{tab:routes}
\end{table*}

The reduction behind (H1) is Sylvester's formula, which also underlies quantum
Krylov fast-forwarding \cite{CDG22} and quantum walks on distance-regular graphs
\cite{CGGV14}, and a $t$-independent cost $\widetilde O(1/\delta)$ for a known
spectrum with gap $\delta$ is implicit in the equivalence between
fast-forwarding and precise energy measurement \cite{AA17,GSS21}: phase estimation to precision $\delta/2$
identifies the eigenvalue, a controlled rotation applies $e^{-it\lambda_j}$, and
the estimate is uncomputed. Our constructions give a version of this principle native to quantum signal processing, with $O(1)$
ancillas, no dependence on $\eps$ and a matching lower bound, in which the relevant gap is that of the
\emph{encoded} phases. The encoding is known to matter in spectral gap
amplification \cite{ZS24}, and Lebesgue constants of Chebyshev nodes govern
Trotter extrapolation \cite{RWW24}; to our knowledge, the role of the Lebesgue
constant, the degree--norm trade-off and super-resolution dual certificates
\cite{CFG14} in this context, and their dependence on the encoding, are new.
Finally, the finite-horizon notion we use is the cutoff model of
Refs.~\cite{AA17,DL24}, which here is derived from the spectral structure rather
than assumed.

The article is structured as follows. Section~\ref{sec:framework} fixes the
setting. Sections~\ref{sec:reduction}--\ref{sec:equi} treat the minimal-degree
route: the exact reduction, its cost in terms of the Lebesgue constant, and its
failure for equispaced spectra. Section~\ref{sec:tradeoff} trades degree for
norm and proves the matching lower bounds. Sections~\ref{sec:encoding} and
\ref{sec:johnson} treat the encoding as a design variable, with the Johnson
graph as a worked example. Section~\ref{sec:robust} extends the results to
perturbed Hamiltonians, Section~\ref{sec:cert} certifies the invariants and
constructs examples, and Section~\ref{sec:disc} gives our conclusions and further discussion. Proofs and numerical details are in the appendices; the numerical experiments are labelled E1--E14 in App.~\ref{app:numerics}.

\section{Framework and definitions}\label{sec:framework}

Throughout Secs.~\ref{sec:framework}--\ref{sec:tradeoff}, $H=H^\dagger$ acts on
$n$ qubits (dimension $N=2^n$) with $\norm H\le1$, and $S=\{\lambda_1<\dots<\lambda_d\}\subset[-1,1]$
is known classically with $\spec(H)\subseteq S$; equivalently $p(H)=0$ for
$p(x)=\prod_j(x-\lambda_j)$. If $p$ has non-real roots, $S$ is the set of its
real roots. Multiplicities are unconstrained and play no role. We assume $d\ge2$ throughout (for $d=1$, $f(H)=f(\lambda_1)I$ is a known scalar). We use the convention $e^{-itH}$. For a polynomial $q$, $\norm q_\infty$ denotes its sup norm on $[-1,1]$. Section~\ref{sec:encoding} explains how $H$ and $S$ arise
from an operator $A$ and a chosen encoding of it.

\begin{definition}[Block-encoding, queries]\label{def:be}
A unitary $U$ on $a+n$ qubits is an $(\alpha,a,\zeta)$-block-encoding of $A$
if $\norm{A-\alpha(\bra0^{\otimes a}\otimes I)U(\ket0^{\otimes a}\otimes I)}\le\zeta$.
We are given a $(1,a,0)$-block-encoding $U_H$ of $H$. A \emph{query} is one
application of $U_H$ or of $U_H^\dagger$, controlled on any number of qubits or
not; the query complexity of a circuit is the number of its queries, each
counted once. We call $U_H$ \emph{Hermitian} if $U_H=U_H^\dagger$, as for
$\mathrm{PREP}^\dagger\,\mathrm{SEL}\,\mathrm{PREP}$ with a self-inverse
$\mathrm{SEL}$. All counts below are for a general $U_H$; for a Hermitian $U_H$
the query counts of the walk-based routes (Fact~\ref{fact:qsvt} and
Proposition~\ref{prop:sym}) are halved, and the lower bounds are unchanged.
\end{definition}

\begin{definition}[Fast-forwarding]\label{def:ff}
Let $\mathcal C_H(t,\eps)$ be the minimal query
cost of a circuit $\widetilde U$ with $\norm{\widetilde U-e^{-itH}}\le\eps$.
Generically $\mathcal C_H(t,\eps)=O(\abs t+\log\tfrac1\eps)$, and $\Omega(\abs t)$ in the worst case. A family
$\{H_n\}$ is \emph{fast-forwardable} if $\mathcal C_{H_n}(t,\eps)=o(\abs
t)\,\mathrm{poly}(n,\log\tfrac1\eps)$ for $\abs t$ up to $2^{\Omega(n)}$. It is
\emph{$(t_{\max},\eps)$-fast-forwardable with cost $C$}---the \emph{approximate} or
finite-horizon notion, which coincides with the cutoff
models of Refs.~\cite{AA17,DL24}---if
\begin{equation}
\begin{gathered}
\sup_{\abs t\le t_{\max}(n)}\mathcal C_{H_n}(t,\eps)\le C(n),\\
C(n)=o\bigl(t_{\max}(n)\bigr)\,\mathrm{poly}(n).
\end{gathered}
\end{equation}
The relevant quantity is the \emph{speed-up ratio} $t_{\max}/C\to\infty$: the window of fast-forwarded times must be much longer than the cost.
\end{definition}
The finite-horizon definition is that of Refs.~\cite{AA17,DL24}; in Sec.~\ref{sec:robust} we derive it from the spectral structure.

\begin{definition}[Interpolation, Lebesgue constant]\label{def:leb}
For data $f:S\to\mathbb C$ let $I_S[f]=\sum_{j=1}^df(\lambda_j)\ell_j$ with
$\ell_j(x)=\prod_{k\ne j}\frac{x-\lambda_k}{\lambda_j-\lambda_k}$. The Lebesgue
function and Lebesgue constant of $S$ are $\ell_S(x)=\sum_j\abs{\ell_j(x)}$
and $\Lam=\max_{x\in[-1,1]}\ell_S(x)$.
\end{definition}
Intuitively $\Lam$ is small when
$S$ is distributed like the equilibrium (arcsine) measure of $[-1,1]$ and
large when it is not; it is the quantity that decides whether interpolation on
$S$ is well- or ill-conditioned \cite{Rivlin90,ATAP,Erdos61}. Note that the
maximum is over the whole of $[-1,1]$, not over the hull of $S$: a node set
that does not reach $\pm1$ pays for extrapolation (Sec.~\ref{sec:encoding}).

The following angular quantities are used throughout.
\begin{definition}[Angular quantities]\label{def:angles}
Let $\theta_j=\arccos\lambda_j\in[0,\pi]$, so that $e^{\pm i\theta_j}$ are the
eigenvalues (and $\pm\theta_j$ the eigenphases) of the qubitised walk operator
built from $U_H$. For
$j=1,\dots,d-1$ put $\Delta\lambda_j=\lambda_{j+1}-\lambda_j$ and
$\Delta\theta_j=\theta_j-\theta_{j+1}>0$. Then
\begin{align*}
\delta_S&=\min_j\Delta\lambda_j,\qquad \dth=\min_j\Delta\theta_j,\\
D_j(t)&=\operatorname{dist}(t\Delta\lambda_j,2\pi\Z)\in[0,\pi],\\
V(S,t)&=\max_j\frac{D_j(t)}{\Delta\theta_j},
\end{align*}
and $\dsym$ is the minimal distance on the circle $\R/2\pi\Z$ between distinct
points of $\{\pm\theta_j\}$.
\end{definition}

\begin{lemma}[Elementary relations]\label{lem:elem}
(a) $\dsym=\min\{\dth,\,2\theta_d\ (\text{if }\theta_d>0),\,2(\pi-\theta_1)\
(\text{if }\theta_1<\pi)\}\le\dth$.
(b) $\frac2{\pi^2}\dth^2\le\delta_S\le\dth$.
(c) $V(S,t)\le\min\{|t|,\pi/\dth\}$, and $\sup_tV(S,t)=\pi/\dth$.
\end{lemma}

The proof is in App.~\ref{app:proofs61}. $V(S,t)$ is the speed, in the variable
$\theta$, at which the target phase must rotate between neighbouring
eigenvalues. It grows at most linearly in $|t|$ and never exceeds $\pi/\dth$, a
value it reaches at $t=\pi/\Delta\lambda_{j_*}$, where $\Delta\theta_{j_*}=\dth$.
We call $t_H\coloneqq\pi/\max_j\Delta\lambda_j$ the \emph{Heisenberg time}: for
$|t|\le t_H$ no phase difference $t\Delta\lambda_j$ between neighbouring
eigenvalues has wrapped around the circle.

\subsection{Facts from quantum algorithms and query counts}\label{sec:facts}

Given a block-encoding of $H$, polynomials of $H$ are implemented by eigenvalue
transformation. We use generalised quantum signal processing (GQSP)
\cite{MW24}, which implements polynomials of a unitary with complex
coefficients and no parity constraint, and apply it to the qubitised walk
operator built from $U_H$ \cite{LC19}, whose eigenvalues are
$e^{\pm i\arccos\lambda}$ for the eigenvalues $\lambda$ of $H$. The quantum
eigenvalue transformation of Ref.~\cite{GLS26}, which acts on the
block-encoding itself and is designed for arbitrary, possibly
non-diagonalisable, matrices, is not used here: its guarantee assumes a polynomial
bounded by one on the unit disc, and by the maximum principle no
non-constant polynomial with that bound has modulus one at an eigenvalue in
$(-1,1)$, so that every exact route would acquire a subnormalisation.

\begin{fact}[Generalised QSP \cite{MW24}]\label{fact:gqsp}
Let $O$ be a unitary and $q(z)=\sum_{k=-m}^{m}c_kz^k$ a Laurent polynomial with
$|q(z)|\le1$ for $|z|=1$. There is a circuit on one further qubit, with $m$ uses
of controlled-$O$ and $m$ uses of controlled-$O^\dagger$ interleaved with $2m+1$
rotations of that qubit, that is a $(1,1,\zeta)$-block-encoding of $q(O)$;
$\zeta$ is the classical precision of the rotation angles, which are computed
classically from the coefficients of $q$ \cite{MW24} (cf.\ \cite{Haah19,DMWL21}
for the phases of QSP). More generally, $q(z)=z^{-k}P(z)$ with
$P\in\mathbb C[z]$ of degree $\le D$, $|P|\le1$ on the unit circle and
$0\le k\le D$ takes $D-k$ uses of controlled-$O$ and $k$ uses of
controlled-$O^\dagger$ (Corollary~5 and Theorem~6 of arXiv:2308.01501v2
\cite{MW24}).
\end{fact}

\begin{fact}[Polynomial eigenvalue transformation \cite{MW24,LC19}]\label{fact:qsvt}
Let $U_H$ be a $(1,a,0)$-block-encoding of $H=H^\dagger$ and $q\in\mathbb C[x]$ of
degree $\le m$ with $\norm q_\infty\le1$ on $[-1,1]$. For every $\zeta>0$ there
is a circuit with $4m$ queries ($2m$ to controlled-$U_H$ and $2m$ to
controlled-$U_H^\dagger$), $O((a+1)m)$ further gates and $2$ further ancillas
that is a $(1,a+2,\zeta)$-block-encoding of $q(H)$. If $U_H$ is Hermitian, $2m$
queries to controlled-$U_H$ and one further ancilla suffice. All queries are
controlled, by the GQSP qubit and, for a general $U_H$, by one more qubit. The
circuit is the one of Fact~\ref{fact:gqsp} for the qubitised walk and the
Laurent polynomial $q(\frac{z+z^{-1}}2)$; the proof is in
App.~\ref{app:bookkeeping}.
\end{fact}

There is no subnormalisation: when $q(H)$ is unitary the ancillas return to
$\ket0$ and no amplification is needed. Amplification is needed only when the
polynomial at hand has sup norm $B>1$ and must be divided by $B$.

\begin{fact}[Robust oblivious amplitude amplification \cite{BCCKS14,BCCKS15,GSLW19}]\label{fact:oaa}
Let $W$ be an $(s,b,\zeta)$-block-encoding of a unitary $V$, with $s>1$ known.
Let $k\ge1$ be the least integer with $1/\sin\frac\pi{2(2k+1)}\ge s$. There is a
circuit with $2k+1$ uses of $W,W^\dagger$ (after the subnormalisation has been
raised to exactly $1/\sin\frac\pi{2(2k+1)}$, which for the circuits of
Fact~\ref{fact:qsvt} is a rescaling of the polynomial) that implements a unitary
$\widetilde V$ with $\norm{\widetilde V\ket0\ket\psi-\ket0V\ket\psi}=O(\zeta)$ for
every $\ket\psi$. Here $2k+1\approx\frac\pi2s$; e.g.\ $2k+1=3$ for $1<s\le2$ and
$2k+1=5$ for $2<s\le3.23$. For $s=1$ no amplification is applied, and
App.~\ref{app:bookkeeping} (B.3) relates block-encodings to circuits.
\end{fact}

Polynomials with the symmetry $q(-x)=\overline{q(x)}$ cost about half as much,
by the directional control introduced in Ref.~\cite{BMPW24} for Hamiltonian
simulation.

\begin{proposition}[Symmetric polynomials]\label{prop:sym}
Let $U_H$ be a $(1,a,0)$-block-encoding of $H=H^\dagger$ and $q\in\mathbb C[x]$ of
degree $\le m$ with $\norm q_\infty\le1$ on $[-1,1]$ and
$q(-x)=\overline{q(x)}$ for real $x$; let $\hat m$ be the least odd integer
$\ge\max(m,1)$. For every $\zeta>0$ there is a circuit with $2(\hat m+2)$ queries
($\hat m+2$ to $U_H$ and $\hat m+2$ to $U_H^\dagger$; $\hat m+2$ queries in all if
$U_H$ is Hermitian) and $2$ further ancillas that is a
$(1,a+2,\zeta)$-block-encoding of $q(H)$. In particular, for $\beta\in\R$ let
$\tau_r(\beta)=2\sum_{k>r}|J_k(\beta)|$ be the tail bound of the Jacobi--Anger
expansion $e^{-i\beta x}=J_0(\beta)+2\sum_{k\ge1}(-i)^kJ_k(\beta)T_k(x)$,
$r_\eps(\beta)$ the least $r$ with $\tau_r(\beta)\le\eps$, and
$\hat r_\eps(\beta)$ the least odd integer $\ge\max\{r_\eps(\beta),1\}$. The
truncation at order $r=\hat r_\eps(\beta)$, divided by $1+\tau_r(\beta)$,
satisfies the hypotheses, so that $e^{-i\beta H}$ has a
$(1,a+2,2\eps+\zeta)$-block-encoding with $2(\hat r_\eps(\beta)+2)$ queries.
\end{proposition}

The circuit is that of Ref.~\cite{BMPW24}; the proof for a general symmetric
$q$, which does not need the positivity condition of that reference, is in
App.~\ref{app:bookkeeping} (B.7).

\begin{remark}[Where Proposition~\ref{prop:sym} is used]\label{rem:sym}
(i)~The truncations of $e^{-i\beta x}$ are symmetric for every spectrum, so the
aliasing route (Proposition~\ref{prop:alias}) and the reference cost of standard
simulation are counted with Proposition~\ref{prop:sym}.
(ii)~For $f=e^{-itx}$, the minimal-degree interpolant, the certificate of
Theorem~\ref{thm:dual_f} (with or without contraction) and the kernel approximant
of Theorem~\ref{thm:kernel_f} are symmetric when the encoded spectrum is,
$S_U=-S_U$ (App.~\ref{app:bookkeeping}, B.7), and not in general otherwise.
(iii)~In our simulations, at degrees $16$ to $32$, the rotation angles of the
symmetric circuit for the bounded interpolants had to be computed in
multiple-precision arithmetic (App.~\ref{app:numerics}, E14).
For these two reasons the formulas, tables and figures below use the count $4m$
of Fact~\ref{fact:qsvt} for the minimal-degree, bounded and kernel routes;
Sec.~\ref{sec:encoding} gives the symmetric counts.
\end{remark}

\section{The exact algebraic reduction}\label{sec:reduction}

If $H$ has its spectrum in a set $S$ of $d$ points, any function $f(H)$ equals
the interpolant of $f$ on $S$, evaluated at $H$. This is an \emph{exact}
operator identity, and the interpolant has degree $\le d-1$.

\begin{lemma}[Exact reduction and spectral transfer]\label{lem:reduction}
Let $\spec(H)\subseteq S$, $|S|=d$.
(a) For every $f:S\to\mathbb C$, $f(H)=I_S[f](H)$. In particular
$e^{-itH}=q_t(H)$ with $q_t\coloneqq I_S[e^{-itx}]$, $\deg q_t\le d-1$, for all
$t\in\R$.
(b) For all functions $f,g$ defined on $\spec(H)$,
$\norm{f(H)-g(H)}=\max_{\lambda\in\spec(H)}\abs{f(\lambda)-g(\lambda)}$.
\end{lemma}
\begin{proof}
With $H=\sum_\lambda\lambda\Pi_\lambda$, $g(H)=\sum_\lambda g(\lambda)\Pi_\lambda$.
Since $I_S[f]=f$ on $S\supseteq\spec(H)$, (a) follows. $f(H)-g(H)$ is normal
with eigenvalues $f(\lambda)-g(\lambda)$, which gives (b).
\end{proof}

In particular, for $f(x)=e^{-itx}$, a Hamiltonian with few distinct
eigenvalues carries an exact low-degree representation of its own
evolution, with no Taylor truncation and no $t$-dependence in the degree. The only
quantity that can obstruct a cheap implementation is the size of the
interpolant.

\begin{remark}[Taylor series]\label{rem:taylor}
Reducing $\sum_{k\le M}(-it)^kH^k/k!$ modulo $p$ gives, as $M\to\infty$, the
canonical representative of $e^{-itx}$ in $\mathbb C[x]/(p)$, which is $q_t$.
One can therefore bypass the Taylor route: $q_t$ is computed by barycentric
interpolation \cite{ATAP}, and $t$ enters only through the $d$ phases
$e^{-it\lambda_j}$, i.e.\ through $O(\log(2+|t|))$-bit classical arithmetic.
\end{remark}

\begin{lemma}\label{lem:norm}
$\norm{q_t}_\infty\le\Lam$ for all $t$. More generally
$\norm{I_S[f]}_\infty\le\Lam\max_j\abs{f(\lambda_j)}$.
\end{lemma}
\begin{proof}
$\bigl|\sum_jf(\lambda_j)\ell_j(x)\bigr|\le\max_j|f(\lambda_j)|\,\ell_S(x)$.
\end{proof}

\section{The minimal-degree route: cost \texorpdfstring{$O(d\Lam)$}{O(d Lambda)}}\label{sec:min}

Consider a generic function $f$ defined on the spectrum, not necessarily
analytic; Hamiltonian simulation is the case $f=e^{-itx}$. If $|f|\le1$ on $S$,
the interpolant $I_S[f]$ has sup norm at most $\Lam$ on $[-1,1]$
(Lemma~\ref{lem:norm}), and this is all Fact~\ref{fact:qsvt} needs.

\begin{theorem}[Minimal-degree interpolant]\label{thm:min}
Let $H$ be given by a $(1,a,0)$-block-encoding, let $\spec(H)\subseteq S$,
$|S|=d$, and let $f:S\to\mathbb C$ satisfy $\max_{\lambda\in S}|f(\lambda)|\le1$.
(a)~For every $\zeta>0$ there is a $(\Lam,a+2,\Lam\zeta)$-block-encoding of
$f(H)$ that uses $4(d-1)$ queries, $O((a+1)d)$ further gates and $2$ further
ancillas.
(b)~If moreover $|f|=1$ on $\spec(H)$, so that $f(H)$ is unitary (for instance
$f=e^{-itx}$ for any $t$), there is a circuit $\widetilde V$ with
$\norm{\widetilde V-f(H)}\le\eps$ that uses
\begin{gather}
(2k+1)\cdot4(d-1)=O(d\Lam)\ \text{queries},\notag\\
k=\Bigl\lceil\tfrac\pi{4\arcsin(1/\Lam)}-\tfrac12\Bigr\rceil\approx\tfrac\pi4\Lam,
\end{gather}
$O((a+1)d\Lam)$ further gates and $O(1)$ ancillas; the number of queries is at
most $2(d-1)(\pi\Lam+4)$. Without amplification, one
run of $4(d-1)$ queries succeeds with probability at least
$\Lam^{-2}(1-\eps)^2$.
The query counts and the success probability depend neither on $n$ nor on the
multiplicities.
\end{theorem}

In particular, for $f(x)=e^{-itx}$, Theorem~\ref{thm:min} is a fast-forwarding
scheme, with a classical preprocessing cost of
$\mathrm{poly}(d,\log\frac1\eps,\log(2+\abs t))$. No quantity, beyond
classical arithmetic, depends on $t$.

\begin{proof}
By Lemmas~\ref{lem:reduction} and \ref{lem:norm}, $g=I_S[f]/\Lam$ has
$\norm g_\infty\le1$ and $g(H)=f(H)/\Lam$. Fact~\ref{fact:qsvt} gives a
$(1,a+2,\zeta)$-block-encoding $W$ of $g(H)$ with $4(d-1)$ queries, i.e.\ a
$(\Lam,a+2,\Lam\zeta)$-block-encoding of $f(H)$; this is (a). If $f(H)$ is
unitary and $\Lam>1$, Fact~\ref{fact:oaa} with $s=\Lam$ yields $\widetilde V$ with error
$O(\Lam\zeta)$; take $\zeta=c\eps/\Lam$ (if $\Lam=1$ then $k=0$, and $\zeta\le\eps^2/2$ suffices by App.~\ref{app:bookkeeping}, B.3). The bound on the number of queries follows from $2k+1\le\pi/(2\arcsin(1/\Lam))+2\le\frac\pi2\Lam+2$. Postselecting $W\ket0\ket\psi$ on the
ancilla gives $(f(H)\ket\psi+\ket r)/\Lam$ with $\norm r\le\Lam\zeta\le\eps$,
hence the probability bound. Details and constants: App.~\ref{app:bookkeeping}.
\end{proof}

For Hamiltonian simulation, the entire $t$-dependence is contained in the $d$ classically computed phases $e^{-it\lambda_j}$; the quantum circuit that applies them has a fixed structure whose overhead is the conditioning $\Lam$ of the eigenvalue arrangement. Since $S$ and $t$ are known, the actual sup norm
$\norm{q_t}_\infty\le\Lam$ is computable classically and may be used in place
of $\Lam$.

\begin{corollary}[Chebyshev annihilating polynomials]\label{cor:cheb}
If $T_d(H)=0$ with $d\ge2$ then $\Lam<\frac2\pi\ln d+1$, so $e^{-itH}$ costs $O(d\log d)$
queries for all $t$, and a single unamplified run succeeds with probability
$\Omega(1/\log^2d)$. If $T_d(H)=cI$ with $|c|<1$, the root set of $T_d-c$
satisfies $\Lam\le\frac{1+|c|}{1-|c|}(2\pi+2+\ln2d)$ (Theorem~\ref{thm:stab}; see
App.~\ref{app:numerics}, E1, for the measured values and the cases $c=\pm1$).
\end{corollary}

\begin{corollary}[Other node families]\label{cor:families}
By Fact~\ref{fact:leb}(iv) no node set has
$\Lam<\frac2\pi\ln d+0.52$, so Chebyshev roots are optimal for this route up to
the additive constant $\frac2\pi\ln2+\alpha_d<0.46$. Other node families are discussed in
App.~\ref{app:lebcalc}.
\end{corollary}

The polynomial degree is exactly $d-1$, with no dependence on $\eps$. Standard
simulation costs $2(\hat r_\eps(t)+2)\approx2|t|$ queries for long times
(Proposition~\ref{prop:sym}; \cite{LC17,GSLW19,BMPW24}), so that it is cheaper for
$|t|\lesssim\pi d\Lam$, and the minimal-degree route is advantageous for
$|t|\gg\pi d\Lam$.

\begin{figure}[t]\centering
\includegraphics[width=\linewidth]{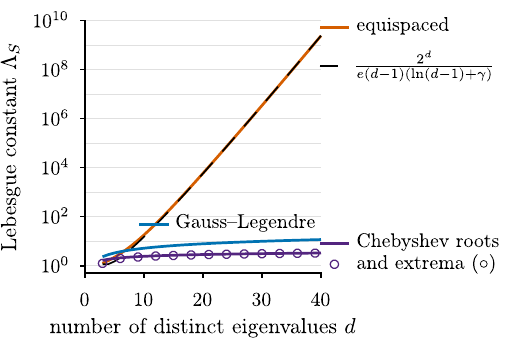}
\caption{Lebesgue constants of four node families against $d$ (E1): logarithmic
for Chebyshev roots (line) and extrema (circles), $\sqrt d$ for Gauss--Legendre
nodes, and exponential for equispaced nodes, which follow the asymptotic
$2^d/[e(d-1)(\ln(d-1)+\gamma)]$ \cite{Turetskii40,Schonhage61,TW91} 
(dashed; Fact~\ref{fact:leb}(iii)). Values in Table~\ref{tab:leb}.}
\label{fig:leb}
\end{figure}

Figure~\ref{fig:leb} shows the Lebesgue constants of the main node families:
logarithmic growth for Chebyshev roots and extrema, $\Theta(\sqrt d)$ for
Gauss--Legendre nodes, and exponential growth for equispaced nodes
(App.~\ref{app:numerics}, E1).

\begin{figure}[t]\centering
\includegraphics[width=\linewidth]{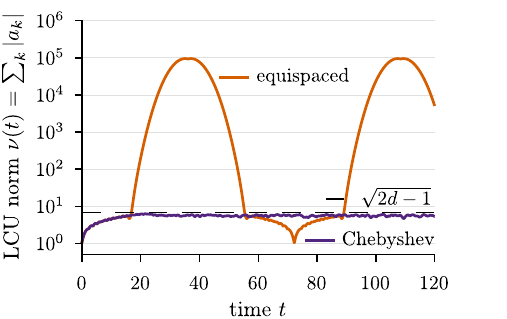}
\caption{LCU subnormalisation $\nu(t)=\sum_k|a_k|$ of the minimal-degree
interpolant in the Chebyshev basis, $d=24$ (E4). For Chebyshev nodes it stays
below the bound $\sqrt{2d-1}$ of Remark~\ref{rem:lcu} (dashed); for equispaced
nodes it reaches $9.3\times10^4$ at $t_\star$.}
\label{fig:lcu}
\end{figure}

\begin{remark}[LCU in the Chebyshev basis]\label{rem:lcu}
If $q_t=\sum_{k<d}a_kT_k$ is implemented as a linear combination of the
block-encoded $T_k(H)$, the subnormalisation is $\nu(t)=\sum_k|a_k|\ge\norm{q_t}_\infty$,
which can exceed $\Lam$ (in general only $\nu(t)\le\sqrt{2d-1}\,\norm{q_t}_\infty$, by Parseval's identity and Cauchy--Schwarz). For Chebyshev roots, discrete
orthogonality gives $|a_0|^2+\frac12\sum_{k\ge1}|a_k|^2=\frac1d\sum_j|e^{-it\lambda_j}|^2=1$,
hence by Cauchy--Schwarz $\nu(t)\le\sqrt{2d-1}$ for all $t$. The LCU route thus
has success probability $\ge1/(2d-1)$, polynomial but worse than the
$\Omega(1/\log^2d)$ of Theorem~\ref{thm:min}. This bound is nearly attained (Fig.~\ref{fig:lcu}).
\end{remark}

\section{When the minimal degree fails: equispaced spectra}\label{sec:equi}

The cost of the minimal-degree route thus depends on the spectrum through the Lebesgue constant. For equispaced spectra $\Lam$ grows exponentially with the number of eigenvalues, and we now show that the interpolant actually attains this size, so that the implementation of Theorem~\ref{thm:min} becomes inefficient.

\begin{proposition}[Blow-up at the resonant time]\label{prop:equi}
Let $\lambda_j=-1+jh$, $j=0,\dots,d-1$, $h=2/(d-1)$, $d\ge3$, and
$t_\star=\pi/h=\pi(d-1)/2$. Then $e^{-it_\star\lambda_j}=e^{it_\star}(-1)^j$ and,
with $\bar x=-1+h/2$,
\begin{equation}\label{eq:closed}
\abs{q_{t_\star}(\bar x)}=\binom{2d-2}{d-1}2^{-(2d-1)}\Bigl[\sum_{j=1}^{d-1}
\frac{\binom{d-1}j}{j-\frac12}-2\Bigr].
\end{equation}
Consequently
\begin{equation}\label{eq:blow}
\norm{q_{t_\star}}_\infty\ge\frac{2^d}{8d^{3/2}}-1\ge\frac{2^d}{4d^3}-1,
\end{equation}
and, moreover, $\norm{q_{t_\star}}_\infty\ge\Lam-2$.
\end{proposition}

\begin{figure}[t]\centering
\includegraphics[width=\linewidth]{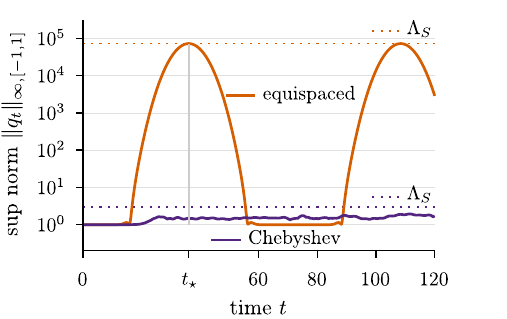}
\caption{E2: sup norm $\norm{q_t}_\infty$ of the minimal-degree interpolant
against $t$ for $d=24$ Chebyshev and equispaced spectra; dotted lines are the
Lebesgue constants. For equispaced nodes the norm reaches $\Lam$ at the
resonant time $t_\star$ (grey line).}
\label{fig:supt}
\end{figure}

\begin{figure}[t]\centering
\includegraphics[width=\linewidth]{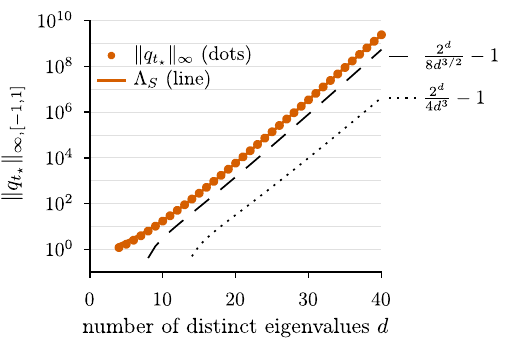}
\caption{Blow-up at $t_\star$ against $d$ for equispaced spectra: the computed
norm $\norm{q_{t_\star}}_\infty$ (dots) saturates $\Lam$ (line) and exceeds the
bounds $2^d/(8d^{3/2})-1$ (dashed) and $2^d/(4d^3)-1$ (dotted) of
Proposition~\ref{prop:equi} (E2, App.~\ref{app:numerics}).}
\label{fig:blowup}
\end{figure}

The calculation is carried out in App.~\ref{app:equi}.
Figures~\ref{fig:supt} and \ref{fig:blowup} illustrate the proposition: for
Chebyshev nodes $\norm{q_t}_\infty$ stays below $\Lam$ for all $t$, whereas for
equispaced nodes it reaches $\Lam-0.76$ at $t_\star$ ($d=24$), and the bounds
\eqref{eq:blow} hold for every $d$ tested (App.~\ref{app:numerics}, E2).

This bottleneck is a property of the degree $d-1$ itself and does not depend on how the interpolant is implemented: every implementation of a degree-$(d-1)$ polynomial reproducing the phases has a subnormalisation of order $\Lam$, so the cost of amplifying the post-selected state grows exponentially with $d$ (part (a) of the following corollary). Allowing a node error $\eps$ does not help (part (b)).

\begin{corollary}[Every degree-$(d-1)$ implementation is exponentially post-selected]\label{cor:anydeg}
Fix the equispaced $S$ and $t_\star$ of Proposition~\ref{prop:equi}.
(a)~If $q_{t_\star}=\sum_kc_kB_k$ as polynomials, with $\norm{B_k}_\infty\le1$ (LCU in any bounded basis of polynomials of degree $\le d-1$, or Fact~\ref{fact:qsvt} applied to $q_{t_\star}/\nu$), then
$\nu=\sum_k|c_k|\ge\norm{q_{t_\star}}_\infty\ge\Lam-2$; the single-shot success
probability is at most $\nu^{-2}$, and amplification takes $\Theta(\nu)$ uses (Fact~\ref{fact:oaa}) of a circuit with at least $d-1$ queries, since $\deg q_{t_\star}=d-1$: $\Omega(2^d/\sqrt d)$ queries by \eqref{eq:blow}.
(b)~Let $\tilde q$ be any polynomial of degree $\le d-1$ with
$\max_j\abs{\tilde q(\lambda_j)-e^{-it_\star\lambda_j}}\le\eps$. Then
$\norm{\tilde q}_\infty\ge(1-\eps)\Lam-2$.
\end{corollary}
\begin{proof}
(a) $|q_{t_\star}(x)|\le\sum_k|c_k||B_k(x)|\le\nu$. (b) $\tilde q-q_{t_\star}$ has
degree $\le d-1$ and node values of modulus $\le\eps$, so
$\norm{\tilde q-q_{t_\star}}_\infty\le\eps\Lam$ by Lemma~\ref{lem:norm}.
\end{proof}

This obstruction already appears at moderate times, as $t_\star= \pi (d-1)/2 = \Theta(d)$. For $H=\frac1n\sum_iZ_i$ ($d=n+1$, equispaced spectrum) the minimal-degree route fails
exponentially although $e^{-itH}$ is a depth-one circuit of single-qubit $Z$ rotations. 

We will see in the next section that a
constant-factor increase of the degree removes the obstruction, and in Sec.~\ref{sec:encoding} that a different encoding removes it as well.

\section{Beyond the minimal degree: the degree-norm trade-off}
\label{sec:tradeoff}

Section~\ref{sec:equi} shows that the exponential cost of the minimal-degree
route is not a failure of representability: $f(H)=q_t(H)$ holds exactly.
What fails is the \emph{norm} of the one polynomial of degree $d-1$. Raising the degree removes this rigidity. We use two facts: only the values of the polynomial on $\spec(H)$ matter for accuracy
(Lemma~\ref{lem:reduction}(b)), and only its sup norm on all of $[-1,1]$
matters for the cost (Fact~\ref{fact:qsvt}). At degree $m\ge d-1$ every exact
interpolant has the form $q=q_t+\omega r$, with
$\omega(x)=\prod_j(x-\lambda_j)$ and $\deg r\le m-d$. The added term vanishes on
$S$, so it changes the polynomial only \emph{between} the nodes, where it can
cancel the oscillations that make $\norm{q_t}_\infty$ large.

\subsection{Upper bounds from angular geometry}
\label{sec:angular_upper}

For any $f : S \to \mathbb{C}$, define its discrete angular variation on $S$ by
\begin{equation}
  L_\theta(S, f) := \max_{1 \le j \le d-1} \frac{|f(\lambda_{j+1}) - f(\lambda_j)|}{\Delta\theta_j}.
\end{equation}
Two constructions provide explicit unit-norm polynomials without computing minimal-norm interpolants at intermediate degrees. The first (Theorem~\ref{thm:kernel_f}) gives up exactness at the eigenvalues: the target is interpolated in the eigenangle variable $\theta=\arccos x$ and smoothed by convolution with the Fej\'er--Korovkin kernel (Fact~\ref{fact:kernel}), which gives a polynomial bounded by one at every degree $m$ with a node error $O(L_\theta(S,f)/m)$. The second (Theorem~\ref{thm:dual_f}) is exact: above a degree threshold $f_c=O(1/\dth)$, dual certificates from super-resolution (Fact~\ref{fact:dual}) give an interpolant bounded by one, so that the accuracy $\eps$ no longer enters the degree. Their regimes of use are compared in Sec.~\ref{sec:routechoice}.

\begin{theorem}[Bounded approximants from angular smoothing and a positive kernel]
\label{thm:kernel_f}
Let $\operatorname{spec}(H) \subseteq S$, $|S| = d$, and let $f : S \to \mathbb{C}$ satisfy $\|f\|_S := \max_j |f(\lambda_j)| \le 1$. For every $m \ge 0$ there is an explicit polynomial $q \in \mathbb{C}[x]$ of degree $\le m$ with $\|q\|_{\infty} \le \|f\|_S \le 1$ and
\begin{align}
  \max_{1 \le j \le d} |q(\lambda_j) - f(\lambda_j)|
  \le \pi L_\theta(S, f) \sin\frac{\pi}{2(m+2)}
   \label{eq:kernel_bound_f}\\ \nonumber \le \frac{\pi^2 L_\theta(S, f)}{2(m+2)}
  \le \frac{\pi^2 \|f\|_S}{\delta_\theta(m+2)}.
\end{align}
Hence, $m \geq \lceil \pi^2 L_\theta(S, f)/(2\eps) \rceil$ yields a block-encoding of $f(H)$ with error $\eps$ and subnormalisation one that uses $4m = O(L_\theta(S,f)/\eps) = O(1/(\delta_\theta \eps))$ queries (Fact~\ref{fact:qsvt}); if $|f| = 1$ on $\operatorname{spec}(H)$, $12m$ queries give a unitary circuit with error at most $\sqrt7\,\eps$ (App.~\ref{app:bookkeeping}, B.6).
\end{theorem}

\begin{fact}[Dual certificates for separated points \cite{CFG14}]\label{fact:dual}
Let $f_c\ge128$ be an even integer and $\Psi\subset\R/2\pi\Z$ finite with minimal
separation at least $4\pi/f_c$. For every $v:\Psi\to\mathbb C$ with $|v|\equiv1$
there is a trigonometric polynomial $q(\theta)=\sum_{|k|\le f_c}c_ke^{ik\theta}$
with $q(\psi)=v(\psi)$ on $\Psi$ and $|q(\theta)|<1$ elsewhere. It has the
explicit form $q=\sum_{\psi\in\Psi}\bigl(a_\psi K(\cdot-\psi)+b_\psi K'(\cdot-\psi)\bigr)$,
where $K$ is the square of a Fej\'er kernel and $(a,b)$ solves the
$2|\Psi|\times2|\Psi|$ linear system $q(\psi)=v(\psi)$, $q'(\psi)=0$.
(The statement of \cite{CFG14} is on the circle of length one with separation
$2/f_c$; for $f_c\ge10^3$ the separation constant was lowered to $1.26$ in \cite{FG16}, with a different interpolation kernel.) The corresponding certificate for algebraic polynomials on $[-1,1]$, obtained by reflecting the nodes and symmetrising as in the proof of Theorem~\ref{thm:dual_f}, is due to \cite{BDF14,DCM14}, under a margin condition at the end points; see also \cite{BDF15}.
\end{fact}

\begin{theorem}[Exact bounded reduction via dual certificates]
\label{thm:dual_f}
Let $\operatorname{spec}(H) \subseteq S$, $|S| = d$, and let $f_c \ge \max(128, \lceil 4\pi/\delta_{\mathrm{sym}} \rceil)$ be an even integer. For every $f : S \to \mathbb{C}$ with $\|f\|_S \le 1$ there exists a polynomial $p_f \in \mathbb{C}[x]$ of degree $\le f_c$ such that
\begin{equation}
  p_f(\lambda_j) = f(\lambda_j) \quad (j = 1,\dots,d), \qquad \norm{p_f}_{\infty} \le 1.
\end{equation}
Thus $f(H) = p_f(H)$ exactly, and Fact~\ref{fact:qsvt} gives a $(1,a+2,\zeta)$-block-encoding of $f(H)$ with $4f_c = O(1/\delta_{\mathrm{sym}})$ queries. If $|f|=1$ on $\spec(H)$, so that $f(H)$ is unitary, no amplification is needed: the cost is independent of $\eps$, which enters only through the classical precision $\zeta$ of the rotation angles ($\zeta\le\eps^2/2$ gives a circuit within $\eps$ of $f(H)$; App.~\ref{app:bookkeeping}, B.3). In the notation of Definition~\ref{def:profile} below, $\Lambda_m(S) = 1$ for all $m \ge f_c$. The same holds, with no condition on the distance of the nodes to $\pm1$, for every even $f_c\ge\max(128,4\pi/\delta^*)$, where $\delta^*=2\vartheta$ and $\vartheta\in(0,\frac\pi4]$ is defined by $\sin\vartheta=\sin(\dth/2)/\sqrt2$, so that $\sqrt2\sin(\dth/2)\le\delta^*\le\dth/\sqrt2$: the polynomial is then $p_f(x)=P(x\cos\vartheta)$, with $P$ the polynomial above for the contracted node set $S\cos\vartheta$ and the data $f(\lambda_j)$ at $\lambda_j\cos\vartheta$, and the block-encoding is not modified. We write $\hat\delta=\max\{\dsym,\delta^*\}$; every even $f_c\ge\max(128,4\pi/\hat\delta)$ is thus admissible, and the least one gives $4f_c=O(1/\dth)$ queries.
\end{theorem}

\begin{figure}[t]\centering
\includegraphics[width=\linewidth]{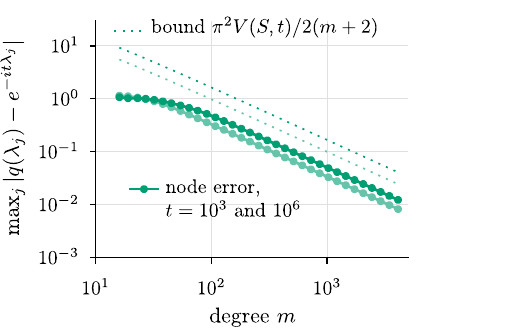}
\caption{E6: node error of the positive-kernel approximants of
Theorem~\ref{thm:kernel_f} against the degree $m$ for the jittered spectrum
($d=16$), at $t=10^3$ (light) and $t=10^6$ (dark), with the bound
$\pi^2V(S,t)/(2(m+2))$ (dotted, same shade). The error decays like $1/m$, and every
approximant has $\norm q_\infty\le1$.}
\label{fig:gap}
\end{figure}

Figure~\ref{fig:gap} illustrates Theorem~\ref{thm:kernel_f} for $f=e^{-itx}$ on a jittered equispaced spectrum (listed in E6, App.~\ref{app:numerics}): the approximants have sup norm $\le1$ at every
degree and node errors decaying like $1/m$, about $0.3$ times the bound
(App.~\ref{app:numerics}, E6). The construction of Theorem~\ref{thm:dual_f}
already yields bounded exact interpolants from $f_c\approx1.5$--$2\pi/\dsym$,
well below the proven threshold (App.~\ref{app:numerics}, E10(b),
Table~\ref{tab:kernel}).

\subsection{Lower bounds for bounded functions}
\label{sec:lower_bounds_f}

Any polynomial or block-encoding approximation of $f$ on $S$ is constrained from below by how much $f$ varies between pairs of nodes relative to their angular separation.

\begin{theorem}[Degree--norm lower bound for bounded functions]
\label{thm:degnorm_f}
Let $f : S \to \mathbb{C}$ satisfy $\|f\|_S \le 1$, and let $q \in \mathbb{C}[x]$ be a polynomial of degree $\le m$ with $\|q\|_{\infty} \le B$ and $\max_{1 \le j \le d} |q(\lambda_j) - f(\lambda_j)| \le \eps$. For every pair of distinct nodes $\lambda_j \ne \lambda_k$ in $S$ with $|f(\lambda_k) - f(\lambda_j)| > 2\eps$,
\begin{equation}
  m B \ge \frac{|f(\lambda_k) - f(\lambda_j)| - 2\eps}{|\theta_k - \theta_j|}.
\end{equation}
\end{theorem}

\begin{theorem}[Black-box query lower bound for bounded functions]
\label{thm:query_f}
Let $f : S \to \mathbb{C}$ satisfy $\|f\|_S \le 1$, and let $\mathcal{A}$ be a circuit making $N_{\rm q}$ queries to $U_H$, $U_H^\dagger$, or their controlled versions, interleaved with $H$-independent unitaries. Suppose that for every $H$ with $\operatorname{spec}(H) \subseteq S$, every $(1, a, 0)$-block-encoding $U_H$ of $H$ (for a fixed $a\ge1$), and every state $|\psi\rangle$,
\begin{equation}
  \|\mathcal{A}|\psi\rangle|0\rangle - (f(H)|\psi\rangle)|0\rangle\| \le \eps.
\end{equation}
Then for every pair of distinct nodes $\lambda_j \ne \lambda_k$ in $S$,
\begin{equation}
  N_{\rm q} \ge \frac{|f(\lambda_k) - f(\lambda_j)| - 2\eps}{2\sin\frac{|\theta_k - \theta_j|}{2}}.
\end{equation}
The same bound holds if $\mathcal A$ is only required to be a block-encoding of $f(H)$ with error $\eps$, i.e.\ $\norm{(\bra0\otimes I)\mathcal A(\ket0\otimes I)-f(H)}\le\eps$ for every such $H$ and $U_H$, with no condition on the probability of finding the ancillas in $\ket0$; likewise in Corollary~\ref{cor:exp_lower}(2) and Proposition~\ref{prop:evol}(b).
\end{theorem}

Both proofs are in Appendix~\ref{app:lower}: Theorem~\ref{thm:degnorm_f} combines Bernstein's inequality on $\tilde{q}(\theta) = q(\cos\theta)$ with the triangle inequality at $\lambda_j$ and $\lambda_k$, while Theorem~\ref{thm:query_f} uses a two-point hybrid argument on canonical block-encodings for eigenangles $\theta_j$ and $\theta_k$ (whose operator-norm distance is $2\sin\frac{|\theta_k - \theta_j|}{2}$). When $f$ is nearly constant on $S$, the numerators $|f(\lambda_k) - f(\lambda_j)| - 2\eps$ vanish and no angular lower bound applies.

\subsection{Application to Hamiltonian simulation}
\label{sec:exp_hamiltonian}

Specialising to $f(x) = e^{-itx}$ ($t \in \mathbb{R}$) gives $f(H) = e^{-itH}$, $\|f\|_S = 1$, $|f| \equiv 1$ on $S$, and $L_\theta(S, e^{-it\cdot}) \le V(S, t) \le \min\{|t|, \pi/\delta_\theta\}$ (with $V(S, t)$ as in Definition~\ref{def:angles}). We define the degree--norm profile for this evolution:

\begin{definition}[Degree--norm profile]\label{def:profile}
For $m\ge d-1$ let
\begin{align*}
B_m(S,t)&=\min\{\norm q_\infty:\deg q\le m,\\
&\qquad\qquad q(\lambda_j)=e^{-it\lambda_j}\ \forall j\},\\
\Lambda_m(S)&=\sup_{|v_j|\le1}\min\{\norm q_\infty:\deg q\le m,\\
&\qquad\qquad q(\lambda_j)=v_j\ \forall j\}.
\end{align*}
For $\eps>0$, $m^*(S,t,\eps)$ denotes the least degree of a polynomial $q$ such
that $\norm q_\infty\le1$ and $\max_j\abs{q(\lambda_j)-e^{-it\lambda_j}}\le\eps$.
\end{definition}

$B_m(S,t)$ is the minimal sup norm at degree $m$ for $e^{-it\lambda_j}$, whereas $\Lambda_m(S)$ is the worst-case bound over all unit-bounded data; at $m=d-1$, $\Lambda_{d-1}(S) = \Lambda_S$ (Definition~\ref{def:leb}). By Theorem~\ref{thm:dual_f}, $\Lambda_m(S) = 1$ for all $m \ge f_c$.

\begin{lemma}[Basic properties]\label{lem:profile}
(a)~$1\le B_m(S,t)\le\Lambda_m(S)$; both are non-increasing in $m$;
$B_{d-1}(S,t)=\norm{q_t}_\infty$ and $\Lambda_{d-1}(S)=\Lam$.
(b)~For every $m\ge d-1$, $e^{-itH}$ can be implemented with a polynomial
of degree $m$ and norm $B_m(S,t)$ at the cost of Theorem~\ref{thm:min} with $(d-1,\Lam)$ replaced by
$(m,B_m(S,t))$.
(c)~(Phantom nodes.) If $S'\supseteq S$ has $N'$ points, then $\Lambda_{N'-1}(S)\le\Lambda_{S'}$.
Moreover, $B_{N'-1}(S,t)$ is the minimum of $\norm{I_{S'}[f]}_\infty$ over all
extensions $f$ of the data to $S'\setminus S$; it does not depend on where the
phantom nodes are placed.
\end{lemma}
\begin{proof}
(a) and (b) follow from the definitions, Lemma~\ref{lem:reduction} and
Theorem~\ref{thm:min}; $B_m\ge1$ because $|q(\lambda_j)|=1$. (c) Interpolating on
$S'$ any extension of modulus $\le1$ gives a polynomial of degree $\le N'-1$ and
norm $\le\Lambda_{S'}$. Conversely, every polynomial of degree $\le N'-1$ that
matches the data on $S$ is the interpolant on $S'$ of its own values.
\end{proof}

Because the polynomial is chosen after $t$ is known, the exact degree-$m$ route scales as $m\,B_m(S,t)$ (normalising by the interpolant's own sup norm rather than the data-independent $\Lambda_m(S)$). Raising $m$ increases the degree factor linearly while $B_m(S,t)$ can decrease by orders of magnitude; Section~\ref{sec:equi} shows $B_{d-1}$ can be exponentially large.

Applying the general results above to $f(x) = e^{-itx}$ yields the following consequences for Hamiltonian simulation:

\begin{corollary}[Upper bounds for $e^{-itH}$]
\label{cor:exp_bounded}
For any $t \in \mathbb{R}$:
\begin{enumerate}
  \item \textbf{Kernel route:} Theorem~\ref{thm:kernel_f} gives $m^*(S, t, \eps) \le \lceil \pi^2 V(S,t)/(2\eps) \rceil$, implementing $e^{-itH}$ to accuracy $\eps$ in $O(V(S,t)/\eps) = O(1/(\delta_\theta \eps))$ queries. Since $V(S,t) \le \min\{|t|,\pi/\delta_\theta\}$, this recovers linear-in-$t$ scaling at short times and saturates at a $t$-independent value for $|t|\ge\pi/\delta_\theta$.
  \item \textbf{Dual-certificate route:} Theorem~\ref{thm:dual_f} gives an exact interpolant $p_t$ of degree $\le f_c$ with $B_m(S, t) = 1$ for all $t \in \mathbb{R}$ and $m \ge f_c$, implementing $e^{-itH}$ exactly, up to the classical precision of the rotation angles, in $4f_c = O(1/\delta_\theta)$ queries, independent of $t$ and $\eps$.
\end{enumerate}
\end{corollary}

For arithmetic spectra a third route avoids interpolation altogether.

\begin{proposition}[Exact aliasing for arithmetic spectra]\label{prop:alias}
Suppose $\spec(H)\subseteq\{\lambda_1+(j-1)\Delta:j=1,\dots,d\}$ and choose
$b\in[-\pi/\Delta,\pi/\Delta]$ with $(t-b)\Delta\in2\pi\Z$. Then
$e^{-itH}=e^{-i(t-b)\lambda_1}e^{-ibH}$, so $e^{-itH}$ costs an evolution for time
$|b|\le\pi/\Delta$: by Proposition~\ref{prop:sym}, $2(\hat r_\eps(b)+2)=O(1/\Delta+\log(1/\eps))$ queries for a block-encoding with error $2\eps$ \cite{LC17,GSLW19,BMPW24}.
\end{proposition}
\begin{proof}
$t\lambda_j=b\lambda_j+(t-b)\lambda_1+(t-b)(j-1)\Delta$ and the last term lies in
$2\pi\Z$; apply Lemma~\ref{lem:reduction}(b).
\end{proof}
This applies to any subset of a lattice, not only full arithmetic progressions
(see Sec.~\ref{sec:johnson}).

Specialising Theorems~\ref{thm:degnorm_f} and~\ref{thm:query_f} to $f(x) = e^{-itx}$ gives the lower bounds for Hamiltonian simulation, using $|e^{-it\lambda_k} - e^{-it\lambda_j}| = 2\bigl|\sin\frac{t(\lambda_k - \lambda_j)}{2}\bigr|=2\sin\frac D2$.

\begin{corollary}[Degree--norm and query lower bounds for $e^{-itH}$]
\label{cor:exp_lower}
Let $D = \operatorname{dist}(t(\lambda_k - \lambda_j), 2\pi\mathbb{Z}) \in [0,\pi]$ for $j < k$:
\begin{enumerate}
  \item If a polynomial $q$ of degree $\le m$ satisfies $\|q\|_\infty \le B$ and $\max_j |q(\lambda_j) - e^{-it\lambda_j}| \le \eps$ with $\sin\frac{D}{2} > \eps$, then
  \begin{equation}
    \begin{gathered}
    m \ge \frac{2\arcsin\bigl((\sin\frac{D}{2} - \eps)/B\bigr)}{\theta_j - \theta_k},\\
    mB \ge \frac{2(\sin\frac{D}{2} - \eps)}{\theta_j - \theta_k}.
    \end{gathered}
  \end{equation}
  \item Any circuit $\mathcal{A}$ making $N_{\rm q}$ queries to $U_H$, $U_H^\dagger$, or their controlled versions that approximates $e^{-itH}$ within $\eps$ across all $H$ with $\operatorname{spec}(H) \subseteq S$, all $(1,a,0)$-block-encodings $U_H$ (for a fixed $a\ge1$), and all $|\psi\rangle$ satisfies
  \begin{equation}
    N_{\rm q} \ge \frac{\bigl|\sin\frac{t(\lambda_k - \lambda_j)}{2}\bigr| - \eps}{\sin\frac{\theta_j - \theta_k}{2}}.
  \end{equation}
\end{enumerate}
\end{corollary}

The model of Corollary~\ref{cor:exp_lower}(2) treats $U_H$ as a black box with known spectrum; algorithms exploiting an efficient diagonalising circuit are outside it. Combining the upper and lower bounds above yields:

\begin{corollary}[What decides the cost]\label{cor:decides}
Let $Q(S,t,\eps)$ be the least number of queries of a circuit as in
Corollary~\ref{cor:exp_lower}(2).
\begin{enumerate}[label=(\alph*)]
    \item $\frac{1-\eps}{\sin(\dth/2)}\le\sup_tQ(S,t,\eps)\le4\max\{128,2\lceil2\pi/\hat\delta\rceil\}$ (four times the least even integer not below $4\pi/\hat\delta$, since $f_c$ must be even, with $\hat\delta=\max\{\dsym,\delta^*\}\ge\sqrt2\sin(\dth/2)$ as in Theorem~\ref{thm:dual_f}). This is $\Theta(1/\dth)$ for every $S$: above the floor, and up to the rounding of $f_c$ and the factor $1-\eps$, the ratio of the two sides is $16\pi\sin(\dth/2)/\hat\delta$, which is at most $8\sqrt2\,\pi\approx36$ and, when $\hat\delta=\dth$, at most $8\pi\approx25$; at the floor ($\hat\delta\ge\pi/32$) it is $512\sin(\dth/2)\le512$.
    \item A family of spectra $S_n$ admits, in this black-box model, a cost $\sup_tQ(S_n,t,\eps)=\mathrm{poly}(n)$ (fast-forwarding for all times, Definition~\ref{def:ff}) if and only if $1/\delta_{S_n}=\mathrm{poly}(n)$.
    \item For $t$ below the Heisenberg time, $|t|\le t_H=\pi/\max_j\Delta\lambda_j$, the lower bound reads $N_{\rm q}\ge(\sin\frac{|t|\Delta\lambda_j}2-\eps)/\sin\frac{\Delta\theta_j}2\approx |t|\sin\bar\theta_j-\eps/\sin\frac{\Delta\theta_j}2$ (for $|t|\Delta\lambda_j\ll1$), with $\bar\theta_j=\frac12(\theta_j+\theta_{j+1})$: the no-fast-forwarding scaling is recovered.
    \item The Lebesgue criterion is sufficient, not necessary. For every $S$ with $(d-1)\dth<\pi$, $\Lam\ge1/\sin((d-1)\dth/2)$, hence\[(d-1)\Lam\ge\frac2{\dth}\qquad\text{for all }S. \] A polynomial $(d-1)\Lam$ (in particular, a polynomial Lebesgue constant on polynomially many nodes) therefore implies a polynomial gap, and the bounded route of Theorem~\ref{thm:dual_f} is, apart from its floor $f_c\ge128$, at most a constant factor more expensive than the minimal-degree route. The converse fails for equispaced spectra.
\end{enumerate}
\end{corollary}

\begin{figure*}[t]\centering
\includegraphics[width=\textwidth]{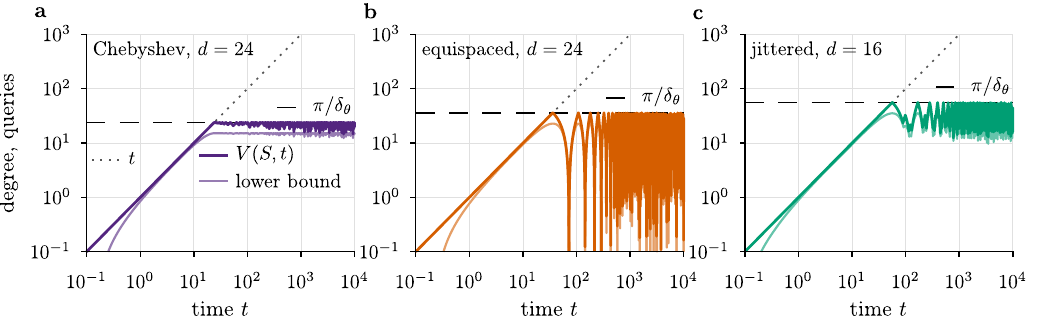}
\caption{E7: the phase velocity $V(S,t)$ (dark), which bounds the degree of
bounded approximants (Theorem~\ref{thm:kernel_f}), and the query lower bound of
Corollary~\ref{cor:exp_lower}(2) with $\eps=10^{-2}$ (light), for (a)~Chebyshev,
(b)~equispaced and (c)~jittered spectra. Both follow $t$ (grey) at short times
and then saturate at $\Theta(1/\dth)$; dashed: $\pi/\dth$.}
\label{fig:vel}
\end{figure*}

Figure~\ref{fig:vel} shows the phase velocity and the lower bound of
Corollary~\ref{cor:exp_lower}(2) for three spectra: both grow like $t$ and
saturate at values of order $\pi/\dth$ (App.~\ref{app:numerics}, E7).

\begin{figure}[t]\centering
\includegraphics[width=\linewidth]{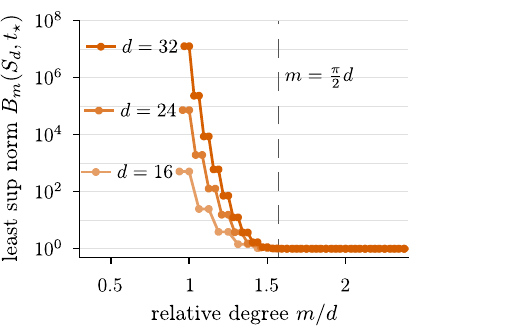}
\caption{E10(a): minimal sup norm $B_m(S_d,t_\star)$ of exact interpolants of
degree $m$ for equispaced spectra with $d=16,24,32$ (light to dark), against
$m/d$. It falls from $\Lam$ at $m=d-1$ to $B_m\le1.05$ at the threshold
$m\approx\frac\pi2d$ of Proposition~\ref{prop:half} (dashed).}
\label{fig:profile}
\end{figure}

\begin{proposition}[Equispaced spectra: the threshold $\pi/2$]\label{prop:half}
Let $S_d$ be the equispaced set of Proposition~\ref{prop:equi} with $d$ even, so
that $\dth=2\arcsin\frac1{d-1}$.
\begin{enumerate}[label=(\alph*)]
    \item $B_m(S_d,t_\star)\ge1/\sin(m\dth/2)$ whenever $m\dth<\pi$. A bounded-by-one exact interpolant therefore needs degree $m\ge\pi/\dth=\frac\pi2(d-1)(1-O(d^{-2}))$.
    \item By Proposition~\ref{prop:alias}, for all $t$ and fixed $\eps$, $m^*(S_d,t,\eps)\le\frac\pi2(d-1)(1+o(1))$ as $d\to\infty$.
    \item (Phantom nodes.) If $S_d\subseteq S'_N\subset[-1,1]$, $N/d\to c$ and $\Lambda_{S'_N}^{1/N}\to1$, then $c\ge\pi/2$.
\end{enumerate}
\end{proposition}
Proof in App.~\ref{app:lower}. Parts (a), (b) show that the ratio $\pi/2$, which
potential theory gives for augmented node sets in (c), is the exact threshold for
bounded interpolation of the resonant data up to the accuracy $\eps$ (exact interpolation in (a), $\eps$-approximation in (b)). The profile $B_m(S_d,t_\star)$,
computed by linear programming, is shown in Fig.~\ref{fig:profile}: it falls
from $\Lam$ to within a few per cent of $1$ between $m=d-1$ and $m\approx\frac\pi2d$
(App.~\ref{app:numerics}, E10(a), Table~\ref{tab:profile}).

\subsection{Choosing a route in practice}\label{sec:routechoice}

All routes consist of classical preprocessing on the $d$ nodes, in time
$\mathrm{poly}(d,m,\log\frac1\eps,\log(2+|t|))$ for a route of degree $m$, followed by one circuit whose
cost is $4m$ queries for a polynomial of degree $m$ and sup norm $B\le1$, and
$\approx2\pi mB$ for $B>1$ (App.~\ref{app:bookkeeping}). Since the preprocessing is
cheap for every route, one may compute all candidates for the given $S$, $t$ and
$\eps$ and run the least expensive. Their costs depend on different invariants
of $S$:
\begin{itemize}
\item \emph{Minimal degree} (Theorem~\ref{thm:min}): $\approx2\pi(d-1)\Lam$,
independent of $t$ and $\eps$. It is the cheapest route when $\Lam$ is small and $d$ is moderate (for Chebyshev roots, up to $d=26$, where its cost stays below the floor $4\cdot128$ of the dual-certificate route), for
instance $O(\log d)$ for Chebyshev-like spectra, for which $\dth\approx\pi/d$:
its cost $O(d\log d)$ is then within a logarithmic factor of the lower bound
$\Theta(1/\dth)$ (Corollary~\ref{cor:decides}), and it carries no constant floor. When post-selection is acceptable
it also offers the shortest circuit, $4(d-1)$ queries per shot with success
probability $\ge\Lam^{-2}$. It is excluded when $\Lam$ is large
(Sec.~\ref{sec:equi}).
\item \emph{Dual certificate} (Theorem~\ref{thm:dual_f}): $4f_c=O(1/\dth)$, independent of $t$ and $\eps$. It is the route of choice when $\Lam$ is large.
 The proven threshold contains the floor $128$ and
the factor $4\pi$; since the construction is an explicit linear solve, the least
degree at which it succeeds for given $S$ and $t$ can be determined classically and
used instead.
\item \emph{Aliasing} (Proposition~\ref{prop:alias}): for spectra on a lattice of
spacing $\Delta$, an evolution for time $|b|\le\pi/\Delta$, i.e.\ degree
$O(|b|+\log\frac1\eps)$ (and $|b|(1+o(1))$ at fixed $\eps$) and
$2(\hat r_\eps(b)+2)\approx2|b|$ queries, with no interpolation at all; when it applies it is
usually the cheapest route.
\item \emph{Positive kernel} (Theorem~\ref{thm:kernel_f}): the only route that needs no linear solve (only one fast cosine
transform is needed), but its degree $O(L_\theta(S,f)/\eps)$ grows as the tolerance
tightens. It is competitive at loose tolerance; an eigenvalue close to $\pm1$ is no reason to prefer it, since the contraction in Theorem~\ref{thm:dual_f} removes the dependence on $\dsym$ at the price of a constant factor in the degree.
\end{itemize}
The choice of route, however, is made for a fixed encoding; the next section
shows that the choice of encoding has a larger effect on the cost.

\section{The encoding is a design variable}\label{sec:encoding}

Sections~\ref{sec:reduction}--\ref{sec:tradeoff} take the block-encoding of a
normalised $H$ as given. In practice one is given an operator $A$ and chooses
how to encode it, and the same $A$ admits infinitely many encodings. All results
above depend on the encoding only through the encoded spectrum; this section
makes that dependence explicit and shows that it is large.

\begin{definition}[Encodings and encoded spectrum]\label{def:encoded}
Let $A=A^\dagger$ with $\spec(A)\subseteq S_A=\{\lambda_1<\dots<\lambda_d\}$.
A \emph{walk encoding} $U$ of $A$ with parameters $(\alpha,c)$,
$\alpha\ge\max_j|\lambda_j-c|$, is a $(1,a,0)$-block-encoding of
$H_U=(A-cI)/\alpha$. Its \emph{encoded spectrum} is
$S_U=(S_A-c)/\alpha\subset[-1,1]$ and its encoded eigenphases are
$\pm\arccos x$, $x\in S_U$, the eigenphases of the qubitised walk operator. A
\emph{time-evolution encoding} with step $\tau$ is the unitary
$O_\tau=e^{-i\tau A}$, with inverse and controlled versions; its encoded
eigenphases are $-\tau\lambda_j\bmod2\pi$, and $\delta_\tau$ denotes their
minimal separation on $\R/2\pi\Z$.
\end{definition}

Standard constructions give different parameters for the same $A$: sparse
access, or a Szegedy walk, for the adjacency matrix of a regular graph has
$\alpha$ equal to the degree of the graph and $c=0$ \cite{Szegedy04,GSLW19}; a linear combination of Pauli strings
has $\alpha$ equal to the one-norm of the coefficients \cite{CW12,BCCKS15};
adding $-cI$ by a further LCU with the identity changes $c$ at the price
$\alpha\to\alpha+|c|$; symmetry shifts change both \cite{Loaiza23,LI23}; and
when time evolution is the primitive, the natural oracle is $O_\tau$.

\begin{lemma}[Transfer to the encoded spectrum]\label{lem:transfer}
For a walk encoding $U$ and every $f$ on $S_A$, $f(A)=f_U(H_U)$ with
$f_U(x)=f(\alpha x+c)$; in particular $e^{-itA}=e^{-itc}e^{-i(\alpha t)H_U}$.
Hence every statement of Secs.~\ref{sec:reduction}--\ref{sec:tradeoff} holds for
$U$ with $S$ replaced by $S_U$ and $t$ by $\alpha t$. In particular the
$t$-uniform costs
\begin{align*}
Q_{\min}(U)&=(2k+1)\cdot4(d-1)\\
&\le2(d-1)\bigl(\pi\Lambda_{S_U}+4\bigr), \\
Q_{\rm ker}(U)&=4\bigl\lceil\pi^3/(2\eps\,\dth(S_U))\bigr\rceil,\\
Q_{\rm bdd}(U)&=4f_c,\\
&\qquad f_c\ge\max\bigl(128,4\pi/\hat\delta(S_U)\bigr),\\
Q_{\rm alias}(U)&=2\bigl(\hat r_\eps(\pi\alpha/\Delta)+2\bigr)\\
&\qquad\text{if }S_A\subset\lambda_1+\Delta\Z
\end{align*}
of Theorems~\ref{thm:min}, \ref{thm:kernel_f},~\ref{thm:dual_f} ($k$ as in Theorem~\ref{thm:min} with $\Lam=\Lambda_{S_U}$, $f_c$ the least such even integer) and Proposition~\ref{prop:alias}, and the lower bound
$\Lc(U)=(1-\eps)/\sin(\dth(S_U)/2)$ of Corollary~\ref{cor:decides}(a), depend on
$U$ only through $S_U$. Here $\hat r_\eps$ is the odd truncation order of Proposition~\ref{prop:sym}; the truncation is divided by $1+\tau$, with $\tau\le\eps$ its tail bound, so that the accuracy is $2\eps$. $Q_{\min}$ and $Q_{\rm bdd}$ are exact; $Q_{\rm ker}$ and $Q_{\rm alias}$ are the costs of block-encodings with error $\eps$ and $2\eps$ and subnormalisation one (as unitary circuits with error of order $\eps$ they cost $12\lceil\pi^3/(2\eps\,\dth(S_U))\rceil$ and $2(\hat r_{\eps^2/4}(\pi\alpha/\Delta)+2)$; App.~\ref{app:bookkeeping}, B.6).
\end{lemma}
The proof is immediate from Lemma~\ref{lem:reduction}: the phase $e^{-itc}$ is
global, and the suprema over $t$ absorb the rescaling $t\to\alpha t$. We call
\begin{gather}
\Qc(U)=\min\{Q_{\min}(U),Q_{\rm bdd}(U),Q_{\rm alias}(U)\},\label{eq:merit}\\
\Lc(U)\le\sup_tQ(U,t,\eps)\le\Qc(U),\notag
\end{gather}
the \emph{figure of merit} of the encoding: $\Qc(U)$ is achievable by the routes
of this paper, $\Lc(U)$ is necessary for every algorithm that uses $U$ as a black
box, and both are computed classically from $S_U$ in $\mathrm{poly}(d)$ time
(Sec.~\ref{sec:cert}). In \eqref{eq:merit} the cost $Q(U,t,\eps)$ is understood in the block-encoding sense
of Theorem~\ref{thm:query_f}, in which $\Lc(U)$ also holds; when the minimum is
$Q_{\rm alias}$ the accuracy is $2\eps$, and as a unitary circuit with error $\eps$
the aliasing route costs $2(\hat r_{\eps^2/4}(\pi\alpha/\Delta)+2)$. The kernel route does not enter $\Qc(U)$: since $Q_{\rm ker}<Q_{\rm bdd}$ means $\pi^3/(2\eps\,\dth)<f_c$ up to the rounding of both sides, it is cheaper than $Q_{\rm bdd}$ only for
$\eps>\min\bigl(\pi^2\hat\delta/(8\dth),\,\pi^3/(256\,\dth)\bigr)$, and as a unitary circuit ($12m$ queries, error $\sqrt7\,\eps$) only for errors $3\sqrt7\approx7.9$ times larger. Since $\hat\delta\ge\sqrt2\sin(\dth/2)\ge\sqrt2\,\dth/\pi$ (Theorem~\ref{thm:dual_f}), the first term is at least $\pi/(4\sqrt2)\approx0.56$ for every $S_U$, so that, unless the floor $f_c=128$ is active, this
means accuracies of order one. In the tables and figures below that involve $Q_{\rm bdd}$, $\hat\delta=\dsym$, except in Fig.~\ref{fig:encodings}a for $0<r<1.07\times10^{-3}$ and in the example of a node close to $1$ discussed below, where $\hat\delta=\delta^*$. The standard accounting---the degree of a polynomial
approximating $f_U$ on $[-1,1]$, e.g.\ $O(\alpha t+\log\frac1\eps)$ for
simulation at fixed $t$---depends on $\alpha$ linearly and not at all on where
$S_U$ lies inside $[-1,1]$.

\paragraph{Symmetric encoded spectra.} If $S_U=-S_U$, Proposition~\ref{prop:sym}
applies to the three interpolation routes for $e^{-i(\alpha t)x}$
(Remark~\ref{rem:sym}), and their costs become $(2k+1)\cdot2(\hat m+2)$ for the
minimal-degree route and $2(\hat m+2)$ for the other two, $\hat m$ being the
least odd integer not below the degree: $2(f_c+3)=262$ instead of $512$ at the
floor $f_c=128$. This is the case of the unshifted encodings of
Table~\ref{tab:alpha} and of the Chebyshev and equispaced examples, but not of
the shifted encodings of that table nor of the walk encodings of
Sec.~\ref{sec:johnson}.

\subsection{Three levers}

An encoding fixes three things: the subnormalisation $\alpha$, the shift $c$, and
the oracle through which $A$ enters. Each moves the encoded eigenphases, and
therefore changes the cost of the polynomial that implements $f(A)$, in either
direction. We discuss them in turn.

\begin{figure*}[t]\centering
\includegraphics[width=\textwidth]{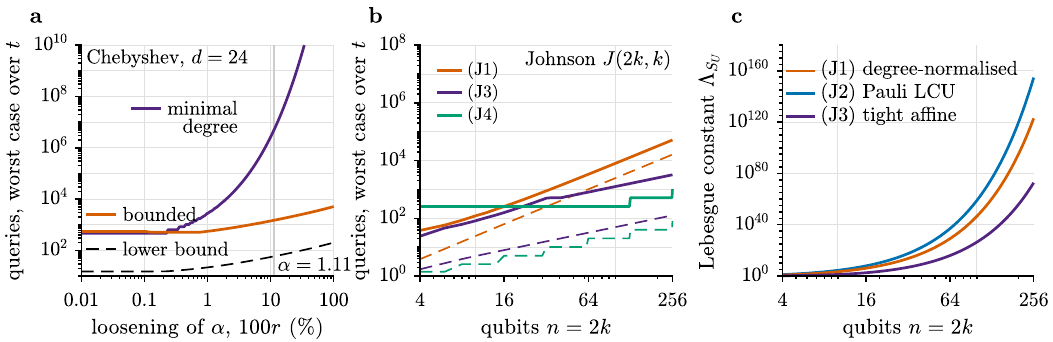}
\caption{The encoding sets the cost. (a)~Operator with the $d=24$ Chebyshev root
set as spectrum, encoded with subnormalisation $\alpha=\cos\frac\pi{48}\,(1+r)$;
horizontal axis $100r$. Proven costs of the minimal-degree and bounded routes (the latter with $\hat\delta$, Theorem~\ref{thm:dual_f}) and
the query lower bound $\Lc$ ($\eps=10^{-2}$, dashed), worst case over $t$. The
grey line marks $\alpha=1.11$; for $100r<0.24$ the two routes differ by $11$--$18\%$ ($460$ against $512$--$544$ queries) and their curves nearly coincide. (b)~All-to-all XY model on $n=2k$ qubits at half
filling (Johnson graph $J(2k,k)$): least proven cost (solid) and lower bound
(dashed) for the degree-normalised walk (J1), the tight affine walk (J3) and the
time-evolution oracle (J4); the last counts queries to $e^{-i\tau A}$. Aliasing
uses $\eps=10^{-6}$. (c)~Lebesgue constant of the encoded spectrum for the walk
encodings (J1)--(J3): beyond a few qubits the minimal-degree route is excluded in
all of them. Numerical details: E11 in App.~\ref{app:numerics}.}
\label{fig:encodings}
\end{figure*}

\paragraph{Subnormalisation ($\alpha$).} Increasing $\alpha$ moves the encoded spectrum away
from $\pm1$, where $\arccos$ stretches gaps ($d\theta/dx=-1/\sqrt{1-x^2}$), and
forces interpolants to extrapolate to the ends of $[-1,1]$. For spectra that
cluster at the edges this is expensive (Table~\ref{tab:alpha}, and
Fig.~\ref{fig:encodings}a, where $\alpha=\cos\frac\pi{48}\,(1+r)$ is loosened from
its tight value by the relative amount $r$). For the $d=24$ Chebyshev roots, $\alpha=1.11$ raises
$\Lambda_{S_U}$ from $2.99$ to $3.3\times10^4$, shrinks $\dth$ from $0.131$ to
$0.034$, multiplies the lower bound $\Lc$ by $3.85$ (from $15.1$ to $58.3$) and
the best proven cost $\Qc$ by $3.2$ (from $460$ to $1488$); with the measured
threshold of the dual-certificate construction the cost goes from $192$ to $632$. Linear accounting would predict a factor
$1.11$. The bounded route overtakes the minimal-degree route as soon as $\Lambda_{S_U}$ exceeds $1/\sin\frac\pi{10}=3.24$, where amplification needs seven uses instead of five ($644$ against $512$ queries): this happens for $\alpha\ge1.00023$, a
loosening of $0.24\%$ from the tight value ($\alpha=1$ itself is at $0.21\%$). Tightening instead, $\alpha=\cos\frac\pi{48}$ (outermost
roots at $\pm1$) gives $\Lambda_{S_U}=2.56$ and the same $\Qc=460$ as $\alpha=1$. In general the minimal-degree route is the cheaper of the two if and only if $(2k+1)(d-1)<f_c$; for Chebyshev roots at $\alpha=1$ this holds up to $d=26$ ($20(d-1)\le500$ queries against the floor $4\cdot128=512$ of the bounded route, and $520$ against $512$ at $d=27$). The threshold comes from the proven floor $f_c=128$: with the measured threshold the bounded route is already the cheaper one at $d=24$ ($192$ against $460$ queries).

The effect can have either sign, and depends on the route. The contraction in Theorem~\ref{thm:dual_f} uses it in the favourable direction, at the level of the polynomial: when
an eigenvalue lies close to $\pm1$ it nearly collides with its mirror image, so
$\dsym\ll\dth$, and loosening $\alpha$ separates them. For the $d=16$ Chebyshev
roots with the outermost node moved to $\theta=0.005$, $\alpha=1$ gives $\dsym=0.010$, for which the first part of Theorem~\ref{thm:dual_f} needs
$4\cdot2\lceil2\pi/\dsym\rceil=5032$ queries, whereas $\alpha=1.05$ gives $\dsym=\dth=0.0996$ and
$Q_{\rm bdd}=512$. The contraction reaches the same count without changing the encoding: at $\alpha=1$, $\hat\delta=\delta^*=0.139$ and $Q_{\rm bdd}=512$; but the minimal-degree route, with $\Lambda_{S_U}=2.72$ at
$\alpha=1$ ($300$ queries), stays the cheapest. The same near-collision occurs in
Fig.~\ref{fig:encodings}a just beyond the tight value of $\alpha$, where a node
leaves $\pm1$: at relative loosening $r=10^{-4}$, $\dsym=0.028$ alone would give $1784$ queries, whereas $\hat\delta=\delta^*=0.093$ gives $Q_{\rm bdd}=544$, the value shown in the figure for $r<1.1\times10^{-3}$.

\paragraph{Shift ($c$).} A shift by LCU with the identity costs subnormalisation,
$\alpha\to\alpha+|c|$. For a symmetric spectrum it only moves one edge further
inside: at equal $\alpha$ the shifted encodings of Table~\ref{tab:alpha} are
worse than the unshifted ones ($\Lc=54.4$ against $40.7$ at $\alpha=1.05$). For
an asymmetric spectrum a shift is needed to bring both ends to $\pm1$
(Sec.~\ref{sec:johnson}); whether it is affordable depends on how the encoding is
built (Remark~\ref{rem:conversion}).

\paragraph{Oracle.} For the time-evolution oracle the eigenphases are
$\psi_j=-\tau\lambda_j$ on the circle, without the $\arccos$ map and without
mirror images, and the constructions of Sec.~\ref{sec:tradeoff} apply to them
directly.

\begin{proposition}[Time-evolution oracle]\label{prop:evol}
Let $\spec(A)\subseteq S_A$, let the phases $-\tau\lambda_j$ be distinct modulo
$2\pi$ with minimal separation $\delta_\tau$, and count queries to $O_\tau$,
$O_\tau^\dagger$ and their controlled versions.
(a)~For every $f$ with $|f|\le1$ on $S_A$ and every even
$f_c\ge\max(128,4\pi/\delta_\tau)$, $f(A)$ has a $(1,1,\zeta)$-block-encoding
with $2f_c$ queries, $f_c$ to controlled-$O_\tau$ and $f_c$ to controlled-$O_\tau^\dagger$; as for the walk, no amplification is needed if $|f|=1$ on $S_A$.
(b)~A black-box circuit that implements $e^{-itA}$ to accuracy $\eps$ for every
$A$ with $\spec(A)\subseteq S_A$ needs
$N_{\rm q}\ge(|\sin\frac{t(\lambda_k-\lambda_j)}2|-\eps)/|\sin\frac{\tau(\lambda_k-\lambda_j)}2|$
for every pair, hence $\sup_tN_{\rm q}\ge(1-\eps)/\sin(\delta_\tau/2)$.
(c)~If $S_A\subseteq\lambda_1+\Delta\{0,\dots,N-1\}$, then $\tau=2\pi/(N\Delta)$
gives $\delta_\tau\ge2\pi/N$, and $O(N)$ queries suffice for every $t$.
\end{proposition}
The proof (App.~\ref{app:encoding}) repeats those of Theorems~\ref{thm:dual_f}
and \ref{thm:query_f}: Fact~\ref{fact:dual} is applied to the phases themselves,
without symmetrisation, and Fact~\ref{fact:gqsp} is applied to $O_\tau$ itself
rather than to a walk operator that costs two queries, hence the factor $2$
instead of $4$; the hybrid argument uses the oracle distance
$2|\sin\frac{\tau(\lambda_k-\lambda_j)}2|$. The two oracles favour different
spectra. Each maps the eigenvalues to phases in its own way,
$\lambda\mapsto\arccos\lambda$ for the walk and $\lambda\mapsto-\tau\lambda$ for
$O_\tau$, and the cost is smallest when the phases are equispaced: the walk does
this for Chebyshev roots, $\theta_j=(2j-1)\pi/(2d)$, and $O_\tau$ for arithmetic
spectra with $\tau=2\pi/(d\Delta)$. For $d=24$, the Chebyshev roots have
$\Lc=15.1$ with the walk and $37.2$ with $O_\tau$ at $\tau=2\pi/(\lambda_d-\lambda_1+\delta_S)$, the step that maximises $\delta_\tau$ among those without wrap-around (longer steps, which wrap the phases around the circle as in (J4) of Sec.~\ref{sec:johnson}, can enlarge $\delta_\tau$ at the price of a longer evolution per query: $\delta_\tau=0.110$, $\Lc=18.0$ at $\tau=8.517$ and $\delta_\tau=0.177$, $\Lc=11.2$ at $\tau=964.055$); the equispaced nodes have $\Lc=22.8$ with the walk, where
$\Lambda_S=7.3\times10^4$ excludes the minimal-degree route and aliasing gives
$\Qc=114$ ($\eps=10^{-6}$; $138$ as a unitary circuit), and $\Lc=7.58$ with $O_\tau$, where $2\cdot128=256$
queries suffice for every $t$ (measured threshold $f_c=24$). Queries to
different oracles are not comparable without a model of their gate cost; the
comparison only shows which spectra each oracle favours.

\begin{remark}[Conversions do not beat the source encoding]\label{rem:conversion}
A circuit that builds an encoding $U_2$ from queries to $U_1$ and then runs a
$U_2$-algorithm is itself a $U_1$-algorithm, so $\Lc(U_1)$ bounds it. If each use
of $U_2$ costs $c_{12}$ queries to $U_1$, at an accuracy that keeps the composite
circuit within $\eps$, then $c_{12}\ge\Lc(U_1)/\Qc(U_2)$. Choosing an encoding is
therefore a decision about how $A$ is compiled into gates, not about
query-level post-processing of a given encoding. The figure of merit of Eq.~\eqref{eq:merit} compares encodings that are available at comparable gate cost;
it says nothing about that gate cost (Sec.~\ref{sec:disc}).
\end{remark}

\begin{table*}[t]\centering\small
\resizebox{\textwidth}{!}{%
\begin{tabular}{@{}lcrcrrrrl@{}}
\toprule
encoding & $\Lambda_{S_U}$ & $\dth$ & $\Lc$ & $Q_{\min}$ & $Q_{\rm bdd}$ proven & $Q_{\rm bdd}$ measured & $\Qc$ & best route\\
\midrule
$\alpha=\cos\frac\pi{48}$ (tight) & 2.56 & 0.1312 & 15.1 & 460 & 512 & 192 & 460 & minimal degree\\
$\alpha=1$ & 2.99 & 0.1309 & 15.1 & 460 & 512 & 192 & 460 & minimal degree\\
$\alpha=1.001$ & 4.17 & 0.1221 & 16.2 & 644 & 512 & 192 & 512 & bounded\\
$\alpha=1.01$ & 25.5 & 0.0859 & 23.1 & 3772 & 592 & 248 & 592 & bounded\\
$\alpha=1.05$ & $1.1\times10^3$ & 0.0487 & 40.7 & $1.6\times10^5$ & 1040 & 432 & 1040 & bounded\\
$\alpha=1.11$ & $3.3\times10^4$ & 0.0339 & 58.3 & $4.8\times10^6$ & 1488 & 632 & 1488 & bounded\\
$\alpha=1.25$ & $5.9\times10^6$ & 0.0223 & 88.6 & $8.5\times10^8$ & 2256 & 960 & 2256 & bounded\\
$\alpha=2$ & $9.3\times10^{12}$ & 0.0098 & 201.6 & $1.3\times10^{15}$ & 5120 & 2176 & 5120 & bounded\\
$\alpha=1.05$, $c=0.05$ & $2.0\times10^4$ & 0.0364 & 54.4 & $2.9\times10^6$ & 1384 & 592 & 1384 & bounded\\
$\alpha=1.11$, $c=0.11$ & $2.3\times10^6$ & 0.0252 & 78.5 & $3.3\times10^8$ & 2000 & 848 & 2000 & bounded\\
\bottomrule
\end{tabular}}
\caption{Encodings of an operator whose spectrum is the $d=24$ Chebyshev root
set, $S_U=(S-c)/\alpha$. $\Lc=(1-\eps)/\sin(\dth/2)$ with $\eps=10^{-2}$ is
necessary for every algorithm (worst case over $t$); $Q_{\min}$ and
$Q_{\rm bdd}$ are the proven costs of Lemma~\ref{lem:transfer}; ``measured'' is $4f_c$ with the least $f_c$ on the scan grid of E11 ($f_c=r\pi/\dsym$, $\Delta r=0.05$) for which the squared-Fej\'er construction has sup norm $\le1$ for 24 random $t\in[0,10^4]$ (a sample: other $t$ can require the next grid value); $\Qc$ is the least proven cost. Here
$\dsym=\dth$ in every row. The last two rows shift by LCU with the identity,
$\alpha=1+c$.}
\label{tab:alpha}
\end{table*}

\section{A worked example: the Johnson graph}\label{sec:johnson}

\paragraph{The model.} Let $A=\sum_{i<j}(\sigma^+_i\sigma^-_j+\sigma^-_i\sigma^+_j)
=\frac12\sum_{i<j}(X_iX_j+Y_iY_j)$ act on $n=2k$ qubits, restricted to the
subspace of Hamming weight $k$ (half filling), which it preserves. In the basis
of $k$-subsets of $\{1,\dots,2k\}$, $A$ is the adjacency matrix of the Johnson
graph $J(2k,k)$, a distance-regular graph of valency $k^2$ and diameter $k$. With the total spin
$\mathbf S=\frac12\sum_i\boldsymbol\sigma_i$ one has
$A=S_x^2+S_y^2-\frac n2=\mathbf S^2-S_z^2-\frac n2$, and $S_z=0$ at half filling, so
\begin{equation}\label{eq:johnspec}
\begin{gathered}
\spec(A)=\{\lambda_s:\ s=0,\dots,k\},\\
\lambda_s=s(s+1)-k,\qquad d=k+1,
\end{gathered}
\end{equation}
in agreement with the intersection-matrix eigenvalues $k(m-k)-j(m+1-j)$ for
$m=2k$, $s=k-j$ (Sec.~\ref{sec:examples}). The spectrum is neither Chebyshev nor
arithmetic, but it lies on the lattice $-k+2\Z$, so aliasing applies.
$J(2k,k)$ is permutation invariant and $e^{-itA}$ is fast-forwardable by the
Schur transform \cite{BCH06}; we use it because its spectrum is explicit and its
natural encodings differ, not as a new fast-forwardable model.

\paragraph{Four encodings.}
(J1)~\emph{Degree-normalised walk}: sparse access or Szegedy walk, $\alpha=k^2$,
$c=0$, so $S_U\subset[-\frac1k,1]$.
(J2)~\emph{Pauli LCU}: $\alpha=\frac12\cdot2\cdot\binom{2k}2=k(2k-1)$, $c=0$,
so $S_U\subset[-\frac1{2k-1},\frac k{2k-1}]$.
(J3)~\emph{Tight affine}: $\alpha=\frac{k(k+1)}2$, $c=\frac{k(k-1)}2$, so the hull
of $S_U$ is $[-1,1]$.
(J4)~\emph{Time evolution}: $O_\tau=e^{-i\tau A}$ with $\tau=\pi/2^r$, $2^r$ the
least power of two $\ge k+1$.

\begin{proposition}[Encodings of $J(2k,k)$]\label{prop:johnson}
Let $k\ge2$.
(a)~For (J1), $\dth\le2/(k\sqrt{k^2-1})$, so every algorithm using (J1) needs
$\sup_tN_{\rm q}\ge(1-\eps)(k^2-1)$ queries. For (J2), $\dth\le1/(k\sqrt{k(k-1)})$, so
every algorithm using (J2) needs $\sup_tN_{\rm q}\ge2(1-\eps)k(k-1)$. For both, aliasing
gives $O(k^2+\log\frac1\eps)$.
(b)~For (J3), the encoded nodes are $x_s=\frac{2s(s+1)}{k(k+1)}-1$, with
$\pi-\theta_s=2\arcsin\sqrt{s(s+1)/(k(k+1))}$, and
\[
\frac2{\sqrt{k(k+1)}}\le\dth=\dsym\le2\arcsin\sqrt{\frac2{k(k+1)}}.
\]
Hence $e^{-itA}$ is implemented exactly, for every $t$, with
$4\max\bigl(128,2\pi\sqrt{k(k+1)}+2\bigr)=O(k)$ queries, and every algorithm
using (J3) needs $\sup_tN_{\rm q}\ge(1-\eps)\sqrt{k(k+1)/2}$.
(c)~For (J4), the phases $-\tau\lambda_s$ are distinct multiples of $2\pi/2^r$ up
to a common offset, so $\delta_\tau\ge2\pi/2^r>\pi/(k+1)$, and $e^{-itA}$ is
implemented exactly with at most $2\max(128,4(k+1))=O(k)$ queries to $O_\tau$;
every algorithm needs $\sup_tN_{\rm q}\ge(1-\eps)(k+1)/\pi$.
\end{proposition}
Proof in App.~\ref{app:encoding}; part (c) rests on the fact that the triangular
numbers $s(s+1)/2$, $0\le s<2^r$, are distinct modulo $2^r$
(Lemma~\ref{lem:triangular}). With $n=2k$, the necessary query count is
$\Theta(n^2)$ for (J1) and (J2) and $\Theta(n)$ for (J3) and (J4).

\begin{table*}[t]\centering\footnotesize\setlength{\tabcolsep}{4pt}
\resizebox{\textwidth}{!}{%
\begin{tabular}{@{}lccrrrrrrr@{}}
\toprule
encoding & $(\alpha,c)$ & range & gap & $\Lambda_{S_U}$ & $\Lc$ & $Q_{\min}$ & $Q_{\rm bdd}$ proven/meas. & $Q_{\rm alias}$ & $\Qc$\\
\midrule
(J1) degree & $(225,0)$ & $[-0.067,1]$ & $8.91\times10^{-3}$ & $5.2\times10^{12}$ & 222 & $4.9\times10^{14}$ & 5648 / 2336 & 790 & 790\\
(J2) Pauli LCU & $(435,0)$ & $[-0.034,0.517]$ & $4.60\times10^{-3}$ & $2.0\times10^{16}$ & 430 & $1.9\times10^{18}$ & 10\,928 / 4648 & 1466 & 1466\\
(J3) tight affine & $(120,105)$ & $[-1,1]$ & $0.1335$ & $1.9\times10^{6}$ & 14.8 & $1.8\times10^{8}$ & 512 / 184 & 442 & 442\\
(J4) $e^{-i\tau A}$, $\tau=\frac\pi{16}$ & --- & $\mathbb Z_{16}$ phases & $0.3927$ & --- & 5.07 & --- & 256 / 32 & --- & 256\\
\bottomrule
\end{tabular}}
\caption{The four encodings of the half-filled all-to-all XY model on $n=30$
qubits ($J(30,15)$, $d=16$). ``Gap'' is $\dth=\dsym$ for (J1)--(J3) and
$\delta_\tau=2\pi/16$ for (J4). $\Lc$ uses $\eps=10^{-2}$, $Q_{\rm alias}$
$\eps=10^{-6}$. ``Measured'' is $4f_c$ (walk) or $2f_c$ ($O_\tau$) with the least $f_c$ on the scan grid of E11 for which the squared-Fej\'er construction has sup norm $\le1$ for 64 values
of $t\in[0,\pi)$, which covers all $t$ up to a global phase since every gap of
$\spec(A)$ is even. $Q_{\rm alias}$ is the cost of a block-encoding with error $2\eps$ (Lemma~\ref{lem:transfer}); as unitary circuits with error $\eps$ the aliasing routes cost $842$, $1534$ and $490$ queries (Eq.~\eqref{eq:merit} and the text below it), which leaves the best route of each row unchanged. (J4) counts queries to $e^{-i\tau A}$.}
\label{tab:johnson}
\end{table*}

Table~\ref{tab:johnson} gives $n=30$ and
Fig.~\ref{fig:encodings}b,c the scaling. The Lebesgue constant separates the
encodings by ten orders of magnitude ($1.9\times10^6$ for (J3),
$2.0\times10^{16}$ for (J2)), and in every walk encoding it rules out the
minimal-degree route: here $\Lambda$ serves as the diagnostic discussed in Sec.~\ref{sec:disc}: it indicates whether an encoding suits the minimal-degree route. The lower bounds differ by a factor $15$ between (J1) and
(J3) at $n=30$, and by a factor of order $k$ in general.

The constants work against the bounded
route at small sizes, and the best proven route changes with $k$. Within (J3)
it is the minimal-degree route for $k=2$, aliasing for $3\le k\le16$, and the
bounded route from $k=17$, where the cost of aliasing passes the floor
$4\cdot128=512$ of the bounded route (as unitary circuits, aliasing is the best route for $4\le k\le15$); within (J1) it is aliasing for every
$k$. Between encodings, $\Qc(\mathrm{J1})/\Qc(\mathrm{J3})$
is $1.5$ at $k=5$, $1.8$ at $k=15$, $3.9$ at $k=30$ and $16$ at $k=128$. The
stronger statement, that (J3) beats \emph{every} algorithm using (J1),
$\Lc(\mathrm{J1})>\Qc(\mathrm{J3})$, holds from $k=26$ ($n=52$) with the
proven constants.
By Remark~\ref{rem:conversion}, any procedure that builds (J3)
from (J1) must then spend $\Omega(k)$ queries to (J1) per use. (J4) costs
$2\cdot128=256$ queries to $e^{-i\tau A}$ for $k\le63$ (measured $f_c=16$ at
$k=15$, i.e.\ $32$ queries).

For a fixed operator,
the query cost of $e^{-itA}$ for all $t$ changes in scaling, from $\Theta(n^2)$
to $\Theta(n)$, with the encoding, and the change is predicted by the encoded
eigenphase gap. Whether (J3) or (J4) can be compiled at a gate cost per query
comparable to (J1) is a separate question that the example does not answer.

\section{Robustness: approximate fast-forwarding}
\label{sec:robust}

\subsection{Perturbed Hamiltonians: spectral bands}
\label{sec:bands}

We now consider perturbed Hamiltonians. Let $H_0$ have $d$ distinct eigenvalues $S_0 = \{\lambda_1 < \dots < \lambda_d\} \subset [-1,1]$, and consider a perturbed Hamiltonian
\begin{equation}
  \begin{gathered}
  H = H_0 + \eta V,\\
  \|V\| \le 1, \quad \|H\| \le 1, \quad [H_0, V] \ne 0,
  \end{gathered}
\end{equation}
with perturbation strength $\eta > 0$. Typically the perturbation splits the exponential degeneracies of $H_0$, so the number of distinct eigenvalues of $H$ jumps to $\Theta(2^n)$ and no low-degree annihilating polynomial survives; moreover, for generic $V$, $H$ is not efficiently diagonalisable. Instead of individual eigenvalues we therefore track \emph{spectral bands}: by Weyl's inequality, $\operatorname{spec}(H)$ lies inside the $\eta$-neighbourhood
\begin{equation}
  S_{0,\eta} := \bigcup_{j=1}^{d} \bigl([\lambda_j - \eta,\, \lambda_j + \eta] \cap [-1, 1]\bigr).
\end{equation}
Any polynomial built from the \emph{unperturbed} spectrum $S_0$ that stays controlled across $S_{0,\eta}$ therefore remains accurate on $H$, with query cost governed solely by the unperturbed invariants.

We define the outermost band edge $x_b := \min\{1,\max_j |\lambda_j| + \eta\}$ (the bounds below that contain $1/\sqrt{1-x_b^2}$ are vacuous when $x_b=1$), and for any polynomial $p$ we denote the maximum of $|p'|$ on $S_{0,\eta}$ by
\begin{equation}
  D_p(\eta) := \max_{x \in S_{0,\eta}} |p'(x)|.
\end{equation}

\begin{theorem}[Band error and time horizon for $e^{-itH}$]
\label{thm:band}
Let $H = H_0 + \eta V$ with $\operatorname{spec}(H_0) \subseteq S_0$, $|S_0| = d$, $\|V\| \le 1$, and $\|H\| \le 1$. For any polynomial $p \in \mathbb{C}[x]$ with node error $\xi_p(t) := \max_{1 \le j \le d} |p(\lambda_j) - e^{-it\lambda_j}|$,
\begin{equation}
  \|p(H) - e^{-itH}\| \le \xi_p(t) + \eta\bigl(|t| + D_p(\eta)\bigr).
  \label{eq:band_general_exp}
\end{equation}
Specialising to the three constructions on $S_0$:
\begin{enumerate}
  \item[(a)] \textbf{Minimal-degree interpolant (Theorem \ref{thm:min})} For $q_t = I_{S_0}[e^{-itx}]$ of degree $\le d-1$, $\xi_{q_t}(t) = 0$ and Markov's inequality gives $D_{q_t}(\eta) \le (d-1)^2 \Lambda_{S_0}$, so
  \begin{equation}
    \|q_t(H) - e^{-itH}\| \le \eta\bigl(|t| + (d-1)^2 \Lambda_{S_0}\bigr).
  \end{equation}
  Thus the circuit of Theorem~\ref{thm:min} built for $S_0$ and run on a block-encoding of $H$ approximates $e^{-itH}$ within $\eps+O(\eps^2)$ for all $|t| \le \eps/\eta - (d-1)^2 \Lambda_{S_0}$ at the $t$-independent cost $O(d\Lambda_{S_0})$, even though $H$ may have $\Theta(2^n)$ distinct eigenvalues.
  \item[(b)] \textbf{Positive-kernel approximant (Theorem \ref{thm:kernel_f})} For the degree-$m$ polynomial $q$ applied to $e^{-itx}$, $\|q\|_\infty \le 1$, $\xi_q(t) \le \frac{\pi^2 V(S_0, t)}{2(m+2)}$, and Bernstein's inequality gives $D_q(\eta) \le m / \sqrt{1 - x_b^2}$, yielding
  \begin{equation}
    \begin{aligned}
    \|q(H) - e^{-itH}\| &\le \frac{\pi^2 V(S_0, t)}{2(m+2)}\\
    &\quad+ \eta\left(|t| + \frac{m}{\sqrt{1 - x_b^2}}\right).
    \end{aligned}
    \label{eq:band_kernel_exp}
  \end{equation}
  \item[(c)] \textbf{Dual-certificate exact interpolant (Theorem \ref{thm:dual_f})} For the degree-$\le f_c$ polynomial $p_t$  applied to $e^{-itx}$, $\xi_{p_t}(t) = 0$, $\|p_t\|_\infty \le 1$, and $D_{p_t}(\eta) \le f_c / \sqrt{1 - x_b^2}$, giving
  \begin{equation}
    \|p_t(H) - e^{-itH}\| \le \eta\left(|t| + \frac{f_c}{\sqrt{1 - x_b^2}}\right).
    \label{eq:band_dual_first_exp}
  \end{equation}
  Moreover, because the dual-certificate trigonometric polynomial $\tilde q(\theta)=p_t(\cos\theta)$ satisfies $\tilde{q}'(\pm\theta_j) = 0$ at every node, a second-order Taylor expansion in $\theta = \arccos x$ sharpens the band error to
  \begin{equation}
    \|p_t(H) - e^{-itH}\| \le \eta |t| + \frac{f_c^2}{2}\,\max_{1 \le j \le d}\bigl(\Delta\theta_j(\eta)\bigr)^2,
    \label{eq:band_dual_second_exp}
  \end{equation}
  where $\Delta\theta_j(\eta) := \max_{x \in [\lambda_j-\eta, \lambda_j+\eta] \cap [-1,1]} |\arccos x - \theta_j|$. In the bulk ($x_b < 1$), $\Delta\theta_j(\eta) \le \eta/\sqrt{1 - x_b^2}$ gives an $O(f_c^2 \eta^2)$ polynomial term, whereas near the endpoints $\pm 1$ it scales as $O(f_c^2 \eta)$. Both bounds hold for either polynomial of Theorem~\ref{thm:dual_f}, each with its own $f_c$. For the contracted one, $p_t(x)=P(x\cos\vartheta)$ in the notation of Theorem~\ref{thm:dual_f}, \eqref{eq:band_dual_second_exp} holds with $\Delta\theta_j(\eta)$ replaced by $\Delta\Phi_j(\eta):=\max_x|\arccos(x\cos\vartheta)-\arccos(\lambda_j\cos\vartheta)|\le\Delta\theta_j(\eta)$ (same range of $x$), and the bulk estimate holds with $1-x_b^2$ replaced by $1-x_b^2+\tan^2\vartheta$, also when $x_b=1$: with $u:=f_c\,\eta/\sqrt{1-x_b^2+\tan^2\vartheta}$, $\Delta\Phi_j(\eta)\le u/f_c$ and
  \begin{equation}
    \begin{gathered}
    \|p_t(H) - e^{-itH}\| \le \eta |t| + \tfrac12u^2,\\
    u\le f_c\,\eta\cot\vartheta\le\frac{\sqrt2\,f_c\,\eta}{\sin(\dth(S_0)/2)},
    \end{gathered}
    \label{eq:band_dual_contr}
  \end{equation}
  so that the polynomial term is $O(f_c^2\eta^2/\dth(S_0)^2)$ for every $S_0$, including nodes at $\pm1$.
\end{enumerate}
\end{theorem}

The proof is in Appendix~\ref{app:band}.

\paragraph{Reading the bounds as circuits.} Theorem~\ref{thm:band} bounds
$\norm{p(H)-e^{-itH}}$, i.e.\ the error of the block that the circuit encodes.
For the minimal-degree route the amplification of Theorem~\ref{thm:min} turns it
into the same bound, up to second order, for the unitary circuit
(App.~\ref{app:band}, Step~4). The bounded route uses no amplification and
$p_t(H)$ is not unitary on the bands, so three readings must be distinguished.
Write $w$ for the polynomial term of the bound used, i.e.\ the right-hand side of
\eqref{eq:band_dual_first_exp}, \eqref{eq:band_dual_second_exp} or
\eqref{eq:band_dual_contr} minus $\eta|t|$ ($w=\frac12u^2$ for the last), so that
$|p_t|\ge1-w$ on the bands. (i)~The circuit of $4f_c$ queries is a block-encoding
of $e^{-itH}$ with error $\eta|t|+w$; its ancillas are found in $\ket0$ with
probability $\ge1-2w$, and the post-selected state is within $\eta|t|+2w$ of the
target. (ii)~Without post-selection, as a unitary circuit, its error is at most
$\eta|t|+w+\sqrt{2w}$, which is of first order in $f_c\eta$ for the second-order
bounds and of order $\sqrt{f_c\eta}$ for \eqref{eq:band_dual_first_exp}. (iii)~Three uses, i.e.\ $12f_c$ queries, give a unitary circuit within
$\eta|t|+(2+\sqrt3)\,w$, which keeps the second order. The same holds for the
kernel approximant of part~(b), with $4m$ and $12m$ queries and $w$ the
right-hand side of \eqref{eq:band_kernel_exp} minus $\eta|t|$
(App.~\ref{app:band}, Step~5).

\begin{figure*}[t]\centering
\includegraphics[width=\textwidth]{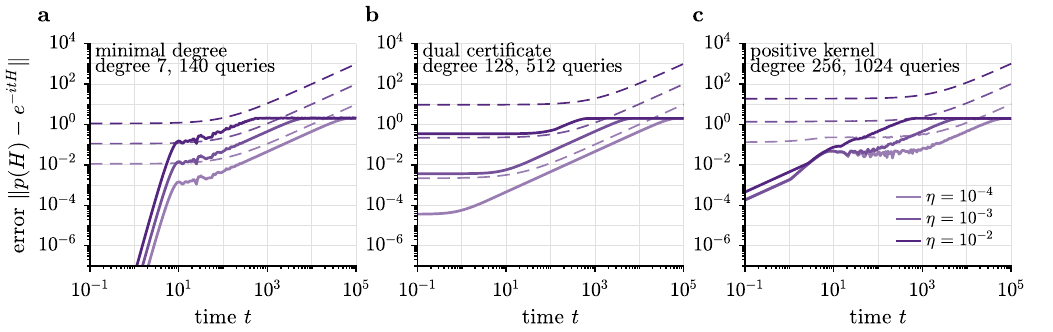}
\caption{Error $\norm{p(H)-e^{-itH}}$ of the three routes on $H=H_0+\eta V$,
$[H_0,V]\ne0$, for $\eta=10^{-4},10^{-3},10^{-2}$ (light to dark, solid), with
the bounds of Theorem~\ref{thm:band} (dashed, same shade). $\spec(H_0)$ lies on
the $d=8$ Chebyshev roots, $N=256$, $\norm V=1$. (a)~Minimal-degree interpolant
$q_t=I_{S_0}[e^{-itx}]$, bound of part~(a). (b)~Dual-certificate interpolant of
Theorem~\ref{thm:dual_f} at the proven degree $f_c=128$, the smaller of the
bounds \eqref{eq:band_dual_first_exp} and \eqref{eq:band_dual_second_exp}.
(c)~Positive-kernel approximant of Theorem~\ref{thm:kernel_f}, degree $m=256$,
bound \eqref{eq:band_kernel_exp}. Each panel gives the degree and the query
count of App.~\ref{app:bookkeeping}. Numerical setting: E8 in
App.~\ref{app:numerics}.}
\label{fig:routes}
\end{figure*}

Figure~\ref{fig:routes} compares the three constructions on one perturbed
Hamiltonian: $S_0$ is the set of $d=8$ Chebyshev roots ($\Lambda_{S_0}=2.287$),
$H_0$ has random multiplicities and a Haar-random eigenbasis on $N=256$
dimensions, and $V$ is a random Hermitian matrix with $\norm V=1$. All three
polynomials are built from $S_0$ alone and applied to $H$; since $p(H)$ and
$e^{-itH}$ are functions of $H$, the error is $\max_i|p(\mu_i)-e^{-it\mu_i}|$ over
the exact spectrum $\{\mu_i\}$ of $H$. Three regimes are visible. For large $t$
the three errors coincide and grow as $\eta t$ until they saturate at $2$: this
term comes from the spread of the bands, $|e^{-it\mu}-e^{-it\lambda_a}|\le\eta|t|$,
is common to every route and sets the horizon $|t|\lesssim\eps/\eta$. Before
that, the routes differ by the second term of \eqref{eq:band_general_exp}. The
minimal-degree interpolant has the lowest degree and here, since $\Lambda_{S_0}$ is
small, the smallest derivative on the bands; for $t\lesssim d$ it also tracks $e^{-itx}$ between the
nodes, so its error lies orders of magnitude below the bound. The
dual-certificate interpolant (squared-Fej\'er kernel of App.~\ref{app:proofs61},
proven $f_c=128$, sup norm $\le1$ for all $t$) is exact on $S_0$ but varies
quickly between the nodes: since $\tilde q'(\pm\theta_j)=0$, its error starts at
a plateau quadratic in $\eta$, as predicted by \eqref{eq:band_dual_second_exp};
at $f_c=18$, just above the numerical threshold $f_c=16$, the plateau drops by a factor between $5\times10^{-3}$ and $2\times10^{-2}$, of the order of the ratio $(18/128)^2\approx0.02$ of the bounds. The kernel approximant of Theorem~\ref{thm:kernel_f}
($m=256$) is bounded by one at every degree, but its node error
$\pi^2L_\theta(S_0,e^{-it\cdot})/(2(m+2))$, of order $10^{-2}$, is independent of
$\eta$ and dominates for small $\eta$. The bounds of Theorem~\ref{thm:band} hold
for all three routes and all times. Here the minimal-degree route is both the
cheapest ($(2k+1)\cdot4(d-1)=5\cdot28=140$ queries, against $4f_c=512$ and $4m=1024$) and the
most accurate, because the Lebesgue constant of the Chebyshev nodes is small;
when $\Lambda_{S_0}$ is large it is excluded (Sec.~\ref{sec:equi}), and the choice
is between the plateau of the dual certificate and the floor of the kernel. 

\paragraph{Spin-chain example.} For $H_0=g(\frac1n\sum_jZ_j)$ with Chebyshev levels (the function $g$ places the $n+1$ levels of $\frac1n\sum_jZ_j$ at Chebyshev nodes, Sec.~\ref{sec:examples}) and $V\propto\sum X_jX_{j+1}+\sum Y_j$ on a periodic chain of $n=10$ sites: the spectrum forms
$d=11$ bands of half-width $\le\eta$ while the distinct-eigenvalue count is
$\sim600$ ($598$ for $\eta=10^{-2}$); the error is linear in $\eta$ (slope $1.00$) and in $t$, confirming
Theorem~\ref{thm:band}, and the cost is the fixed number of
Theorem~\ref{thm:min} ($200$ queries for $d=11$, $\Lam\approx2.5$; App.~\ref{app:numerics}).

In all three routes, the useful fast-forwarding window is set by the \emph{prethermalisation horizon} $|t| \lesssim \eps / \eta$: the collective or integrable part $H_0$ is fast-forwarded while $\eta V$ acts slowly, and only around $t \sim 1/\eta$ does the intra-band dynamics (governed by $\eta \Pi_a V \Pi_a$ on a split degenerate subspace, $\Pi_a$ being the projector onto the eigenspace of $H_0$ with eigenvalue $\lambda_a$) become relevant; we expect it to require $\Omega(t)$ effort, as generic dynamics does.

Across target tolerances $\eps$, the three routes trade off differently:
\begin{itemize}
  \item \emph{Minimal-degree route} (part~(a)): it incurs a $(d-1)^2 \Lambda_{S_0}$ derivative penalty instead of $O(f_c)$, making it competitive only when $\Lambda_{S_0}$ is small (such as Chebyshev-like spectra, $\Lambda_{S_0} = O(\log d)$) and $(d-1)^2 \Lambda_{S_0} \eta \ll \eps$.
  \item \emph{Dual-certificate route} (part~(c)): it costs $4 f_c = O(1/\delta_\theta(S_0))$ queries independently of $t$ and $\eps$, and has zero node error. Because its polynomial error scales as $O(\eta^2)$ in the bulk (as a block-encoding, or as a unitary circuit with $12f_c$ queries: readings (i) and (iii) above), it dominates whenever high precision $\eps$ is required and $f_c \eta \ll \sqrt{1 - x_b^2}$; for the contracted polynomial the condition is $f_c\eta\ll\sqrt{1-x_b^2+\tan^2\vartheta}$, which can also be met when a band reaches $\pm1$.
  \item \emph{Kernel route} (part~(b)): it uses $m \sim V(S_0, t)/\eps$ to keep $\xi_q(t) \lesssim \eps/2$, which can beat the dual certificate at loose $\eps$, provided the band-derivative term $\eta m / \sqrt{1 - x_b^2}$ stays small; a node near $\pm 1$ is no reason to prefer it, since there this term grows while the contracted polynomial of part~(c) keeps the degree $O(1/\dth(S_0))$ and the bound \eqref{eq:band_dual_contr}.
\end{itemize}
In the language of Section~\ref{sec:encoding}, all invariants above are those of the encoded unperturbed spectrum $(S_0 - c)/\alpha$, with effective band half-width $\eta/\alpha$.

Each circuit uses only a block-encoding of the \emph{full} Hamiltonian $H$ and the classical node set $S_0$: it needs neither $H_0$'s eigenbasis nor $V$ separately. For the minimal-degree route the error is $O(\eta t)$ for $t \gg d$, matching $\|e^{-itH} - e^{-itH_0}\| \le \eta t$: for $t \lesssim d$ the polynomial tracks the full propagator $e^{-itH}$ (including $V$), whereas for $t \gg d$ it remains close to $e^{-itH_0}$. Theorem~\ref{thm:band} therefore gives a guaranteed cost bound over the finite-horizon window from spectral data alone, rather than a first-order perturbative correction to $e^{-itH_0}$.

\subsection{Perturbed annihilating polynomials}
\label{sec:stab_cheb}

We now perturb the annihilating polynomial itself rather than the Hamiltonian. For the dual-certificate route the query cost $4f_c = O(1/\hat\delta)$ is governed by $\hat\delta=\max\{\dsym,\delta^*\}$ (Theorem~\ref{thm:dual_f}), and hence by the minimal separation $\dth$ of the eigenphases: if a perturbation pushes two eigenangles close together, $\hat\delta$ shrinks and the threshold degree $f_c$ rises. The following theorem bounds $1/\delta_{\mathrm{sym}}\ge1/\hat\delta$, and the Lebesgue constant that governs the minimal-degree route, when the Chebyshev annihilating polynomial is deformed.

\begin{theorem}[Stability of the Chebyshev root set]
\label{thm:stab}
Let $d \ge 2$, let $E$ be a real polynomial of degree $\le d-1$ with $\mu := \|E\|_{\infty} < 1$, and set $P = T_d + E$. Then:
\begin{enumerate}
  \item[(i)] $P$ has $d$ simple roots $x_k = \cos\theta_k$ in $(-1, 1)$, with $|d\theta_k - (k - \frac{1}{2})\pi| \le \arcsin\mu$ for $k = 1, \dots, d$. Consequently,
  \begin{equation}
    \delta_{\mathrm{sym}} \ge \frac{2\arccos\mu}{d} \ge \frac{2\sqrt{2(1 - \mu)}}{d}.
  \end{equation}
  \item[(ii)] $\bigl|\frac{d}{d\theta} P(\cos\theta)\bigr|_{\theta=\theta_k} \ge d(1 - \mu)$, i.e., $|P'(x_k)| \ge d(1 - \mu)/\sin\theta_k$.
  \item[(iii)] The root set $S$ of $P$ satisfies
  \begin{equation}
    \Lambda_S \le \frac{1 + \mu}{1 - \mu}\bigl(2\pi + 2 + \ln 2d\bigr).
  \end{equation}
\end{enumerate}
\end{theorem}

\begin{figure}[t]\centering
\includegraphics[width=\linewidth]{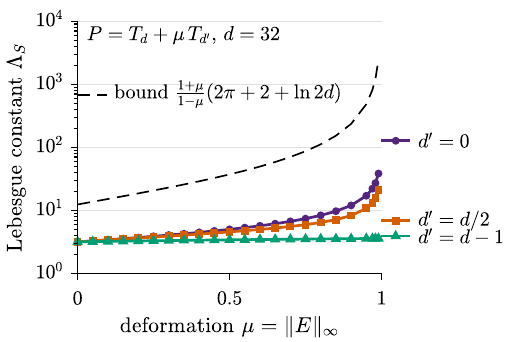}
\caption{E9: Lebesgue constant of the roots of $T_d+\mu T_{d'}$, $d=32$, for
$d'=0,\,d/2,\,d-1$, with the bound of Theorem~\ref{thm:stab} (dashed). The
conditioning, and hence the simulation cost, is continuous in the deformation
parameter for all $\mu<1$.}
\label{fig:stab}
\end{figure}

Proof in Appendix~\ref{app:stab}. For such root sets, the minimal-degree route costs $O\bigl(\frac{1+\mu}{1-\mu} d \log d\bigr)$ queries and the bounded dual-certificate route costs $O(d/\sqrt{1 - \mu})$ queries. The bound holds for all $\mu<1$ and diverges only as $\mu\to1$, where two
roots can collide. It is not sharp: the measured $\Lam$ stays below a quarter of
the bound and grows like $(1-\mu)^{-1/2}$ rather than $(1-\mu)^{-1}$
(Fig.~\ref{fig:stab}; App.~\ref{app:numerics}, E9).

\begin{corollary}[Coefficient criteria]
\label{cor:coef}
Write $P = T_d + \sum_{k < d} b_k T_k$. Theorem~\ref{thm:stab} applies with $\mu \le \|b\|_1$, and with $\mu \le \sqrt{d}\,\|b\|_2$. The factor $\sqrt{d}$ cannot be removed: $b_k = -\beta/\sqrt{d}$ for all $k$ gives $\|b\|_2=\beta$ but $E(1) = -\beta\sqrt{d}$.
\end{corollary}

Thus, the complexity of simulating $H$ varies \emph{continuously} as its spectrum is deformed, and a spectrum close to Chebyshev inherits its efficiency.

\section{Certifying and constructing fast-forwardable Hamiltonians}\label{sec:cert}

\subsection{Certifying the invariants}\label{sec:certify}

To decide in advance how expensive a given $H$, in a given encoding, will be,
one needs $d$, the nodes, $\Lam$ and the gaps. They follow from the following identity.

\begin{proposition}[Annihilating polynomial = orthogonal polynomial]\label{prop:op}
Let $\mu_H=\sum_jw_j\delta_{\lambda_j}$, $w_j=\operatorname{mult}(\lambda_j)/N$, be
the spectral measure of $H$ (so $\int f\,d\mu_H=\frac1N\tr f(H)$), and let $\pi_k$ be
its monic orthogonal polynomials, $x\pi_k=\pi_{k+1}+\alpha_k\pi_k+\beta_k\pi_{k-1}$.
Then $\pi_d=\prod_{\lambda\in\spec H}(x-\lambda)$ is the annihilating polynomial
and $\beta_d=0$; the nodes are the eigenvalues of the $d\times d$ Jacobi matrix
built from $(\alpha_k,\beta_k)_{k<d}$.
\end{proposition}
Hence the nodes are the Gauss quadrature nodes of $\mu_H$, and $\Lam$, $\dth$ and
$\dsym$ depend on the recurrence coefficients alone. The reference case is the
arcsine measure $d\mu=dx/(\pi\sqrt{1-x^2})$, the image of the uniform measure in
$\theta=\arccos x$. Its monic orthogonal polynomials are $\pi_k=2^{1-k}T_k$ ($k\ge1$), so
the Chebyshev recurrence $xT_k=\frac12(T_{k+1}+T_{k-1})$ gives $\alpha_k=0$,
$\beta_1=\frac12$ and $\beta_k=\frac14$ ($k\ge2$), and its Gauss nodes are the
Chebyshev roots, for which $\Lam$ is smallest up to an additive constant (Corollary~\ref{cor:families}). This suggests the following
criterion: after the nodes are rescaled so that their hull is $[-1,1]$, $\Lam$ is
small when $(\alpha_k,\beta_k)$ are close to these constants. Results of
Nevai/Killip--Simon type \cite{KS03,Nevai79} make this precise for infinite
sequences; for finite $d$ we use it only as a heuristic. The comparison must
include every coefficient up to $k=d$: for equispaced nodes with equal weights
the coefficients are close to the Chebyshev values in the bulk, yet $\Lam$ is
exponentially large, because the deviation is concentrated at $k\sim d$.

\begin{figure*}[t]\centering
\includegraphics[width=\textwidth]{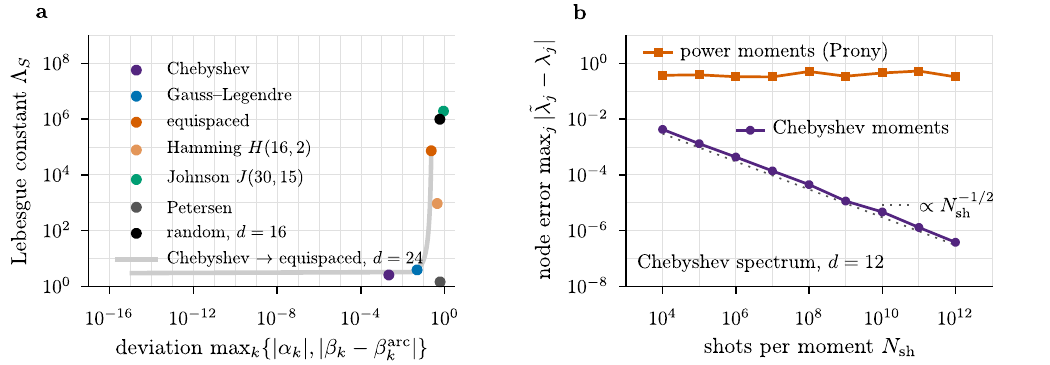}
\caption{The certificate. (a)~Deviation of the recurrence coefficients, recovered
from Chebyshev moments, from the arcsine values $\beta^{\rm arc}_1=\frac12$,
$\beta^{\rm arc}_k=\frac14$ ($\alpha_k=0$), against the true $\Lam$, for several
spectra with their spectral weights (hull rescaled to $[-1,1]$), and for
$d=24$ nodes interpolating linearly between Chebyshev and equispaced (grey band).
(b)~Node recovery for the Chebyshev spectrum, $d=12$, with Gaussian noise of
size $N_{\rm sh}^{-1/2}$ on each moment (median of 20 draws): Chebyshev moments
give an error $\propto N_{\rm sh}^{-1/2}$, whereas Prony's method \cite{Prony1795,PT14} on power moments
fails at every noise level (Hankel condition number $7\times10^7$). The
spectra and the numerical setting are described in E12 of
App.~\ref{app:numerics} (Table~\ref{tab:cert}).}
\label{fig:cert}
\end{figure*}

Operationally, one estimates the Chebyshev moments
$\chi_k=\frac1N\tr T_k(H)=\int T_k\,d\mu_H$ (which a qubitised block-encoding
produces natively) and runs the modified-Chebyshev and Golub--Welsch algorithms
\cite{Gautschi04,GW69} to recover $d$, the nodes and $\Lam$, then reports the
\emph{fast-forwardability score}
\begin{equation}
\mathcal F(H)=\min\{\,d\Lam,\ 1/\dth,\ 1/\Delta\,\},
\end{equation}
the cheapest of the minimal-degree, bounded and (for arithmetic spectra)
aliasing routes, up to constants (Table~\ref{tab:routes}); this is the figure of
merit of Eq.~\eqref{eq:merit} up to constants, and the nodes are those of the
encoding in use. Since the nodes are recovered once, the score of every affine
encoding $(\alpha,c)$ follows by rescaling them at no further quantum cost. The
exact degree--norm optimum $\min_mmB_m(S,t)$ can be computed from the nodes by convex (for real data, linear) programming. For Hamiltonians with a succinct description the whole test
is classical (Sec.~\ref{sec:examples}). Figure~\ref{fig:cert} compares the
recurrence-coefficient deviation with $\Lam$ across spectrum types (it separates
well- from ill-conditioned spectra but saturates at $O(1)$; E12), and shows the
necessity of Chebyshev (over power) moments for numerical stability.

\begin{remark}[Scope of the certificate]\label{rem:certscope}
Moments estimated from $N_{\rm sh}$ shots carry error $\sim1/\sqrt{N_{\rm sh}}$,
and the recovered nodes inherit it: resolving nodes to the precision $\sim1/t$
that fast-forwarding to time $t$ requires would cost $N_{\rm sh}\sim t^2$ shots, quadratically above the $\Omega(t)$ black-box cost that the time--energy uncertainty principle for unknown eigenvalues imposes \cite{AA17}. The certificate is therefore most useful for
succinctly described $H$, where the nodes come from a small matrix
(Sec.~\ref{sec:examples}), or for coarse tolerances. Eigenvalues of
exponentially small multiplicity are invisible to moments, and the detection of
$d$ from the first near-zero $\beta_k$ requires a threshold.
\end{remark}

\subsection{Constructions: distance-regular Hamiltonians}\label{sec:examples}

The invariants also guide \emph{construction}. Well-conditioned spectra arise
from: association schemes and distance-regular graphs (the adjacency operator of
a $D$-class scheme has $\le D+1$ known eigenvalues on exponentially many
vertices); spectral pullback, $H=g(G)$ for a simple generator $G$ with few known
levels (e.g.\ $G=\frac1n\sum_iZ_i$) and a function $g$ chosen to place these
levels at Chebyshev nodes; and low-degree polynomials of simple generators. Closures under
direct sum and Cartesian/tensor operations are governed by node-set arithmetic,
with the warning that tensor \emph{sums} create sumset spectra that are
generically equispaced-like and ill-conditioned for the walk, in line with no-fast-forwarding; for a time-evolution oracle the same arithmetic
structure is favourable (Prop.~\ref{prop:evol}(c)).

\begin{figure*}[t]\centering
\includegraphics[width=\textwidth]{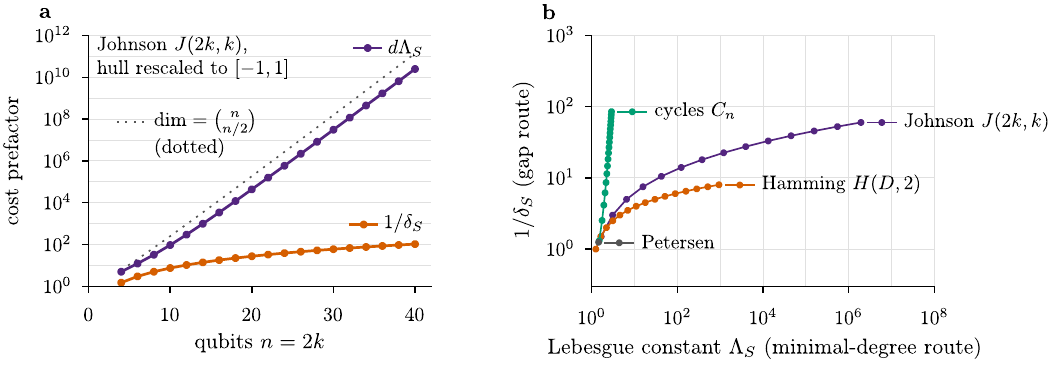}
\caption{Distance-regular Hamiltonians certified from the $(D+1)$-dimensional
intersection matrix. (a)~Johnson graphs $J(2k,k)$ (hull rescaled to $[-1,1]$):
the gap-route prefactor $1/\delta_S$ stays polynomial in $n$, whereas the
minimal-degree prefactor $d\Lam$ grows with the Hilbert-space dimension
$\binom{n}{n/2}$ (dotted). (b)~$\Lam$ against $1/\delta_S$ for three
distance-regular families and the Petersen graph: the two routes are independent
(cycles have $\Lam=O(\log n)$ but $1/\delta_S=\Theta(n^2)$, Hamming and Johnson
graphs the reverse), and the certificate takes the better one. The graph
families, their intersection matrices and the numerical setting are described in
E13 of App.~\ref{app:numerics}.}
\label{fig:family}
\end{figure*}

For a distance-regular graph of diameter $D$ with intersection numbers
$(b_i,a_i,c_i)$, the $(D+1)\times(D+1)$ tridiagonal intersection matrix
$\widehat B$ has the $D+1$ distinct adjacency eigenvalues as spectrum, and
$\frac1N\tr A^k=(\widehat B^k)_{00}$. Hence for any element $H=f(A)$ of the
Bose--Mesner algebra the moments are $\chi_k=(T_k(f(\widehat B)))_{00}$, with
$\widehat B$ rescaled as $A$, and the certificate of Sec.~\ref{sec:certify} is
classical and runs in $\mathrm{poly}(n)$, never forming the $2^n$ matrix
(App.~\ref{app:cert}). The Johnson graph $J(m,k)$ ($k$-subsets of an $m$-set,
adjacent if they share $k-1$ elements; $b_i=(k-i)(m-k-i)$, $c_i=i^2$) has
eigenvalues $\lambda_j=k(m-k)-j(m+1-j)$, $j=0,\dots,\min(k,m-k)$: integers with
consecutive gaps $m-2j$. It is the XY-type hopping Hamiltonian on $n=m$ qubits
restricted to Hamming weight $k$, analysed for $m=2k$ in Sec.~\ref{sec:johnson}.
The certificate reports the two routes separately: $\Lam$ is exponentially large
in $d$ in every walk encoding ($\Lam\approx2\times10^6$ at $J(30,15)$ with the
hull rescaled to $[-1,1]$, more without the rescaling), whereas $1/\delta_S$ is
polynomial ($60$ there) and the spectrum lies on a lattice, so the bounded route
($O(1/\dth)$) and aliasing are polynomial. Figure~\ref{fig:family} shows that
the gap cost stays polynomial in $n$ while the Hilbert-space dimension grows exponentially. The scope of this result is limited: the efficiently diagonalisable members (complete,
complete-bipartite, hypercube) were already fast-forwarded by explicit
diagonalisation \cite{Childs10,LW17,PM25}, and the Johnson graphs by the Schur
transform \cite{BCH06}; our contribution is the uniform, \emph{basis-free}
treatment via the invariants, which additionally reaches the non-Cayley members
whose eigenbasis is not known to be efficiently preparable.

\section{Conclusions and discussion}\label{sec:disc}

In this work we have studied the query cost of matrix functions $f(A)$ of
block-encoded operators whose spectrum lies in a known set $S$ of $d$ points,
with Hamiltonian simulation for all times as the leading example. The starting
point is algebraic: the interpolant $I_S[f]$ that matches the function at the $d$ eigenvalues is exact, $f(A)=I_S[f](A)$, so every such function is a polynomial of
degree $d-1$ in $A$ (Lemma~\ref{lem:reduction}), which confirms hypothesis (H1)
in a stronger form. We showed that implementing this minimal-degree reduction
with generalised quantum signal processing on the qubitised walk \cite{MW24,LC19} costs $O(d\Lam)$ queries (Theorem~\ref{thm:min}), so that its price is
the Lebesgue constant of the encoded spectrum \cite{Rivlin90,ATAP}. This constant is within an
additive constant of optimal for Chebyshev roots \cite{Rivlin90,Brutman97} (Corollaries~\ref{cor:cheb} and \ref{cor:families}), and exponentially large for equispaced roots
\cite{Turetskii40,Schonhage61,TW91} (Proposition~\ref{prop:equi}). For equispaced roots the obstruction holds for
every approximate polynomial of minimal degree $d-1$ that reproduces the phases, so the success probability is exponentially small
in $d$ (Corollary~\ref{cor:anydeg}). This quantifies (H2). In all cases the success probability depends on spectral data
only, never on the number of qubits or on the multiplicities.

However, this obstruction belongs to the degree, not to the
spectrum. If a higher degree is allowed, dual certificates from super-resolution
\cite{CFG14,FG16} yield exact interpolants bounded by one at degree $\max(128,4\pi/\hat\delta)$, so that $O(1/\dth)$ queries suffice for every $t$, independently of $\eps$
(Theorem~\ref{thm:dual_f}); positive kernels \cite{DVL93,KPM06} provide an $\eps$-approximate
alternative (Corollary~\ref{cor:exp_bounded}), and aliasing a third route for
arithmetic spectra (Proposition~\ref{prop:alias}). These polynomials are
bounded by one on $[-1,1]$ and reproduce $e^{-it\lambda}$ on $S$ exactly or within
$\eps$, so their block-encodings have subnormalisation one: no amplification
is needed, and the success probability is one for the exact routes and at least
$(1-\eps)^2$ for the approximate ones. Beyond the minimal degree, (H2) therefore holds for every spectrum, and the
price of implementability is paid in degree, not in success probability. Conversely, we proved that
every algorithm that uses the encoding as a black box needs
$(1-\eps)/\sin(\dth/2)$ queries for some $t$ (Theorem~\ref{thm:query_f} and
Corollary~\ref{cor:decides}). Up to constants, the cost is therefore $\Theta(1/\dth)$: it is set by the minimal
separation of the eigenphases $\theta_j=\arccos\lambda_j$ of the walk operator \cite{Szegedy04,GSLW19},
and not by the type of the annihilating polynomial
(Corollary~\ref{cor:decides}). Chebyshev roots are special only because they are
equispaced in $\theta$.  Since $(d-1)\Lam\ge2/\dth$ always, $\Lam$ does not decide 
the cost; it decides whether a given encoding is suited to the algebraic
shortcut. When $\Lam$ is small, the shortcut is the cheapest proven route as long as
$(2k+1)(d-1)<f_c$: for Chebyshev roots at $\alpha=1$, up to $d=26$ with the proven floor $f_c=128$
(Sec.~\ref{sec:encoding}). Its advantage is structural: the reduction being linear in the data, one
circuit layout serves every $t$ and every $f$, with trivial classical
preprocessing.

Because the eigenphases are those of the \emph{encoded} spectrum, the cost is a
property of the encoding and not only of the operator. Loosening the
subnormalisation, shifting the spectrum or replacing the walk by a
time-evolution oracle moves the phases, and with them both the achievable cost
and the lower bound, by amounts that accounting linear in $\alpha$ does not
capture: for a Chebyshev spectrum with $d=24$, loosening $\alpha$ by $1\%$
multiplies $\Lam$ by $8.5$ and makes the minimal-degree route more
expensive than the bounded one, and loosening it by $11\%$ multiplies
the lower bound by $3.9$ (Sec.~\ref{sec:encoding}). Work on reducing the
subnormalisation \cite{Babbush18,Lee21,Loaiza23,LI23} optimises $\alpha$ for this
linear accounting; for discrete spectra, the position of the encoded spectrum
inside $[-1,1]$ matters as much as its width. The walk makes the eigenphases equispaced for spectra that are Chebyshev in $\lambda$, and the oracle $e^{-i\tau A}$ for arithmetic ones (Proposition~\ref{prop:evol}(c)). As a concrete application, for the all-to-all XY
model on $n=2k$ qubits at half filling, i.e.\ the Johnson graph $J(2k,k)$,
changing the subnormalisation and shifting the spectrum changes the necessary
query count from $\Theta(n^2)$ to $\Theta(n)$ (Proposition~\ref{prop:johnson}).

We further showed that the results do not require exact algebraic structure. For a perturbed Hamiltonian
$H=H_0+\eta V$ the circuits built for $\spec H_0$ remain accurate up to times
$t\lesssim\eps/\eta$, even though $H$ may have exponentially many distinct
eigenvalues (Theorem~\ref{thm:band}), and the roots of $T_d+E$ keep a Lebesgue
constant logarithmic in $d$ for every $\mu=\norm E_\infty<1$
(Theorem~\ref{thm:stab}). Finally, the invariants that decide the route, namely
$d$, the nodes, $\Lam$ and the gaps, can be recovered from Chebyshev moments \cite{Gautschi04,GW69},
classically and in $\mathrm{poly}(n)$ for Hamiltonians in the Bose--Mesner
algebra of a distance-regular graph \cite{BCN89} (Sec.~\ref{sec:cert}).

\paragraph{Consistency with no-fast-forwarding.} The method trades generality
for a cost independent of $t$: it applies when the number of distinct
eigenvalues is small compared with the Hilbert-space dimension and their
eigenphases are well separated. A generic $n$-qubit Hamiltonian
has $2^n$ distinct eigenvalues and exponentially small gaps, so every bound here
becomes vacuous, and Theorem~\ref{thm:query_f} reproduces the $\Omega(t)$
scaling \cite{BACS07} up to the Heisenberg time $t_H$ (Corollary~\ref{cor:decides}(c)). The mechanism is orthogonal to
diagonalisation-based fast-forwarding \cite{AA17,GSS21}: it exploits eigenvalue
structure and is blind to the eigenbasis.

\paragraph{What is missing for a selection criterion.} Our results settle only
the spectral half of the question of which encoding to use. Let
$\mathcal U(A)$ be a family of encodings of $A$, each with a gate cost
$c_{\rm gate}(U)$ per query, and let $K\supseteq\spec(A)$ be compact. For $f$
with $|f|\le1$ on $K$ we define, generalising Definition~\ref{def:profile},
\begin{multline*}
m^*(K,f,\eps)=\min\bigl\{\deg q:\ \norm q_{\infty}\le1,\\
\max_{x\in K}|q(x)-f(x)|\le\eps\bigr\}
\end{multline*}
(for a time-evolution oracle, the Laurent degree on the circle). The selection
problem is then to minimise
\[
c_{\rm gate}(U)\,c_{\rm impl}\,m^*(K_U,f_U,\eps)
\]
over $U\in\mathcal U(A)$, with $K_U=(K-c_U)/\alpha_U$, $f_U(x)=f(\alpha_Ux+c_U)$
and $c_{\rm impl}$ the constant of the implementation ($4$ here by Fact~\ref{fact:qsvt}; $2$ for a Hermitian block-encoding and, up to an additive constant, for symmetric polynomials by Proposition~\ref{prop:sym}). This paper settles
the spectral factor for finite $K$: $m^*(K_U,f_U,0)\le\max(128,2\lceil2\pi/\hat\delta(K_U)\rceil)$
for every such $f$, with a matching lower bound for $f=e^{-itx}$ in the worst
case over $t$ (Theorems~\ref{thm:dual_f}, \ref{thm:degnorm_f} and
\ref{thm:query_f}), and $\Lambda_{K_U}$ bounds the cost at the fixed degree
$d-1$. Three ingredients are missing. First, a model of $c_{\rm gate}(U)$,
which by Remark~\ref{rem:conversion} cannot be replaced by query-level
conversions between encodings. Second, lower bounds valid for every
$U\in\mathcal U(A)$ at once, rather than for one encoding as in
Theorem~\ref{thm:query_f}. Third, $m^*$ for mixed sets of finitely many points
and intervals, such as the bands of Sec.~\ref{sec:robust} or continuous parts of
the spectrum. For $f=e^{-itx}$, $m^*$ must interpolate between the discrete
regime, where it saturates at $O(1/\dth)$, and the continuum, where it grows
with $\alpha t$; Theorem~\ref{thm:band} gives upper bounds in between only up to
$t\lesssim\eps/\eta$. A two-sided characterisation of $m^*(K_U,e^{-itx},\eps)$
in terms of the angular geometry of $K_U$ and the time $t$ is, in our view, the central open
problem.

\paragraph{Further open points.} Several other limitations and open questions
remain, which we state explicitly. First, the mirror separation $\dsym$ in Theorem~\ref{thm:dual_f} comes from applying \cite{CFG14} to the symmetrised node set, as in \cite{BDF14,DCM14}; the contraction of the variable removes it at the price of a factor $\dth/\delta^*$ between $\sqrt2$ and $2$ in the degree, and a certificate built from even kernels might avoid this loss. Second, the sharp threshold is open:
is $B_m(S,t)=O(1)$ for all $t$ as soon as $m\ge(1+c)\pi/\dth$? The lower bound
gives $\pi/\dth$, the theorem $4\pi/\hat\delta$ and the numerics $1.5$--$2\pi/\dsym$
for one particular kernel, whereas the analogous $\ell^2$ question has a sharp
answer \cite{Moitra15}; removing the floor $128$ would move the crossover between aliasing and the bounded route in
Sec.~\ref{sec:johnson} to smaller sizes. Third, the degree--norm profile between
$d-1$ and $\pi/\dth$ lacks a formula: Fig.~\ref{fig:profile} suggests that
$\log B_m(S_d,t_\star)$ decreases roughly linearly in $m$, and a
potential-theoretic formula would give the optimal trade-off for a given depth
budget. Fourth, the proof of Theorem~\ref{thm:stab} gives the stability rate
$(1-\mu)^{-1}$, whereas the numerics show $(1-\mu)^{-1/2}$. Fifth, if the
initial state is supported on $d'\ll d$ eigenvalues only, the gaps and the
Lebesgue function on that support should govern the cost; low-energy simulation
\cite{ZS24} is a related setting. Sixth, the certificate needs a sharp two-sided
characterisation of $\Lam$ and of the gaps from a finite window of recurrence
coefficients, whereas recovering the nodes to the precision $\sim1/t$ that time $t$ requires, at a cost independent of $t$, from block-encoding access alone is forbidden in general by the time--energy
uncertainty principle for unknown eigenvalues \cite{AA17}. Seventh, Proposition~\ref{prop:sym} nearly halves the query count of the routes for $e^{-itx}$ when the encoded spectrum is symmetric, but in our simulations its rotation angles required multiple-precision arithmetic already at degree $16$ to $32$ (E14); a numerically stable algorithm for these angles, and a construction with the same count for spectra that are not symmetric, are open. Finally, the horizon $|t|\lesssim\eps/\eta$ of
Sec.~\ref{sec:bands} refers to the full propagator; for physical observables,
prethermalisation suggests that much longer times, almost exponential in
$1/\eta$, may be reachable \cite{ADHH17,EBN17}.

\section*{Acknowledgments}
XG and MS acknowledge support from the Basque Government BasQ initiative under the Q-STREAM project. They also acknowledge support from OpenSuperQ+100 (Grant No. 101113946) of the EU Flagship on Quantum Technologies, from Project Grant No. PID2024-156808NB-I00 and Spanish Ram\'on y Cajal Grant No. RYC-2020-030503-I funded by MICIU/AEI/10.13039/501100011033 and by ``ERDF A way of making Europe'' and ``ERDF Invest in your Future'', and from the Spanish Ministry for Digital Transformation and of Civil Service of the Spanish Government through the QUANTUM ENIA project call Quantum Spain, and by the EU through the Recovery, Transformation and Resilience Plan–Next Generation EU within the framework of the Digital Spain 2026 Agenda.

\onecolumn
\appendix

\section{Facts from approximation theory}\label{app:facts}
Constants are stated for $d$ nodes (degree $d-1$).

\begin{fact}[Lebesgue constants \cite{Rivlin90,Brutman78,Brutman97,Smith06,Erdos61,EZ66}]\label{fact:leb}
(i) \emph{Chebyshev roots} $\lambda_j=\cos\frac{(2j-1)\pi}{2d}$. The Lebesgue
function is maximal at $x=\pm1$ and
\begin{equation}
\Lam=\frac1d\sum_{k=1}^d\cot\frac{(2k-1)\pi}{4d}
=\frac2\pi\Bigl(\ln d+\gamma+\ln\frac8\pi\Bigr)+\alpha_d<\frac2\pi\ln d+1\quad(d\ge2),
\end{equation}
with $0<\alpha_d<\frac\pi{72d^2}$ and $\frac2\pi(\gamma+\ln\frac8\pi)=0.9625\ldots$.
Chebyshev extrema (roots of $(1-x^2)U_{d-2}$) have a Lebesgue constant not
larger than that of $d-1$ Chebyshev roots.
(ii) \emph{Gauss--Legendre} nodes: $\Lam=\Theta(\sqrt d)$ \cite{Szego75}. Fekete
points of $[-1,1]$ are the Gauss--Lobatto points; Fej\'er's inequality
$\sum_j\ell_j^2\le1$ \cite{Fejer32} gives $\Lam\le\sqrt d$ and in fact
$\Lam=O(\log d)$ \cite{Sundermann83}.
(iii) \emph{Equispaced} nodes $\lambda_j=-1+2(j-1)/(d-1)$:
$\Lam\sim2^d/[e(d-1)(\ln(d-1)+\gamma)]$ \cite{Turetskii40,Schonhage61,TW91};
the local maxima of $\ell_S$ decrease strictly from the outside towards the middle (Tietze; see \cite{Brutman97,Smith06}), so the maximum is attained in the two outermost gaps.
(iv) For \emph{every} set of $d$ nodes, $\Lam\ge\frac2\pi\ln d-O(1)$
\cite{Erdos61}; more precisely
$\Lam\ge\frac2\pi(\ln d+\gamma+\ln\frac4\pi)=\frac2\pi\ln d+0.5212\ldots$
\cite{Brutman78}.
\end{fact}

\begin{fact}[Polynomial inequalities \cite{BE95}]\label{fact:ineq}
Let $q$ be a polynomial of degree $\le m$ with complex coefficients.
(a)~(Markov) $\norm{q'}_\infty\le m^2\norm q_\infty$.
(b)~(Bernstein) $\abs{q'(x)}\le m\norm q_\infty/\sqrt{1-x^2}$ for $|x|<1$;
equivalently $\theta\mapsto q(\cos\theta)$ is $m\norm q_\infty$-Lipschitz; more generally $\norm{T'}_\infty\le m\norm T_\infty$ for every trigonometric polynomial $T$ of degree $\le m$.
(c)~(Bernstein--Szeg\H{o}) If $u$ is a real trigonometric polynomial of degree
$\le m$ with $|u|\le1$, then $u'(\theta)^2+m^2u(\theta)^2\le m^2$; equivalently
$\theta\mapsto\arcsin u(\theta)$ is $m$-Lipschitz.
\end{fact}

\begin{fact}[A positive kernel \cite{DVL93,KPM06}]\label{fact:kernel}
For every $m\ge0$ there is a non-negative even trigonometric polynomial $K_m$ of
degree $m$ with $\frac1{2\pi}\int_{-\pi}^{\pi}K_m=1$ and first Fourier
coefficient $\rho_1=\cos\frac\pi{m+2}$ (the Fej\'er--Korovkin kernel, known as the
Jackson kernel in the kernel polynomial method). Its Fourier coefficients are
$\rho_k=\frac{(m-k+2)\cos\frac{k\pi}{m+2}+\sin\frac{k\pi}{m+2}\cot\frac\pi{m+2}}{m+2}$.
\end{fact}

\section{Block-encoding bookkeeping}\label{app:bookkeeping}

This appendix proves Fact~\ref{fact:qsvt} and Proposition~\ref{prop:sym} and
spells out the constants behind Fact~\ref{fact:oaa} and Theorem~\ref{thm:min}.
Queries are counted as in Definition~\ref{def:be}.

\emph{B.1 The qubitised walk.} Add one qubit $b$ and let
$U'=\ket1\!\bra0_b\otimes U_H+\ket0\!\bra1_b\otimes U_H^\dagger$, which is unitary
and Hermitian and costs one query to $U_H$ and one to $U_H^\dagger$, each
controlled by $b$. With $\ket G=\ket+_b\ket0^{\otimes a}$,
$(\bra G\otimes I)U'(\ket G\otimes I)=\frac12(H+H^\dagger)=H$. If $U_H$ is
Hermitian, take instead $U'=U_H$ and $\ket G=\ket0^{\otimes a}$ (one query, no
extra qubit). Let $\Pi=\ket G\!\bra G\otimes I$ and $W=(2\Pi-I)U'$
\cite{LC19}. For an eigenvector $\ket\lambda$ of $H$ with eigenvalue
$\lambda=\cos\theta$, $|\lambda|<1$, write
$U'\ket G\ket\lambda=\lambda\ket G\ket\lambda+\sin\theta\ket{\perp_\lambda}$ with
$\Pi\ket{\perp_\lambda}=0$; since $U'^2=I$,
$U'\ket{\perp_\lambda}=\sin\theta\ket G\ket\lambda-\lambda\ket{\perp_\lambda}$. In the
basis $(\ket G\ket\lambda,\ket{\perp_\lambda})$, therefore,
$W=\bigl(\begin{smallmatrix}\cos\theta&\sin\theta\\-\sin\theta&\cos\theta\end{smallmatrix}\bigr)$,
a rotation with eigenvalues $e^{\pm i\theta}$, and
$\bra G\bra\lambda W^k\ket G\ket\lambda=\cos k\theta$ for every $k\in\Z$; for
$\lambda=\pm1$, $W\ket G\ket\lambda=\lambda\ket G\ket\lambda$ and the same formula
holds. The planes of orthogonal eigenvectors are orthogonal, so
\begin{equation}
(\bra G\otimes I)\,W^k\,(\ket G\otimes I)=T_{|k|}(H)\qquad(k\in\Z).
\end{equation}

\emph{B.2 From a bounded polynomial to a block-encoding (proof of
Fact~\ref{fact:qsvt}).} Let $q=\sum_{k=0}^ma_kT_k$ have complex coefficients and
$\norm q_\infty\le1$. The Laurent polynomial
$\tilde q(z)=a_0+\frac12\sum_{k=1}^ma_k(z^k+z^{-k})$ satisfies
$\tilde q(e^{i\theta})=q(\cos\theta)$, hence $|\tilde q|\le1$ on the unit circle,
and by B.1 $(\bra G\otimes I)\tilde q(W)(\ket G\otimes I)=\sum_ka_kT_k(H)=q(H)$.
Fact~\ref{fact:gqsp} with $O=W$ gives a circuit with $m$ uses of
controlled-$W$ and $m$ of controlled-$W^\dagger$ whose block on
$\ket0\ket G$ is $q(H)$ up to $\zeta$; a Hadamard gate on $b$ before and after
turns $\ket G$ into $\ket0^{\otimes(a+1)}$. Each controlled-$W^{\pm1}$ is a
controlled reflection and one controlled-$U'$, i.e.\ one query to
controlled-$U_H$ and one to controlled-$U_H^\dagger$ (one query to
controlled-$U_H$ if $U_H$ is Hermitian). The total is $4m$ queries and $a+2$
ancillas ($2m$ and $a+1$ in the Hermitian case), with no restriction on the
parity of $q$ or on its coefficients and no subnormalisation. The circuit was
simulated with computed angles for small sizes (App.~\ref{app:numerics}, E14).

\emph{B.3 From a block-encoding to a circuit.} Let $\mathcal C$ be a unitary
with block $A=(\bra0\otimes I)\mathcal C(\ket0\otimes I)$ and let $V$ be unitary
with $\norm{A-V}\le\xi$. For every state $\ket\psi$,
$\mathcal C\ket0\ket\psi=\ket0A\ket\psi+\ket{\rm g}$ with
$\norm{\ket{\rm g}}^2=1-\norm{A\psi}^2$, so the ancillas are found in $\ket0$
with probability $\norm{A\psi}^2\ge(1-\xi)^2$, the post-measurement state is
within $2\xi$ of $V\ket\psi$, and
\begin{equation}
\norm{\mathcal C\ket0\ket\psi-\ket0V\ket\psi}^2
=\norm{(A-V)\psi}^2+1-\norm{A\psi}^2
\le\xi^2+\gamma\le2\xi,
\end{equation}
where $\gamma=1-\sigma_{\min}(A)^2\le2\xi-\xi^2$. For the exact routes $\xi=\zeta$
is the classical precision of the angles, and $\zeta\le\eps^2/2$ gives a circuit
within $\eps$ of $f(H)$ in the sense of Definition~\ref{def:ff} and
Theorem~\ref{thm:query_f}. For a polynomial of sup norm $B>1$, the circuit of B.2
for $q/B$ has block $\frac1B(f(H)+R)$ with $\norm R\le B\zeta$: one run succeeds
with probability $\ge(1-B\zeta)^2/B^2$.
For $B=\Lam=2.986$ ($d=24$ Chebyshev roots)
this is $11\%$; for $\Lam=2.287$ ($d=8$), $19\%$.

\emph{B.4 Oblivious amplitude amplification.} Let
$A=(\bra0\otimes I)W(\ket0\otimes I)$ with $\norm{sA-V}\le\zeta'$, $V$ unitary.
Choose the least $k$ with $s':=1/\sin\frac\pi{2(2k+1)}\ge s$, i.e.
$k=\lceil\frac\pi{4\arcsin(1/s)}-\frac12\rceil$, and lower the amplitude from $1/s$
to $1/s'$ by implementing $q/s'$ instead of $q/s$ in B.2. The circuit $W(RW^\dagger RW)^k$, $R$ the
reflection about the ancilla state, applies the Chebyshev polynomial $T_{2k+1}$ to the singular values of the block; for $A=V/s'$ exactly this gives $T_{2k+1}(\sin\frac\pi{2(2k+1)})V=(-1)^kV$, a known global sign. Robust oblivious amplitude amplification (Theorem~28 of the arXiv version of \cite{GSLW19}) bounds the effect of the perturbation, $\norm{A-V/s'}\le\zeta'/s'$, by $2(2k+1)\zeta'/s'\le\pi\zeta'$, because $(2k+1)\sin\frac\pi{2(2k+1)}\le\frac\pi2$.
For $k\ge1$ the amplified block is evaluated at a maximum of $T_{2k+1}$, so its singular values are $1-O(\zeta'^2)$ and, by B.3 with $\xi=\pi\zeta'$ and $\gamma=O(\zeta'^2)$, the circuit is within $O(\zeta')$ of $\ket0V\ket\psi$; without amplification ($k=0$) only the bound $\sqrt{2\xi}$ of B.3 holds.
The number of uses of $W$ or $W^\dagger$ is $2k+1$ (Table~\ref{tab:oaa}); $W^\dagger$ costs as many queries as $W$.

\begin{table*}[t]\centering\small
\begin{tabular}{@{}lrrrr@{}}
\toprule
case & $s=B$ & $k$ & $2k+1$ & $(2k+1)/s$\\
\midrule
bounded route, $B=1$ & 1 & 0 & 1 & 1.00\\
Chebyshev $d{=}8$, $B=\Lam=2.287$ & 2.287 & 2 & 5 & 2.19\\
Chebyshev $d{=}24$, $B=\Lam=2.986$ & 2.986 & 2 & 5 & 1.67\\
equispaced $d{=}24$ at $t_\star$ & $7.3\!\times\!10^4$ & $5.7\!\times\!10^4$ & $1.1\!\times\!10^5$ & 1.57\\
\bottomrule
\end{tabular}
\caption{Uses of the block-encoding in oblivious amplitude amplification (B.4).}
\label{tab:oaa}
\end{table*}
One use suffices for $s=1$, three for $1<s\le2$, five for $2<s\le1/\sin\frac\pi{10}=3.236$, and asymptotically $2k+1\to\frac\pi2B$.

\emph{B.5 Totals.} A degree-$m$ polynomial of sup norm $B$ costs $4m$ queries if
$B\le1$ and $(2k+1)\cdot4m\approx2\pi mB$ queries if $B>1$; both are halved for a
Hermitian $U_H$. A polynomial with $q(-x)=\overline{q(x)}$ and $B\le1$ costs
$2(\hat m+2)$ queries, $\hat m$ the least odd integer $\ge\max(m,1)$ (B.7).
Minimal-degree route, $d=24$ Chebyshev:
$5\times92=460$. Bounded route: $4f_c$, i.e.\ $512$ at the floor $f_c=128$. Equispaced $d=24$ at
$t_\star$: the minimal-degree route would need $1.05\times10^7$ queries, the bounded
route $4\times146=584$. For a time-evolution oracle (Prop.~\ref{prop:evol})
Fact~\ref{fact:gqsp} applies to $O_\tau$ itself and the bounded route costs $2f_c$ queries to
$e^{\pm i\tau A}$.

\emph{B.6 Approximate routes.} When the polynomial has sup norm $\le1$ but only
approximates a unitary, $\norm{q(H)-V}\le\eps$, the circuit of B.2 is a
$(1,a+2,\eps+\zeta)$-block-encoding of $V$ with $4m$ queries; this is the sense
in which the accuracies of the kernel and aliasing routes are stated, and the
lower bounds hold in the same sense (Theorem~\ref{thm:query_f}). By B.3 the
circuit succeeds with probability $\ge(1-\eps)^2$, but as a unitary circuit its
error is only $\le\sqrt{\eps^2+\gamma}\le\sqrt{2\eps}$, where $1-\gamma$ is the
least value of $|q|^2$ on $\spec(H)$. An error linear in $\eps$ is recovered in
two ways. (i)~Implement $q/2$ and amplify with $k=1$ ($\sin\frac\pi6=\frac12$):
since $q(H)$ is normal, the three uses give the block
$-\frac12q(H)\bigl(3-q(H)^\dagger q(H)\bigr)$, whose moduli are
$\ge1-\frac32\eps^2$ and whose distance to $-V$ is at most $2\eps$; the cost is
$12m$ queries and the error of the circuit is at most $\sqrt7\,\eps$.
(ii)~Choose the polynomial with a smaller tolerance: for the Jacobi--Anger
truncation divided by $1+\tau$, $\xi\le2\tau/(1+\tau)$ and
$\gamma\le4\tau/(1+\tau)^2$, so that a tail $\tau\le\eps^2/4$ gives a circuit
within $\eps$; this changes the order by an additive $O(\log\frac1\eps)$.

\emph{B.7 Directional control (proof of Proposition~\ref{prop:sym}).} With $U'$,
$\ket G$ and $W$ as in B.1 let $U=iW$, whose eigenphases are $\theta'=\theta+\frac\pi2$
and $\frac\pi2-\theta$, so that $\sin\theta'=\lambda$ on both, and
$(\bra G\otimes I)U^n(\ket G\otimes I)=i^nT_{|n|}(H)$. Selecting between $U$ and
$U^\dagger$ with a control qubit costs \emph{one} use of $U'$, not controlled by
that qubit: apply the reflection $2\Pi-I$ if the control is $1$, then $U'$, then
the reflection if the control is $0$, and the phases $\pm i$. By Theorem~2 of
\cite{BMPW24}, $r$ such directional steps interleaved with rotations of the
control implement
$\bigl(\begin{smallmatrix}P&-Q^\dagger\\Q&P^\dagger\end{smallmatrix}\bigr)(U)$ for
all Laurent polynomials $P,Q$ of degree $\le r$ and parity $r$ with
$|P|^2+|Q|^2=1$ on the unit circle.

Let $r=\hat m$ and $F(\theta')=q(\sin\theta')$, a trigonometric polynomial of
degree $\le m$ with $|F|\le1$. Since
$F(\theta'+\pi)=q(-\sin\theta')=\overline{F(\theta')}$, its real part
$F_{\rm e}$ contains only even frequencies and its imaginary part $F_{\rm o}$
only odd ones. $N=1-F_{\rm e}^2-F_{\rm o}^2\ge0$ is real and $\pi$-periodic, so
the zeros of its Laurent polynomial are invariant under $\rho\mapsto1/\bar\rho$
and $\rho\mapsto-\rho$: off the circle they form quadruples
$\{\rho,-\rho,1/\bar\rho,-1/\bar\rho\}$ of distinct points, and on the circle pairs
$\{\rho,-\rho\}$ of equal, even multiplicity. Let $R$ consist of $\rho$ and
$-1/\bar\rho$ from each quadruple, with their multiplicity, and of half the multiplicity of each zero on
the circle, and $g(z)=c_0z^{-|R|/2}\prod_{\rho\in R}(z-\rho)$. Then $R\cup(-R)$ is
the set of all zeros and $-R$ is the reflection of $R$ in the circle, so
$|g|^2=N$ for a suitable $|c_0|$ (Fej\'er--Riesz); and $R$ is invariant under
$\rho\mapsto-1/\bar\rho$, a map without fixed points, so $|R|$ is even and
$\overline{g(\theta')}$ and $g(\theta'+\pi)$ have the same zeros, $-R$, and the same modulus $\sqrt N$ on the circle, so they differ by a
unimodular constant, which the phase of $c_0$ makes equal to one. Hence
$P'=\operatorname{Re}g$ has only even and $Q'=\operatorname{Im}g$ only odd
frequencies, both are real, of degree $\le m$, and $P'^2+Q'^2=N$. Put
$P=z(F_{\rm e}+iP')$ and $Q=iF_{\rm o}+Q'$: they have odd parity, degree $\le r$
(the even frequencies of $F_{\rm e}$ and $P'$ are at most $r-1$, because $r$ is
odd and $\ge m$) and
$|P|^2+|Q|^2=F_{\rm e}^2+P'^2+F_{\rm o}^2+Q'^2=1$. One $U$ controlled on the value $1$ before and
one $U^\dagger$ controlled on the value $0$ after the $r$ directional steps turn the diagonal
blocks into $U^\dagger P$ and $P^\dagger U$, and on the control state $\ket+$ the
block is
$\frac12(U^\dagger P+P^\dagger U)+\frac12(Q-Q^\dagger)=(F_{\rm e}+iF_{\rm o})(U)$,
because $F_{\rm e}$, $F_{\rm o}$, $P'$ and $Q'$ are real functions of $\theta'$. Projecting on $\ket G$ gives $\sum_nF_ni^nT_{|n|}(H)=q(H)$, because $F(\theta+\frac\pi2)=\sum_nF_ni^ne^{in\theta}=q(\cos\theta)$ is even in $\theta$. The
circuit uses $U'$ $r+2$ times, i.e.\ $2(r+2)$ queries, or $r+2$ if $U_H$ is
Hermitian. No positivity outside $[-1,1]$ is needed: the condition
$|\beta|\le K$ of Theorem~3 of \cite{BMPW24} arises when $P'$ and $Q'$ are
required to be polynomials in $\cos\theta'$. For the truncation of
$e^{-i\beta x}$ of order $r$ divided by $1+\tau_r$, the sup norm is at most one,
the symmetry holds because the Bessel coefficients are real, and the distance to
$e^{-i\beta x}$ is at most $2\tau_r/(1+\tau_r)$; this proves the last claim.

\emph{When the hypothesis holds.} Let $S=-S$ and let the data satisfy
$f(-\lambda)=\overline{f(\lambda)}$ on $S$, as for $f=e^{-itx}$, and write
$\mathcal Tq(x)=\overline{q(-\bar x)}$. The minimal-degree interpolant satisfies
$\mathcal TI_S[f]=I_S[f]$ by uniqueness, since $\mathcal TI_S[f]$ has the same
degree and interpolates the same data. For the certificate of
Fact~\ref{fact:dual}, the node set $\{\pm\theta_j\}$ and the data are invariant
under $\theta\mapsto\pi-\theta$ with conjugation, and the kernel is real and
even, so $\mathcal T$ maps the span of the translates of $K$ and $K'$ to itself
and preserves the $2|\Psi|$ interpolation conditions; the system being
invertible, the certificate is fixed by $\mathcal T$, and so are its
symmetrisation and, since $\mathcal T$ commutes with $x\mapsto x\cos\vartheta$,
the contracted polynomial of Theorem~\ref{thm:dual_f}. For the kernel
approximant, the $\theta$-affine interpolant of the data satisfies
$g(\pi-\theta)=\overline{g(\theta)}$, and convolution with the real even kernel
$K_m$ preserves this. The circuits were simulated for the Jacobi--Anger
truncation, for minimal-degree interpolants and for exact bounded interpolants
of degree $16$ to $32$, the latter with rotation angles computed in multiple
precision (App.~\ref{app:numerics}, E14).

\section{Lebesgue constants: calculations}\label{app:lebcalc}

\emph{C.1 Chebyshev roots at the end point.} With $x_j=\cos\theta_j$,
$\theta_j=\frac{(2j-1)\pi}{2d}$, we have $\ell_j(x)=T_d(x)/((x-x_j)T_d'(x_j))$ and
$T_d'(\cos\theta)=d\sin(d\theta)/\sin\theta$, so $T_d'(x_j)=(-1)^{j-1}d/\sin\theta_j$.
At $x=1$: $T_d(1)=1$ and $1-x_j=2\sin^2\frac{\theta_j}2$, hence
\begin{equation}
\ell_j(1)=(-1)^{j-1}\frac{\sin\theta_j}{2d\sin^2\frac{\theta_j}2}
=\frac{(-1)^{j-1}}d\cot\frac{\theta_j}2,\qquad
\ell_S(1)=\frac1d\sum_{j=1}^d\cot\frac{(2j-1)\pi}{4d}.
\end{equation}
That $\max\ell_S$ is attained at $x=\pm1$ is the theorem of Ehlich and Zeller
\cite{EZ66}; Brutman \cite{Brutman78} showed that the local maxima decrease
strictly from the outside towards the middle. A self-contained logarithmic bound
follows from $\cot u<1/u$: $\Lam<\frac4\pi\sum_{k=1}^d\frac1{2k-1}\le\frac4\pi(1+\frac12\ln(2d-1))
=\frac2\pi\ln(2d-1)+\frac4\pi$. The sharp form of Fact~\ref{fact:leb}(i) is
quoted from \cite{Rivlin90,Brutman97}; numerically

\begin{center}\small
\begin{tabular}{@{}rcccc@{}}
\toprule
$d$ & $\frac1d\sum\cot$ & $\frac2\pi(\ln d+\gamma+\ln\frac8\pi)$ & difference $\alpha_d$ & $\frac\pi{72d^2}$\\
\midrule
8 & 2.287016 & 2.286336 & $6.80\times10^{-4}$ & $6.82\times10^{-4}$\\
16 & 2.727778 & 2.727608 & $1.70\times10^{-4}$ & $1.70\times10^{-4}$\\
24 & 2.985810 & 2.985735 & $7.6\times10^{-5}$ & $7.6\times10^{-5}$\\
64 & 3.610161 & 3.610150 & $1.1\times10^{-5}$ & $1.1\times10^{-5}$\\
\bottomrule
\end{tabular}
\end{center}

\emph{C.2 Convention.} The classical bound is $\frac2\pi\ln(n+1)+1$ for
interpolation of degree $n$, i.e.\ $n+1=d$ nodes, so $\frac2\pi\ln d+1$ is the
correct and sharper form for $d$ nodes.

\emph{C.3 Other node families.} The argument of Corollary~\ref{cor:cheb} gives
$t$-independent cost $O(d^{3/2})$ for Gauss--Legendre roots, $O(d\log d)$ for
Gauss--Lobatto (Fekete) points, and $O(d\cdot\mathrm{poly}(d))$ whenever
$\Lam=\mathrm{poly}(d)$ (Fact~\ref{fact:leb}(ii) and Theorem~\ref{thm:min}).

\section{The equispaced spectrum at resonance: full calculation}\label{app:equi}

Nodes $\lambda_j=-1+jh$, $j=0,\dots,d-1$, $h=2/(d-1)$; $t_\star=\pi/h$;
$\bar x=\lambda_0+h/2$.

\emph{Step 1: data.} $t_\star\lambda_j=-t_\star+j\pi$, so
$f_j\coloneqq e^{-it_\star\lambda_j}=e^{it_\star}(-1)^j$.

\emph{Step 2: signs on the first gap.} Let $x\in(\lambda_0,\lambda_1)$ and $j\ge1$.
The numerator $\prod_{k\ne j}(x-\lambda_k)$ has one positive factor ($k=0$) and
$d-2$ negative ones: sign $(-1)^d$. The denominator $\prod_{k\ne j}(\lambda_j-\lambda_k)$
has $d-1-j$ negative factors: sign $(-1)^{d-1-j}$. Hence
$\sgn\ell_j(x)=(-1)^{j+1}$ for $j\ge1$. For $j=0$ every factor
$(\lambda_k-x)/(\lambda_k-\lambda_0)$, $k\ge1$, lies in $(0,1]$, so
$0<\ell_0(x)\le1$. Therefore $f_j\ell_j(x)=-e^{it_\star}|\ell_j(x)|$ for $j\ge1$ and
\begin{equation}\label{eq:signs}
q_{t_\star}(x)=e^{it_\star}\Bigl[\ell_0(x)-\sum_{j\ge1}|\ell_j(x)|\Bigr],\quad
|q_{t_\star}(x)|\ge\ell_S(x)-2\ell_0(x).
\end{equation}

\emph{Step 3: magnitudes at the midpoint.} $|\bar x-\lambda_k|=h|k-\frac12|$ and
$\prod_{k\ne j}|\lambda_j-\lambda_k|=h^{d-1}j!(d-1-j)!$. With
$\Pi\coloneqq\prod_{k=0}^{d-1}|k-\frac12|$,
\[
|\ell_j(\bar x)|=\frac{\Pi}{|j-\frac12|\,j!\,(d-1-j)!}
=\frac\Pi{(d-1)!}\cdot\frac{\binom{d-1}j}{|j-\frac12|}.
\]

\emph{Step 4: the prefactor.} $\Pi=\frac12\prod_{k=1}^{d-1}\frac{2k-1}2=\frac{(2d-3)!!}{2^d}$
and $(2d-3)!!=\frac{(2d-2)!}{2^{d-1}(d-1)!}$, so
\begin{equation}
P\coloneqq\frac\Pi{(d-1)!}=\binom{2d-2}{d-1}2^{-(2d-1)},\qquad
\frac1{4\sqrt{d-1}}\le P\le\frac12,
\end{equation}
by $4^m/(2\sqrt m)\le\binom{2m}m\le4^m$ with $m=d-1$. In particular
$\ell_0(\bar x)=2P\le1$.

\emph{Step 5: the closed form \eqref{eq:closed}.} By Steps 2--4,
$\sum_{j\ge1}|\ell_j(\bar x)|-\ell_0(\bar x)=P\bigl[\sum_{j=1}^{d-1}\binom{d-1}j/(j-\frac12)-2\bigr]$.
The bracket is non-negative (its $j=1$ term is $2(d-1)\ge2$), so the absolute
value in \eqref{eq:signs} can be dropped at $\bar x$.

\emph{Step 6: lower bounds.} Since $j-\frac12\le d-\frac32$,
$\sum_{j\ge1}\binom{d-1}j/(j-\frac12)\ge(2^{d-1}-1)/(d-\frac32)$, whence
\[
|q_{t_\star}(\bar x)|\ge\frac{2^{d-1}-1}{4\sqrt{d-1}\,(d-\frac32)}-1\ge\frac{2^d}{8d^{3/2}}-1.
\]
The last step is $1-2^{1-d}\ge\sqrt{1-1/d}\,(1-\frac3{2d})$, true because
$2^{1-d}\le\frac3{2d}$ for $d\ge2$. Keeping only the term $j_\star=\lfloor(d-1)/2\rfloor$,
with $\binom{d-1}{j_\star}\ge2^{d-1}/d$, $j_\star-\frac12\le d/2$ and
$P\ge\frac1{2(2d-1)}$, gives the weaker bound
$|\ell_{j_\star}(\bar x)|\ge\frac1{2(2d-1)}\cdot\frac{2^{d-1}}d\cdot\frac2d\ge\frac{2^d}{4d^3}$ and hence,
by Step~5, $|q_{t_\star}(\bar x)|\ge\frac{2^d}{4d^3}-1$; this is the
second bound in \eqref{eq:blow}, obtained independently of the first;
it is positive only for $d\ge14$.

\emph{Step 7: comparison with the Lebesgue constant.} Maximising \eqref{eq:signs}
over the first gap and using $\ell_0\le1$ gives
$\norm{q_{t_\star}}_\infty\ge\max_{[\lambda_0,\lambda_1]}\ell_S-2=\Lam-2$, the last
equality by Fact~\ref{fact:leb}(iii). The alternating data are therefore the
worst case up to an additive constant; they are not exactly the worst case, since
the extremal sign pattern on the first gap is $(+,+,-,+,-,\dots)$.

\emph{Numerical check of every step.}
\begin{center}\small
\begin{tabular}{@{}rccccc@{}}
\toprule
$d$ & $\ell_0(\bar x)$ & $|q(\bar x)|$, \eqref{eq:closed} & $\frac{2^d}{8d^{3/2}}-1$ & $\frac{2^d}{4d^3}-1$ & $\norm{q_{t_\star}}_\infty$\\
\midrule
8 & 0.2095 & 5.875 & 0.41 & $-0.88$ & 6.246\\
16 & 0.1445 & 374.1 & 127 & 3.00 & 511.59\\
24 & 0.1170 & $4.713\times10^4$ & $1.78\times10^4$ & 302 & 72\,908.97\\
32 & 0.1009 & $7.504\times10^6$ & $2.97\times10^6$ & $3.28\times10^4$ & $1.2658\times10^7$\\
\bottomrule
\end{tabular}
\end{center}
The difference $\Lam-\norm{q_{t_\star}}_\infty$ is $0.684$, $0.760$, $0.7645$, $0.7641$
for $d=8,16,24,32$. The single-term bound is positive from $d=14$ and exceeds the
trivial bound $1$ from $d=15$; the full-sum bound does so from $d=9$.

\section{Proofs for Sections~\ref{sec:framework} and \ref{sec:angular_upper}}\label{app:proofs61}

\subsection{Proof of Lemma~\ref{lem:elem}}
(a)~On the circle the points $\pm\theta_j$ are ordered
$-\theta_1\le\dots\le-\theta_d\le\theta_d\le\dots\le\theta_1$, so neighbours are
consecutive $\theta$'s or one of the mirror pairs $(\theta_d,-\theta_d)$,
$(\theta_1,2\pi-\theta_1)$.
(b)~$\Delta\lambda_j=\cos\theta_{j+1}-\cos\theta_j=2\sin\frac{\theta_j+\theta_{j+1}}2\sin\frac{\Delta\theta_j}2$.
The first sine is at most $1$, so $\Delta\lambda_j\le2\sin\frac{\Delta\theta_j}2\le\Delta\theta_j$;
and $\frac{\theta_j+\theta_{j+1}}2\in[\frac{\Delta\theta_j}2,\pi-\frac{\Delta\theta_j}2]$,
so it is at least $\sin\frac{\Delta\theta_j}2\ge\Delta\theta_j/\pi$, giving
$\Delta\lambda_j\ge2\Delta\theta_j^2/\pi^2$. Take minima.
(c)~$D_j(t)\le\min(|t|\Delta\lambda_j,\pi)\le\min(|t|\Delta\theta_j,\pi)$; and
$D_j(\pi/\Delta\lambda_j)=\pi$ for the index with $\Delta\theta_j=\dth$.

\subsection{Proof of Theorem~\ref{thm:kernel_f}}
\paragraph{Angular interpolation in $\theta$.}
Recall $\theta_j = \arccos \lambda_j \in [0, \pi]$ with $\theta_1 > \theta_2 > \dots > \theta_d$ and $\Delta\theta_j = \theta_j - \theta_{j+1} > 0$. Define $\tilde{f} : [0, \pi] \to \mathbb{C}$ to be continuous, affine on each interval $[\theta_{j+1}, \theta_j]$ with $\tilde{f}(\theta_j) = f(\lambda_j)$, and constant on $[0, \theta_d]$ and $[\theta_1, \pi]$; extend $\tilde{f}$ to an even $2\pi$-periodic function $g(\theta) := \tilde{f}(|\theta|)$ on $[-\pi, \pi]$. By convexity on each segment, $|g(\theta)| \le \max_j |f(\lambda_j)| = \|f\|_S \le 1$ for all $\theta$, $g(\pm\theta_j) = f(\lambda_j)$, and $g$ is Lipschitz on $[-\pi, \pi]$ with constant
\begin{equation}
  L = \max_{1 \le j \le d-1} \frac{|f(\lambda_{j+1}) - f(\lambda_j)|}{\Delta\theta_j} = L_\theta(S, f) \le \frac{2\|f\|_S}{\delta_\theta}.
\end{equation}

\paragraph{Smoothing.}
Let $\tilde{q} = K_m * g$, i.e., $\tilde{q}(\theta) = \frac{1}{2\pi}\int_{-\pi}^{\pi} K_m(s) g(\theta - s)\,ds$, where $K_m$ is the Fej\'er--Korovkin kernel of Fact~\ref{fact:kernel}. Since $K_m$ and $g$ are even trigonometric functions and $\deg K_m \le m$, $\tilde{q}$ is an even trigonometric polynomial of degree $\le m$, so $q(x) := \tilde{q}(\arccos x)$ is an algebraic polynomial of degree $\le m$, namely $q = \sum_{k=0}^{m} \rho_k \hat{g}_k T_k$ where $g(\arccos x) = \sum_{k=0}^{\infty} \hat{g}_k T_k(x)$. Because $K_m \ge 0$ and $\frac{1}{2\pi}\int_{-\pi}^{\pi} K_m(s)\,ds = 1$, we have $\|q\|_{\infty} = \max_{\theta} |\tilde{q}(\theta)| \le \|g\|_\infty \le \|f\|_S \le 1$. Using $|s| \le \pi |\sin\frac{s}{2}|$ on $[-\pi, \pi]$ and Cauchy--Schwarz,
\begin{equation}
\begin{aligned}
  |\tilde{q}(\theta) - g(\theta)|
  &\le \frac{1}{2\pi}\int_{-\pi}^{\pi} K_m(s) |g(\theta - s) - g(\theta)|\,ds
  \le \frac{L_\theta(S, f)}{2\pi}\int_{-\pi}^{\pi} K_m(s) |s|\,ds \\
  &\le \pi L_\theta(S, f) \left(\frac{1}{2\pi}\int_{-\pi}^{\pi} K_m(s) \sin^2\frac{s}{2}\,ds\right)^{1/2}
   = \pi L_\theta(S, f) \sin\frac{\pi}{2(m+2)},
\end{aligned}
\end{equation}
since $\frac{1}{2\pi}\int_{-\pi}^{\pi} K_m(s)\sin^2\frac{s}{2}\,ds = \frac{1 - \rho_1}{2} = \sin^2\frac{\pi}{2(m+2)}$. Evaluating at $\theta = \theta_j$ gives~\eqref{eq:kernel_bound_f}.

\paragraph{Implementation.}
With $m = \lceil \pi^2 L_\theta(S, f)/(2\eps) \rceil$, the node error is at most $\eps$, so $\|q(H) - f(H)\| \le \eps$ by Lemma~\ref{lem:reduction}(b). Fact~\ref{fact:qsvt} therefore gives a $(1,a+2,\eps+\zeta)$-block-encoding of $f(H)$ with $4m$ queries. When $|f| = 1$ on $\operatorname{spec}(H)$, $f(H)$ is unitary, and implementing $q/2$ and amplifying with three uses (Fact~\ref{fact:oaa} with $s=2$) gives a unitary circuit within $\sqrt7\,\eps+O(\zeta)$ of $f(H)$ in $12m$ queries (App.~\ref{app:bookkeeping}, B.6). The classical preprocessing computes $m+1$ Chebyshev coefficients of $g$ via a fast cosine transform. \hfill$\square$

\subsection{Proof of Theorem~\ref{thm:dual_f}}
\paragraph{Unimodular data ($|f| \equiv 1$ on $S$).}
Let $\Psi = \{\pm \theta_j\} \subset \mathbb{R}/2\pi\mathbb{Z}$ and define $v(\pm\theta_j) = f(\lambda_j)$; this is well defined, including when $\theta_j \in \{0, \pi\}$. The minimal circular separation of $\Psi$ is $\delta_{\mathrm{sym}} \ge 4\pi/f_c$, so Fact~\ref{fact:dual} gives a trigonometric polynomial $q(\theta) = \sum_{|k| \le f_c} c_k e^{ik\theta}$ with $q = v$ on $\Psi$ and $|q(\theta)| \le 1$ for all $\theta$. Symmetrising,
\begin{equation}
  \tilde{q}(\theta) := \frac{1}{2}\bigl(q(\theta) + q(-\theta)\bigr) = \sum_{k=0}^{f_c} a_k \cos(k\theta)
\end{equation}
is an even trigonometric polynomial of degree $\le f_c$ that still interpolates $v$ on $\Psi$ (because $\Psi$ and $v$ are even) and satisfies $\|\tilde{q}\|_\infty \le 1$. Setting $p_f := \sum_{k=0}^{f_c} a_k T_k$, we obtain $\deg p_f \le f_c$, $p_f(\lambda_j) = \tilde{q}(\theta_j) = f(\lambda_j)$ for all $j = 1, \dots, d$, and $\|p_f\|_{\infty} = \max_\theta |\tilde{q}(\theta)| \le 1$.

\paragraph{General bounded data ($|f| \le 1$ on $S$).}
For any $z \in \mathbb{C}$ with $|z| \le 1$, write $z = \frac{1}{2}(u_+ + u_-)$ with unimodular components $u_\pm := e^{i\arg z}\bigl(|z| \pm i\sqrt{1 - |z|^2}\bigr)$, which satisfy $|u_\pm| = 1$ (if $z = 0$, take $u_\pm = \pm 1$). Applying the unimodular construction above separately to $u_+(\lambda_j)$ and $u_-(\lambda_j)$ produces two polynomials $p_+, p_-$ of degree $\le f_c$ with $\|p_\pm\|_{\infty} \le 1$ and $p_\pm(\lambda_j) = u_\pm(\lambda_j)$. Their average $p_f := \frac{1}{2}(p_+ + p_-)$ has degree $\le f_c$, satisfies $p_f(\lambda_j) = f(\lambda_j)$ for all $j$, and obeys $\|p_f\|_{\infty} \le \frac{1}{2}(\|p_+\|_\infty + \|p_-\|_\infty) \le 1$. Hence $\Lambda_m(S) \le 1$ for all $m \ge f_c$, while $\Lambda_m(S) \ge 1$ trivially.

\paragraph{Implementation and rescaling.}
By Lemma~\ref{lem:reduction}(a), $p_f(H) = f(H)$. Fact~\ref{fact:qsvt} yields a $(1, a+2, \zeta)$-block-encoding of $f(H)$ with $4f_c$ queries. When $|f| = 1$ on $\operatorname{spec}(H)$, $f(H)$ is unitary and no amplification is needed: by App.~\ref{app:bookkeeping} (B.3) the circuit is within $\sqrt{2\zeta}$ of $f(H)$. For the last claim, let $\Phi(\theta)=\arccos(\cos\theta\cos\vartheta)$ be the angle of the contracted node $\cos\theta\cos\vartheta$. It is increasing on $[0,\pi]$, with $\Phi(0)=\vartheta$, $\Phi(\pi-\theta)=\pi-\Phi(\theta)$ and $\Phi'(\theta)=\sin\theta\cos\vartheta\,(\sin^2\vartheta+\cos^2\vartheta\sin^2\theta)^{-1/2}$, an increasing function of $\sin\theta$. Hence $G(a)=\Phi(a+\dth)-\Phi(a)$, $a\in[0,\pi-\dth]$, is non-decreasing for $a\le(\pi-\dth)/2$, where $\sin(a+\dth)\ge\sin a$, and symmetric about that point, so $G(a)\ge G(0)=\Phi(\dth)-\vartheta$. Since $\Phi$ is increasing and $\theta_{j+1}+\dth\le\theta_j\le\pi$, every gap between contracted angles satisfies $\Phi(\theta_j)-\Phi(\theta_{j+1})\ge G(\theta_{j+1})\ge G(0)$. Moreover $G(0)=2\vartheta$ when $\cos\dth\cos\vartheta=\cos3\vartheta$, i.e.\ $\sin^2\vartheta=\frac12\sin^2\frac{\dth}2$, the value in the statement ($3\vartheta\le\pi$ because $\vartheta\le\frac\pi4$). The contracted angles lie in $[\vartheta,\pi-\vartheta]$, so no contracted node is at $\pm1$, the mirror terms are also at least $2\vartheta$, and $\dsym(S\cos\vartheta)\ge2\vartheta=\delta^*$ by Lemma~\ref{lem:elem}(a). Since $f_c$ is an integer and $f_c\ge4\pi/\delta^*\ge4\pi/\dsym(S\cos\vartheta)$, the first part of the theorem, applied to $S\cos\vartheta$ with the data $f(\lambda_j)$ at $\lambda_j\cos\vartheta$, gives $P$; then $p_f(x)=P(x\cos\vartheta)$ has the same degree, interpolates $f$ on $S$ and satisfies $\max_{[-1,1]}|p_f|=\max_{|y|\le\cos\vartheta}|P(y)|\le1$. Finally, $\arcsin y\ge y$ gives $\delta^*\ge\sqrt2\sin\frac{\dth}2$, and $\sin(cx)\ge c\sin x$ for $c\in[0,1]$, $x\in[0,\frac\pi2]$, gives $\delta^*\le\dth/\sqrt2$. \hfill$\square$

\subsection{Proof of Corollary~\ref{cor:exp_bounded}}
For $f=e^{-itx}$, $|f(\lambda_{j+1})-f(\lambda_j)|=2\sin\frac{D_j(t)}2\le D_j(t)$, so
$L_\theta(S,e^{-it\cdot})\le V(S,t)\le\min\{|t|,\pi/\dth\}$ by
Lemma~\ref{lem:elem}(c). Part~1 follows from Theorem~\ref{thm:kernel_f} and
part~2 from Theorem~\ref{thm:dual_f}, with $|f|\equiv1$ on $S$. \hfill$\square$

\subsection{The kernel used in the numerics}
$K=F_M^2$ with
$F_M(\theta)=\bigl(\frac{\sin(M\theta/2)}{M\sin(\theta/2)}\bigr)^2=\frac1M\sum_{|k|<M}(1-\frac{|k|}M)e^{ik\theta}$
and $M=f_c/2+1$, so $K$ has degree $f_c$. The $2|\Psi|$ unknowns $(a_\psi,b_\psi)$
solve $q(\psi)=v(\psi)$, $q'(\psi)=0$; the cost is $O(d^3)$. \hfill$\square$

\section{Proofs of the lower bounds}\label{app:lower}

\subsection{Proof of Theorem~\ref{thm:degnorm_f} and Corollary~\ref{cor:exp_lower}(1)}
Let $\Delta=f(\lambda_k)-f(\lambda_j)$ and choose $\beta$ with $e^{-i\beta}\Delta=|\Delta|$.
Then $u(\theta)=\operatorname{Re}\bigl(e^{-i\beta}q(\cos\theta)\bigr)$ is a real
trigonometric polynomial of degree $\le m$ with $|u|\le B$, hence
$mB$-Lipschitz by Fact~\ref{fact:ineq}(b), and
$u(\theta_k)-u(\theta_j)\ge|\Delta|-2\eps$ because the node errors are at most
$\eps$. Thus $mB|\theta_k-\theta_j|\ge|\Delta|-2\eps$, which is
Theorem~\ref{thm:degnorm_f}. For $f=e^{-itx}$ the sharper form of
Corollary~\ref{cor:exp_lower}(1) follows from Fact~\ref{fact:ineq}(c). Let $\phi_j=-t\lambda_j$, $\phi_k=-t\lambda_k$; the angle between $e^{i\phi_j}$ and
$e^{i\phi_k}$ is $D\in[0,\pi]$. Choose $\alpha$ such that $e^{-i\alpha}e^{i\phi_j}$
and $e^{-i\alpha}e^{i\phi_k}$ are symmetric about the imaginary axis, with real
parts $+\sin\frac D2$ and $-\sin\frac D2$. Let $u(\theta)=\operatorname{Re}\bigl(e^{-i\alpha}q(\cos\theta)\bigr)/B$.
It is a real trigonometric polynomial of degree $\le m$ (the real part of a
polynomial in $\cos\theta$ is the polynomial with the real parts of the
coefficients), $|u|\le1$, and
\[
u(\theta_j)\ge\frac{\sin\frac D2-\eps}B,\qquad u(\theta_k)\le-\frac{\sin\frac D2-\eps}B.
\]
By Fact~\ref{fact:ineq}(c), $\arcsin u$ is $m$-Lipschitz, so
$2\arcsin\bigl((\sin\frac D2-\eps)/B\bigr)\le\arcsin u(\theta_j)-\arcsin u(\theta_k)\le m|\theta_j-\theta_k|$.
The second form follows from $\arcsin y\ge y$. \hfill$\square$

\subsection{Proof of Theorem~\ref{thm:query_f} and Corollary~\ref{cor:exp_lower}(2)}
For $x=\cos\theta\in[-1,1]$ let $R(x)=\bigl(\begin{smallmatrix}x&\sqrt{1-x^2}\\\sqrt{1-x^2}&-x\end{smallmatrix}\bigr)$,
a reflection with $\bra0R(x)\ket0=x$. Writing $R(\theta)$ for $R(\cos\theta)$, since $R(\theta)R(\theta')$ is a rotation by
$\theta-\theta'$ and $R(\theta')^2=I$,
$\norm{R(\cos\theta)-R(\cos\theta')}=\norm{\mathrm{Rot}(\theta-\theta')-I}=2|\sin\frac{\theta-\theta'}2|$.
On one system qubit and one block-encoding ancilla define
\begin{equation}
U^{(0)}=\ket0\!\bra0\otimes R(\lambda_j)+\ket1\!\bra1\otimes R(\lambda_k),\qquad
U^{(1)}=\ket0\!\bra0\otimes R(\lambda_k)+\ket1\!\bra1\otimes R(\lambda_j).
\end{equation}
These are $(1,1,0)$-block-encodings of $H^{(0)}=\diag(\lambda_j,\lambda_k)$ and
$H^{(1)}=\diag(\lambda_k,\lambda_j)$, both with spectrum in $S$, and
$\norm{U^{(0)}-U^{(1)}}=2\sin\frac{\theta_j-\theta_k}2$; the same holds for the
inverses (each $U^{(b)}$ is Hermitian and unitary) and the controlled versions.
Replacing the $N_{\rm q}$ queries one at a time (a telescoping sum whose terms are
bounded by the oracle distance, the surrounding factors being unitary),
$\norm{\mathcal A^{(0)}-\mathcal A^{(1)}}\le2N_{\rm q}\sin\frac{\theta_j-\theta_k}2$. On the
other hand, with $\ket+=(\ket0+\ket1)/\sqrt2$,
\begin{equation}
\norm{e^{-itH^{(0)}}\ket+-e^{-itH^{(1)}}\ket+}= \abs{e^{-it\lambda_j}-e^{-it\lambda_k}}
=2\Bigl|\sin\tfrac{t(\lambda_k-\lambda_j)}2\Bigr|,
\end{equation}
and each $\mathcal A^{(b)}\ket+\ket0$ is within $\eps$ of its target. The triangle
inequality gives $2|\sin\frac{t(\lambda_k-\lambda_j)}2|-2\eps\le2N_{\rm q}\sin\frac{\theta_j-\theta_k}2$,
which is Corollary~\ref{cor:exp_lower}(2). For a general $f$ the same argument, with
$\norm{f(H^{(0)})\ket+-f(H^{(1)})\ket+}=|f(\lambda_j)-f(\lambda_k)|$, gives
Theorem~\ref{thm:query_f}. If only the blocks $A^{(b)}=(\bra0\otimes I)\mathcal A^{(b)}(\ket0\otimes I)$ are within $\eps$ of $f(H^{(b)})$, the same chain holds with $\norm{A^{(0)}\ket+-A^{(1)}\ket+}\le\norm{A^{(0)}-A^{(1)}}\le\norm{\mathcal A^{(0)}-\mathcal A^{(1)}}$ in place of the distance between the output states, since a block of an operator has at most its norm.
\hfill$\square$

\subsection{Proof of Corollary~\ref{cor:decides}}
(a)~Lower bound: apply Corollary~\ref{cor:exp_lower}(2) to the pair with
$\Delta\theta_j=\dth$, at the time $t=\pi/\Delta\lambda_j$. Upper bound:
Theorem~\ref{thm:dual_f} with $\hat\delta$, which above the floor gives $4f_c\approx16\pi/\hat\delta$; the bounds on the ratio follow from $\hat\delta\ge\sqrt2\sin(\dth/2)$ and, when $\hat\delta=\dth$, from $\sin(\dth/2)\le\dth/2$. (b)~follows from (a), Lemma~\ref{lem:elem}(b) and
$d\le1+2/\delta_S$; the classical preprocessing of Theorem~\ref{thm:dual_f} is $\mathrm{poly}(f_c,\log(1/\eps),\log(2+|t|))$. (c)~is the expansion of the bound for
small $t\Delta\lambda_j$, with $\bar\theta_j=\frac12(\theta_j+\theta_{j+1})$.
(d)~Let $\Delta\theta_j=\dth$ and interpolate the real data $v_j=1$, $v_{j+1}=-1$,
$v_i=1$ otherwise: $q=I_S[v]$ is real of degree $\le d-1$ with $\norm q_\infty\le\Lam$.
Applying Fact~\ref{fact:ineq}(c) to $u=q(\cos\theta)/\Lam$ gives
$2\arcsin(1/\Lam)\le(d-1)\dth$, i.e.\ $\Lam\ge1/\sin((d-1)\dth/2)$ when
$(d-1)\dth<\pi$, and then $(d-1)\Lam\ge(d-1)/\sin((d-1)\dth/2)\ge2/\dth$. If
$(d-1)\dth\ge\pi$ then $(d-1)\Lam\ge d-1\ge\pi/\dth$. The bounded
route costs $4\max(128,2\lceil2\pi/\hat\delta\rceil)$ queries, with $\hat\delta\ge\sqrt2\sin(\dth/2)\ge\sqrt2\,\dth/\pi$, against
at least $4(d-1)\Lam\ge8/\dth$ for the minimal-degree route, because $2k+1\ge1/\sin\frac\pi{2(2k+1)}\ge\Lam$ in Theorem~\ref{thm:min}. The bound $\Lam\sin((d-1)\dth/2)\ge1$ is attained for $d=2$, $S=\{-c,c\}$. \hfill$\square$

\subsection{Proof of Proposition~\ref{prop:half}}
(a)~For even $d$ the two central nodes are $\pm\frac h2=\pm\frac1{d-1}$, with angular
gap $2\arcsin\frac1{d-1}$; this is the smallest gap because $d\theta/d\lambda=1/\sin\theta$
is minimal at the centre (the integral of the even, $|u|$-increasing function
$1/\sqrt{1-u^2}$ over an interval of fixed length is smallest when the interval is
centred). At $t_\star$ every consecutive pair has $D=\pi$. Corollary~\ref{cor:exp_lower}(1)
with $\eps=0$ and $B=B_m$ gives $\arcsin(1/B_m)\le m\dth/2$; for $m\dth<\pi$ this is
$B_m\ge1/\sin(m\dth/2)$, and for $B_m=1$ it is $m\ge\pi/\dth$.
(b)~By Proposition~\ref{prop:alias} it suffices to approximate $e^{-ibx}$ with
$|b|\le\pi(d-1)/2$. By the Jacobi--Anger expansion
$e^{-ibx}=J_0(b)+2\sum_{k\ge1}(-i)^kJ_k(b)T_k(x)$, truncation at degree $r$ has
error $\le2\sum_{k>r}|J_k(b)|$, which is below $\eps/2$ for $r=|b|(1+o(1))$ as
$|b|\to\infty$ at fixed $\eps$ and for $r\ge\frac e2|b|+\ln\frac4\eps$ in general
\cite{GSLW19}; dividing by $1+\eps/2$ gives sup norm $\le1$ and node error $\le\eps$. (For $\eps=10^{-2}$ the truncation degree is
$31,58,111,214,419,826$ for $d=16,32,64,128,256,512$, against the lower bound
$21.4,44.3,90.0,181.5,364.5,730.3$ of Corollary~\ref{cor:exp_lower}(1); the ratio tends
to $1$ slowly.)
(c)~If $\Lambda_{S'_N}^{1/N}\to1$, the normalised counting measures $\nu_N$ of
$S'_N$ converge weakly to the equilibrium measure
$d\mu=\frac{dx}{\pi\sqrt{1-x^2}}$ of $[-1,1]$ \cite{BBCL92}. (Heuristically,
$|\ell_j(x)|\approx\exp N(U^\nu(x_j)-U^\nu(x))$ with the logarithmic potential
$U^\nu$, so subexponential $\Lam$ forces $U^\nu$ to be constant on $[-1,1]$.) For
$I=[-w,w]$, $\nu_N(I)\ge\frac1N\#(S_d\cap I)\to w/c$, because
equispaced points have density $d/2$ per unit length. Hence
$w/c\le\mu(I)=\frac2\pi\arcsin w$ for every $w$, i.e.\ $c\ge w/(\frac2\pi\arcsin w)$, which increases to $\frac\pi2$ as
$w\to0$ (values $1.5000$, $1.5602$, $1.5701$ at $w=0.5,0.2,0.05$).
Near the centre the arcsine density is $1/\pi$ per unit length against $d/(2N)$ for
the equispaced nodes, whence $N\ge\frac\pi2d$. \hfill$\square$

\section{Proof of Theorem~\ref{thm:band}}\label{app:band}

\emph{Step 1 (Weyl).} $|\lambda_k(H)-\lambda_k(H_0)|\le\eta\norm V\le\eta$ for the
ordered eigenvalues, and $\lambda_k(H_0)\in S_0$. Every $\mu\in\spec(H)$ is thus
within $\eta$ of some node $\lambda_a\in S_0$; both lie in $[-1,1]$.

\emph{Step 2 (three-term bound).} For any polynomial $p$,
\begin{equation}
\abs{p(\mu)-e^{-it\mu}}\le \abs{p(\mu)-p(\lambda_a)}+\abs{p(\lambda_a)-e^{-it\lambda_a}}+\abs{e^{-it\lambda_a}-e^{-it\mu}}
\le\eta D_p(\eta)+\xi_p(t)+\eta|t|,
\end{equation}
by the mean value inequality on $p$ (integral form, valid for complex $p$) and on
$x\mapsto e^{-itx}$. For $p=q_t$ the middle term vanishes, which gives the first
bound in (a); for $p_t$ of Theorem~\ref{thm:dual_f} it also vanishes (part (c)); for the
approximant of Theorem~\ref{thm:kernel_f} it is the node error of that theorem (part (b)).

\emph{Step 3 (derivative bounds).} Markov: $\norm{q_t'}_\infty\le(d-1)^2\norm{q_t}_\infty\le(d-1)^2\Lambda_{S_0}$
(Fact~\ref{fact:ineq}(a) and Lemma~\ref{lem:norm}). With Fact~\ref{fact:ineq}(b)
instead, $|q'(x)|\le\deg q\,\norm q_\infty/\sqrt{1-x^2}$, which is better away from
$\pm1$ and gives (b) and (c) with $\deg q=m$, $\deg p_t\le f_c$, sup norms
$\le1$ and $|x|\le x_b$.

\emph{Step 3$'$ (second-order bound in (c)).} Let $\tilde q(\theta)=p_t(\cos\theta)$,
an even trigonometric polynomial of degree $\le f_c$ with $|\tilde q|\le1$. By
construction (the condition $q'(\psi)=0$ of Fact~\ref{fact:dual}, preserved by
symmetrisation and by the averaging in the proof of Theorem~\ref{thm:dual_f}),
$\tilde q'(\theta_j)=0$. Bernstein's inequality applied twice gives
$\norm{\tilde q''}_\infty\le f_c^2$, so Taylor's theorem with remainder gives
$|p_t(\cos\theta)-p_t(\lambda_j)|\le\frac{f_c^2}2(\theta-\theta_j)^2$. With
$\mu=\cos\theta$ in the band of $\lambda_a$, $|\theta-\theta_a|\le\Delta\theta_a(\eta)$;
inserting this in Step~2 in place of $\eta D_p(\eta)$ gives
\eqref{eq:band_dual_second_exp}.

\emph{Step 3$''$ (contracted polynomial in (c)).} Let $c=\cos\vartheta$ and $p_t(x)=P(cx)$, where
$P$ is the polynomial of Theorem~\ref{thm:dual_f} for the node set $cS_0$ and the data
$e^{-it\lambda_j}$. Steps~3 and~3$'$ apply to $p_t$ as they stand: $\deg p_t\le f_c$,
$\norm{p_t}_\infty\le1$, and $\frac{d}{d\theta}p_t(\cos\theta)$ vanishes at $\theta_j$ by the chain rule.
In addition, $\tilde Q(\phi)=P(\cos\phi)$ is an even trigonometric polynomial of degree $\le f_c$
with $|\tilde Q|\le1$ and $\tilde Q'(\pm\Phi_j)=0$, where $\Phi_j=\arccos(c\lambda_j)\in[\vartheta,\pi-\vartheta]$,
and $p_t(x)=\tilde Q(\arccos cx)$. For $|x|\le x_b\le1$,
\begin{equation}
\Bigl|\frac{d}{dx}\arccos(cx)\Bigr|=\frac{c}{\sqrt{1-c^2x^2}}=\frac1{\sqrt{1-x^2+\tan^2\vartheta}}\le\frac1{\sqrt{1-x_b^2+\tan^2\vartheta}}=\frac{u}{f_c\,\eta}.
\end{equation}
The second expression is at most $1/\sqrt{1-x^2}=|\frac{d}{dx}\arccos x|$, so $\Delta\Phi_j(\eta)\le\Delta\theta_j(\eta)$. Each band,
intersected with $[-1,1]$, is an interval that contains its node and lies in $|x|\le x_b$, so
$|\arccos(c\mu)-\Phi_a|\le\Delta\Phi_a(\eta)\le u/f_c$ for $\mu$ in the band of $\lambda_a$. Taylor's theorem for
$\tilde Q$ at $\Phi_a$, with $\norm{\tilde Q''}_\infty\le f_c^2$ (Fact~\ref{fact:ineq}(b), twice), gives
$|p_t(\mu)-p_t(\lambda_a)|\le\frac12f_c^2\Delta\Phi_a(\eta)^2\le\frac12u^2$, which replaces $\eta D_p(\eta)$ in Step~2; this is
\eqref{eq:band_dual_contr}, with $u\le f_c\,\eta\cot\vartheta$ and
$\cot^2\vartheta=(1+\cos^2\frac{\dth}2)/\sin^2\frac{\dth}2\le2/\sin^2\frac{\dth}2$. Note that
$p_t'(\lambda_j)=-c\,\tilde Q'(\Phi_j)/\sin\Phi_j=0$ at every node, including $\lambda_j=\pm1$, whereas
for the polynomial without contraction $p'(\pm1)=\mp\tilde q''(\theta_j)$ need not vanish: this is the origin of the
$O(f_c^2\eta)$ term at the endpoints.

\emph{Step 4.} Lemma~\ref{lem:reduction}(b) turns the scalar bound into the
operator bound. The cost is that of Theorem~\ref{thm:min} for $(d,\Lambda_{S_0})$:
the polynomial $q_t$ still has sup norm $\le\Lambda_{S_0}$, and $q_t(H)$ is within
the stated error of a unitary, which Fact~\ref{fact:oaa} tolerates. Since $q_t(H)$ is normal, amplification acts on its moduli $\sigma$ as $\sigma\mapsto\sin\bigl((2k+1)\arcsin(\sigma\sin\tfrac\pi{2(2k+1)})\bigr)=1-O((\sigma-1)^2)$ and leaves its phases unchanged, so the amplified circuit is within $\eps'+O(\eps'^2)$ of $e^{-itH}$ when $\norm{q_t(H)-e^{-itH}}\le\eps'$. (If $\Lambda_{S_0}=1$, i.e.\ $S_0=\{-1,1\}$, there is no amplification and Step~5 applies to $q_t$.)

\emph{Step 5 (the bounded routes as circuits).} Let $p$ be a polynomial with
$\norm p_\infty\le1$ such that, on $\spec(H)$, $|p(\mu)-e^{-it\mu}|\le\eta|t|+w$ and
$|p(\mu)|\ge1-w$; this holds for $p_t$ and for the kernel approximant with $w$
the bound of Steps~2--3$''$ on $|p(\mu)-p(\lambda_a)|$, plus the node error in the
case of the kernel, because $|p(\lambda_a)|\ge1-\xi_p(t)$. By
App.~\ref{app:bookkeeping} (B.3) with $\xi=\eta|t|+w$ and
$\gamma=1-\min|p|^2\le2w$, the ancillas of the circuit of Fact~\ref{fact:qsvt}
are found in $\ket0$ with probability $\ge(1-w)^2\ge1-2w$, the normalised
post-selected state is within $(\eta|t|+w)+w$ of the target, and the error
without post-selection is at most $\sqrt{(\eta|t|+w)^2+2w}\le\eta|t|+w+\sqrt{2w}$.
For three uses (B.6(i)) the block is, up to a sign, $\hat p(H)$ with
$\hat p=\frac12p(3-|p|^2)$ on $\spec(H)$: $|\hat p-p|\le1-|p|\le w$ and
$1-|\hat p|\le\frac32w^2$, so that $\xi\le\eta|t|+2w$, $\gamma\le3w^2$ and the error of
the circuit is at most $\sqrt{(\eta|t|+2w)^2+3w^2}\le\eta|t|+(2+\sqrt3)w$.

\emph{Check (E8).} $d=8$, $\Lambda_{S_0}=2.287$, $\eta=10^{-3}$, $t=10^3$: error
$0.38$, bound with $\norm{q_t'}_\infty$ computed directly $1.01$, bound with Markov
$1.11$. The error is $\Theta(\eta t)$: slope $1.000$ in $t$ and proportional to
$\eta$. \hfill$\square$

\section{Proof of Theorem~\ref{thm:stab}}\label{app:stab}

Write $p(\theta)=P(\cos\theta)=\cos d\theta+e(\theta)$ with $e(\theta)=E(\cos\theta)$;
$p$ and $e$ are real even trigonometric polynomials of degree $d$ and $\le d-1$,
and $|e|\le\mu$. Let $a=\arcsin\mu\in[0,\frac\pi2)$ and $\kappa=\frac{1+\mu}{1-\mu}$.

\emph{Step 1: location of the roots.} At $\theta=k\pi/d$, $k=0,\dots,d$,
$p=(-1)^k+e$ has the sign $(-1)^k$. So $p$ vanishes in each of the $d$ intervals
$(\frac{(k-1)\pi}d,\frac{k\pi}d)$, and $P$, of degree $d$, has exactly these $d$
simple roots $x_k=\cos\theta_k$. At a root $|\cos d\theta_k|=|e(\theta_k)|\le\mu$,
which inside the interval forces $|d\theta_k-(k-\frac12)\pi|\le a$. The $2d$ points
$\pm\theta_k$ of the circle are therefore $\psi_k=((k-\frac12)\pi+a_k)/d$ with
$|a_k|\le a$, $k=-d+1,\dots,d$: a perturbation by at most $a/d$ of an equispaced
grid of spacing $\pi/d$. Any two are at distance $\ge(\pi-2a)/d=2\arccos(\mu)/d$,
and $\arccos\mu=2\arcsin\sqrt{(1-\mu)/2}\ge\sqrt{2(1-\mu)}$. This is (i).

\emph{Step 2: the derivative at a root.} $p'(\theta_k)=-d\sin d\theta_k+e'(\theta_k)$.
Let $v=e(\theta_k)^2\in[0,\mu^2]$. Then $|\sin d\theta_k|=\sqrt{1-v}$, and
Fact~\ref{fact:ineq}(c) applied to $e/\mu$ gives $|e'(\theta_k)|\le(d-1)\sqrt{\mu^2-v}$.
Hence
\begin{equation}
|p'(\theta_k)|\ge d\sqrt{1-v}-(d-1)\sqrt{\mu^2-v}\ge d\,\frac{1-\mu^2}{\sqrt{1-v}+\sqrt{\mu^2-v}}\ge  d\,\frac{1-\mu^2}{1+\mu}=d(1-\mu).
\end{equation}
Since $P'(\cos\theta)=-p'(\theta)/\sin\theta$, this is (ii). (The two terms cannot
be extremal at the same point, which removes the threshold $\mu<1/\sqrt2$ of a
cruder estimate that bounds $|\sin d\theta_k|\ge\sqrt{1-\mu^2}$ and
$|E'|\le d\mu/\sin\theta$ separately.)

\emph{Step 3: two bounds for one Lagrange function.} $\ell_k(x)=P(x)/((x-x_k)P'(x_k))$.
For $x=\cos\varphi$, $\varphi\in[0,\pi]$, put $A=\frac{\varphi+\theta_k}2\in(0,\pi)$ and
$B=\frac{\varphi-\theta_k}2$, so that $|\cos\varphi-\cos\theta_k|=2\sin A\,|\sin B|$ and
\begin{equation}\label{eq:lagr}
|\ell_k(\cos\varphi)|=\frac{|p(\varphi)|\sin\theta_k}{2\sin A\,|\sin B|\,|p'(\theta_k)|}.
\end{equation}
\emph{Far bound.} $\sin\theta_k=\sin(A-B)\le\sin A+|\sin B|$, $|p|\le1+\mu$ and (ii) give
\[
|\ell_k(\cos\varphi)|\le\frac\kappa{2d}\Bigl(\frac1{|\sin\frac{\varphi-\theta_k}2|}+\frac1{|\sin\frac{\varphi+\theta_k}2|}\Bigr),
\]
one term for the root and one for its mirror image $-\theta_k$.
\emph{Near bound.} First, $\sin\theta_k\le2\sin A$: if $A\le\frac\pi2$ then
$\frac{\theta_k}2\le A$ gives $\sin\theta_k\le2\sin\frac{\theta_k}2\le2\sin A$; if
$A>\frac\pi2$ then $\pi-A\ge\frac{\pi-\theta_k}2$ gives $\sin A\ge\cos\frac{\theta_k}2\ge\frac12\sin\theta_k$.
Second, $p(\theta_k)=0$ and Bernstein's inequality $\norm{p'}_\infty\le d\norm p_\infty$
give $|p(\varphi)|\le d(1+\mu)\cdot2|B|$. Third, $|B|/|\sin B|\le\frac\pi2$.
Inserting in \eqref{eq:lagr} with (ii),
$|\ell_k(\cos\varphi)|\le2\kappa\,|B|/|\sin B|\le\pi\kappa$ for all $\varphi$.

\emph{Step 4: summation.} Fix $\varphi=c\pi/d$, $c\in[0,d]$. In units of $\pi/d$ the
$2d$ points $\psi$ sit within $a/\pi<\frac12$ of the half-integers of the window
$(c-d,c+d]$, which contains one representative of each. Call \emph{near} the two
points attached to the half-integers closest to $c$ on either side, and let $\mathcal N$ be
the set of the at most two roots to which they belong. For $k\in\mathcal N$ use the near bound:
contribution $\le2\pi\kappa$. For $k\notin\mathcal N$ both $\theta_k$ and its mirror are far
points; use the far bound. On each side the $m$-th closest half-integer ($m\ge2$)
is at distance $\ge m-1$, so the corresponding point is at circular distance
$\ge((m-1)\pi-a)/d$ from $\varphi$ (representatives outside the window are
farther). With $\sin\frac u2\ge\frac u\pi$ on $[0,\pi]$,
\begin{equation}
\sum_{k\notin\mathcal N}|\ell_k|\le\frac\kappa{2d}\cdot2\sum_{m=2}^d\frac{\pi d}{(m-1)\pi-a}
=\kappa\sum_{m=1}^{d-1}\frac1{m-a/\pi}\le \kappa\sum_{m=1}^{d-1}\frac1{m-\frac12}\le\kappa\bigl(2+\ln(2d-3)\bigr).
\end{equation}
Adding, $\ell_S(\cos\varphi)\le\kappa(2\pi+2+\ln2d)$ for every $\varphi$, which is
(iii). \hfill$\square$

\section{Orthogonal-polynomial certificate}\label{app:cert}

\emph{Proof of Proposition~\ref{prop:op}.} Let $\mu$ be a probability measure with
$\operatorname{supp}\mu=\spec H$ and $d$ atoms of positive weight, and let $\pi_k$ be
its monic orthogonal polynomials for $\langle f,g\rangle=\int fg\,d\mu$. The inner
product only sees values on the $d$ atoms, and polynomials of degree $\le d-1$
span all functions on them, so $\pi_d$, being orthogonal to all of them, is
orthogonal to itself: $\int\pi_d^2d\mu=\sum_jw_j\pi_d(\lambda_j)^2=0$, hence
$\pi_d(\lambda_j)=0$ for all $j$ and $\pi_d=\prod_{\lambda\in\spec H}(x-\lambda)$
is the annihilating polynomial; $\beta_d=\langle\pi_d,\pi_d\rangle/\langle\pi_{d-1},\pi_{d-1}\rangle=0$.
The characteristic polynomial of the $d\times d$ Jacobi matrix is $\pi_d$, so the
atoms are its eigenvalues (Golub--Welsch \cite{GW69}). \hfill$\square$

Given Chebyshev moments $\chi_k=\int T_k\,d\mu$, the modified-Chebyshev algorithm
\cite{Gautschi04} returns $(\alpha_k,\beta_k)$ from $2d$ moments in $O(d^2)$
operations, the first near-zero $\beta_k$ giving $d$; the nodes, $\Lam$ and the gaps follow.
For $H=f(A)$ in the Bose--Mesner algebra of a distance-regular graph, $\frac1N\tr(H^k)=(f(\widehat B)^k)_{00}$ and $\chi_k=(T_k(f(\widehat B)))_{00}$ with $\widehat B$ the rescaled
$(D+1)$-dimensional intersection matrix \cite{BCN89}, computed in $\mathrm{poly}(n)$.
Power moments are avoided: their Hankel matrix is exponentially ill-conditioned
(condition number $7\times10^7$ already for $d=12$ Chebyshev nodes), the counterpart for moments of the ill-conditioning of equispaced interpolation. The map from \emph{Chebyshev}
moments to the nodes is mild; if the noise is placed on the Chebyshev moments, the
Hankel route and the Chebyshev route give the same nodes in exact arithmetic, so
the failure of Prony in Fig.~\ref{fig:cert} refers to independent noise on the
power moments.

\section{Proofs for Sections~\ref{sec:encoding} and \ref{sec:johnson}}\label{app:encoding}

\subsection{Proof of Proposition~\ref{prop:evol}}
(a)~Let first $|f|=1$ on $S_A$. Apply Fact~\ref{fact:dual} to
$\Psi=\{\psi_j\}$, whose separation is $\delta_\tau\ge4\pi/f_c$, with data
$v(\psi_j)=f(\lambda_j)$: it gives $q(\theta)=\sum_{|k|\le f_c}c_ke^{ik\theta}$ with
$q(\psi_j)=f(\lambda_j)$ and $|q|\le1$. For $|f|\le1$ average two such
interpolants as in the proof of Theorem~\ref{thm:dual_f}. With $A=\sum_j\lambda_j\Pi_j$,
$\sum_kc_kO_\tau^k=\sum_jq(-\tau\lambda_j)\Pi_j=f(A)$. The Laurent polynomial
$q(z)=\sum_{|k|\le f_c}c_kz^k$ satisfies $|q|\le1$
on the unit circle, so Fact~\ref{fact:gqsp} with $O=O_\tau$ gives a $(1,1,\zeta)$-block-encoding
$W'$ of $q(O_\tau)=f(A)$ with $f_c$ queries to controlled-$O_\tau$ and $f_c$ to
controlled-$O_\tau^\dagger$. If $f(A)$ is unitary, measuring the
ancilla of $W'\ket0\ket\psi$ gives $0$ with probability
$\ge\norm{(f(A)+R)\ket\psi}^2\ge(1-\zeta)^2$, $\norm R\le\zeta$, and the
post-measurement state is within $2\zeta$ of $f(A)\ket\psi$ (as in B.3).
(b)~As in the proof of Theorem~\ref{thm:query_f}, with
$O^{(b)}=e^{-i\tau H^{(b)}}$ for $H^{(0)}=\diag(\lambda_j,\lambda_k)$ and
$H^{(1)}=\diag(\lambda_k,\lambda_j)$:
$\norm{O^{(0)}-O^{(1)}}=|e^{-i\tau\lambda_j}-e^{-i\tau\lambda_k}|=2|\sin\frac{\tau(\lambda_k-\lambda_j)}2|$,
and the same for inverses and controlled versions. For the supremum take the pair
that realises $\delta_\tau$, for which $|\sin\frac{\tau(\lambda_k-\lambda_j)}2|=\sin\frac{\delta_\tau}2$,
and $t=\pi/(\lambda_k-\lambda_j)$.
(c)~$\tau\lambda_j=\tau\lambda_1+2\pi n_j/N$ with distinct $n_j\in\{0,\dots,N-1\}$, so
the phases are distinct $N$-th roots of unity up to a common factor.
\hfill$\square$

\subsection{Triangular numbers modulo powers of two}
\begin{lemma}\label{lem:triangular}
For $r\ge0$ the numbers $\mathcal T_s=s(s+1)/2$, $s=0,\dots,2^r-1$, are distinct modulo
$2^r$.
\end{lemma}
\begin{proof}
$\mathcal T_s\equiv\mathcal T_{s'}\pmod{2^r}$ iff $(s-s')(s+s'+1)\equiv0\pmod{2^{r+1}}$. The two
factors have odd sum $2s+1$, so one of them is odd and $2^{r+1}$ divides the
other. If $s-s'$ is the even one, $|s-s'|<2^r$ forces $s=s'$; if $s+s'+1$ is the
even one, $1\le s+s'+1\le2^{r+1}-1$ makes divisibility impossible.
\end{proof}

\subsection{Proof of Proposition~\ref{prop:johnson}}

\paragraph{The spectrum.} Write $S^\pm=\sum_i\sigma^\pm_i$ and
$N_\uparrow=\sum_i\sigma^+_i\sigma^-_i$. Then
\begin{equation}
A=\sum_{i\ne j}\sigma^+_i\sigma^-_j=S^+S^--N_\uparrow,\qquad
S^+S^-=S_x^2+S_y^2+S_z,\qquad S_z=N_\uparrow-\tfrac n2,
\end{equation}
so $A=S_x^2+S_y^2-\frac n2=\mathbf S^2-S_z^2-\frac n2$. At half filling,
$N_\uparrow=k=\frac n2$, so $S_z=0$ and $\mathbf S^2=s(s+1)$, where every
$s=0,\dots,k$ occurs. This gives $\lambda_s=s(s+1)-k$, which is \eqref{eq:johnspec}.

\paragraph{(a) The walk encodings (J1) and (J2).} The strategy is to bound the
angular gap of the two lowest nodes, $s=0$ and $s=1$, and then use
Corollary~\ref{cor:decides}(a), which gives $\sup_tN_{\rm q}\ge(1-\eps)/\sin(\dth/2)$.
Between two nodes $x_0<x_1$ with $|x|\le x_{\max}<1$ on $[x_0,x_1]$,
\begin{equation}\label{eq:johngap}
\theta_0-\theta_1=\int_{x_0}^{x_1}\frac{dx}{\sqrt{1-x^2}}
\le\frac{x_1-x_0}{\sqrt{1-x_{\max}^2}}.
\end{equation}
\emph{(J1)}, $\alpha=k^2$, $c=0$. The encoded nodes are
$x_s=\frac{s(s+1)-k}{k^2}\in[-\frac1k,1]$, so
\[
x_0=-\frac1k,\qquad x_1=\frac{2-k}{k^2},\qquad x_1-x_0=\frac2{k^2},\qquad
x_{\max}=\frac1k .
\]
By \eqref{eq:johngap},
\[
\dth\le\theta_0-\theta_1\le\frac2{k^2}\cdot\frac k{\sqrt{k^2-1}}=\frac2{k\sqrt{k^2-1}},
\qquad\text{so}\qquad
\sin\frac\dth2\le\frac\dth2\le\frac1{k\sqrt{k^2-1}}
\]
and
\[
\sup_tN_{\rm q}\ge(1-\eps)\,k\sqrt{k^2-1}\ge(1-\eps)(k^2-1).
\]
\emph{(J2)}, $\alpha=k(2k-1)$, $c=0$. Now
\[
x_0=-\frac1{2k-1},\qquad x_1-x_0=\frac2{k(2k-1)},\qquad x_{\max}=\frac1{2k-1},
\]
and \eqref{eq:johngap} gives
\[
\dth\le\frac2{k(2k-1)}\cdot\frac{2k-1}{\sqrt{(2k-1)^2-1}}=\frac1{k\sqrt{k(k-1)}},
\qquad
\sup_tN_{\rm q}\ge2(1-\eps)\,k\sqrt{k(k-1)}\ge2(1-\eps)\,k(k-1).
\]
\emph{Upper bound for both.} The spectrum lies on the lattice $-k+2\Z$, so by
Proposition~\ref{prop:alias}, in the encoded variable, every time is equivalent
to one of length at most $\pi\alpha/2$, i.e.\ $\pi k^2/2$ for (J1) and
$\pi k(2k-1)/2$ for (J2). Ordinary simulation for that time costs
$O(k^2+\log\frac1\eps)$.

\paragraph{(b) The tight affine encoding (J3).} With $\alpha=\frac{k(k+1)}2$ and
$c=\frac{k(k-1)}2$ the encoded nodes are
\[
x_s=\frac{2s(s+1)}{k(k+1)}-1,\qquad s=0,\dots,k,
\]
so $x_0=-1$ and $x_k=1$. It is convenient to measure angles from $\pi$:
$\varphi_s\coloneqq\pi-\theta_s$. Since $\arccos(1-2y^2)=2\arcsin y$,
\[
\varphi_s=2\arcsin y_s,\qquad y_s=\sqrt{\frac{s(s+1)}{k(k+1)}} .
\]
\emph{Lower bound on the gaps.} Since $\arcsin$ has derivative $\ge1$,
\[
\varphi_{s+1}-\varphi_s\ge2(y_{s+1}-y_s)
=\frac{2\bigl(\sqrt{(s+1)(s+2)}-\sqrt{s(s+1)}\bigr)}{\sqrt{k(k+1)}} .
\]
The numerator is at least $2$, because
\[
\sqrt{(s+1)(s+2)}-\sqrt{s(s+1)}=\frac{2(s+1)}{\sqrt{(s+1)(s+2)}+\sqrt{s(s+1)}}
\ge\frac{2(s+1)}{(s+\frac32)+(s+\frac12)}=1 .
\]
Hence every gap is at least $2/\sqrt{k(k+1)}$.

\emph{Upper bound on the gaps.} $\dth$ is at most the first gap,
$\varphi_1-\varphi_0=2\arcsin\sqrt{2/(k(k+1))}$.

\emph{Mirror separation.} The end nodes are $x_0=-1$ and $x_k=1$, so their
mirror images coincide with them and $\dsym=\dth$ (Lemma~\ref{lem:elem}(a)).

\emph{Costs.} Theorem~\ref{thm:dual_f} applies with
$f_c\le\max\bigl(128,2\pi\sqrt{k(k+1)}+2\bigr)$, the least even integer
$\ge4\pi/\dsym$, which gives the upper bound. Corollary~\ref{cor:decides}(a)
applied to the first gap, with $\sin(\varphi_1/2)=\sqrt{2/(k(k+1))}$, gives
$\sup_tN_{\rm q}\ge(1-\eps)\sqrt{k(k+1)/2}$.

\paragraph{(c) The time-evolution oracle (J4).} Since
$\lambda_s=2\mathcal T_s-k$ with $\mathcal T_s=s(s+1)/2$ and $\tau=\pi/2^r$, the phases are
\[
-\tau\lambda_s=\tau k-\frac{2\pi}{2^r}\,\mathcal T_s,\qquad 0\le s\le k<2^r .
\]
\emph{Upper bound.} By Lemma~\ref{lem:triangular} the $\mathcal T_s$ are distinct modulo
$2^r$, so the phases are distinct points of a common rotation of the $2^r$-th
roots of unity, and $\delta_\tau\ge2\pi/2^r$. Since $2^r$ is the least power of
two $\ge k+1$, $2^r<2(k+1)$, hence
\[
\delta_\tau>\frac\pi{k+1},\qquad \frac{4\pi}{\delta_\tau}\le2^{r+1}<4(k+1),
\]
and Proposition~\ref{prop:evol}(a) gives the upper bound.

\emph{Lower bound.} Any $k+1$ points on the circle contain a pair at distance
$\le2\pi/(k+1)$, so $\delta_\tau\le2\pi/(k+1)$, and Proposition~\ref{prop:evol}(b)
gives
\[
\sup_tN_{\rm q}\ge\frac{1-\eps}{\sin\frac\pi{k+1}}\ge(1-\eps)\frac{k+1}\pi .
\]
\hfill$\square$

\section{Details of the numerical examples}\label{app:numerics}

This appendix collects the details of the numerical examples whose figures
appear alongside the theory in the main text.

All experiments except E14(b) were recomputed in double precision with deterministic seeds. Lebesgue functions and interpolants are evaluated in
barycentric form \cite{ATAP}. Sup norms are located on every interval between
consecutive points of $\{-1\}\cup S\cup\{1\}$, \emph{end points included}, by a
grid followed by bounded Brent refinement (for Chebyshev and Gauss--Legendre
roots the maximum sits at $x=\pm1$, so grids excluding the end points
underestimate $\Lam$); they were cross-checked against the closed form
of Fact~\ref{fact:leb}(i) (agreement $10^{-12}$) and, for the equispaced case
$d=24$, against 60-digit arithmetic.

\paragraph{E1: Lebesgue constants.} Table~\ref{tab:leb} and Fig.~\ref{fig:leb}
confirm Fact~\ref{fact:leb}.

\begin{table*}[t]\centering\small
\begin{tabular}{@{}rcccccc@{}}
\toprule
$d$ & Chebyshev roots & Chebyshev extrema & Gauss--Legendre & equispaced & $\frac2\pi\ln d+1$ & Sch\"onhage\\
\midrule
8  & 2.2870 & 2.2022 & 4.5135 & $6.930\times10^{0}$ & 2.3238 & $5.33\times10^{0}$\\
16 & 2.7278 & 2.6867 & 6.9110 & $5.124\times10^{2}$ & 2.7651 & $4.89\times10^{2}$\\
24 & 2.9858 & 2.9587 & 8.7679 & $7.291\times10^{4}$ & 3.0232 & $7.23\times10^{4}$\\
32 & 3.1689 & 3.1487 & 10.3392 & $1.266\times10^{7}$ & 3.2064 & $1.27\times10^{7}$\\
40 & 3.3110 & 3.2948 & 11.7264 & $2.422\times10^{9}$ & 3.3484 & $2.45\times10^{9}$\\
\bottomrule
\end{tabular}
\caption{Lebesgue constants $\Lam$ (E1). The Chebyshev-root column equals the
closed form of Fact~\ref{fact:leb}(i); ``Sch\"onhage'' is
the asymptotic $2^d/[e(d-1)(\ln(d-1)+\gamma)]$ of Fact~\ref{fact:leb}(iii)
\cite{Turetskii40,Schonhage61,TW91}.}
\label{tab:leb}
\end{table*}

\emph{Roots of $T_d-c$.} The bound of Corollary~\ref{cor:cheb} for $T_d(H)=cI$
is loose, and a growth of type $\Lam\approx Cd/\sqrt{1-c^2}$ is not observed:
for $d=16$ one finds $\Lam=2.73,\,3.48,\,8.14,\,25.9,\,82.1$ at
$c=0,\,0.5,\,0.9,\,0.99,\,0.999$, diverging as $|c|\to1$ because the roots
collide in pairs. For $c=\pm1$ the interior roots are double and $\spec(H)$ lies
in at most $\lfloor d/2\rfloor+1$ distinct points, again with $\Lam=O(\log d)$:
for even $d$ these are the Chebyshev extrema of order $d/2$ ($c=1$) or the roots
of $T_{d/2}$ ($c=-1$); for odd $d$ we checked numerically
($\Lam=2.77,3.19,3.62$ for $d=17,33,65$).

\paragraph{E2: sup norm of the minimal-degree reduction.} For $d=24$
(Fig.~\ref{fig:supt}) the Chebyshev spectrum gives $\norm{q_t}_\infty\le1.945$ on
$t\in[0,120]$ and $1.717$ at $t=10^6$, below $\Lam=2.986$. For the equispaced
spectrum at $t_\star=36.128$,
$\norm{q_{t_\star}}_\infty=72\,908.97$ versus $\Lam=72\,909.73$, both attained at
$x=-0.97887$, in the first gap; the difference is $0.7645=2\ell_0(x)$, as
predicted by Proposition~\ref{prop:equi}. The scan $d=4,\dots,40$
(Fig.~\ref{fig:blowup}) confirms both bounds of \eqref{eq:blow}, the closed form
\eqref{eq:closed} and that the maximum of $\ell_S$ lies in an outermost gap for
every $d$.

\paragraph{E3: operator-level exactness.} $H=W\diag(\lambda)W^\dagger$ on
$N=256$ dimensions with Haar-random $W$ and random multiplicities; $q_t(H)$ is
evaluated by Clenshaw's recurrence and compared with $W\diag(e^{-it\lambda})W^\dagger$
(Table~\ref{tab:exact}). The residual scales like $\nu\cdot10^{-14}$, as expected
from rounding.

\begin{table}[t]\centering\small
\begin{tabular}{@{}lrrrrr@{}}
\toprule
spectrum & $d$ & $t$ & $\norm{q_t(H)-e^{-itH}}$ & $\nu=\sum_k|a_k|$ & $\norm{q_t}_\infty$\\
\midrule
Chebyshev & 16 & $10^2$ & $1.5\times10^{-13}$ & 4.35 & 1.89\\
Chebyshev & 16 & $10^6$ & $6.2\times10^{-14}$ & 4.40 & 1.43\\
Chebyshev & 16 & $10^8$ & $2.0\times10^{-13}$ & 5.19 & 2.13\\
equispaced & 16 & $10^4$ & $1.5\times10^{-14}$ & 4.37 & 1.00\\
equispaced & 16 & $10^6$ & $3.1\times10^{-12}$ & 103.2 & 58.9\\
equispaced & 16 & $t_\star=23.56$ & $3.4\times10^{-11}$ & 653.0 & 511.6\\
\bottomrule
\end{tabular}
\caption{Exactness of $e^{-itH}=q_t(H)$ (E3), $N=256$.}
\label{tab:exact}
\end{table}

\paragraph{E4: LCU norm.} For the Chebyshev spectrum with $d=24$, $\nu(t)\le6.292$
on $t\in[0,120]$, $\nu(10^6)=5.591$ and $\max\nu=6.405$ over $2\times10^4$ random
times in $[0,10^5]$, against the bound $\sqrt{2d-1}=6.856$ of
Remark~\ref{rem:lcu} (Fig.~\ref{fig:lcu}). For the equispaced spectrum
$\nu(t_\star)=93\,085$, i.e.\ single-shot success $\sim10^{-10}$.

\paragraph{E5: aliasing.} For equispaced $d=16$ the identity of
Proposition~\ref{prop:alias} holds to $1.6\times10^{-14}$, $1.5\times10^{-13}$,
$1.7\times10^{-12}$ and $1.1\times10^{-9}$ at $t=10^2,10^3,10^4,10^7$ (the growth
is the rounding of $t\lambda_j$), with $|b|=5.75,10.40,9.74,19.28\le\pi/\Delta=23.56$.
The Chebyshev truncation of $e^{-ibx}$ reaches $10^{-12}$ at degree $23,31,30,44$
respectively.

\paragraph{E6: positive-kernel approximants.} The test spectrum is the equispaced
set with $d=16$ jittered by up to $40\%$ of the spacing $h=2/15$,
$x_j=-1+jh+0.4h(2u_j-1)$ ($j=0,\dots,15$) with $u_j$ the first $16$ outputs of
\texttt{numpy.random.default\_rng(2026).random}, and the two end nodes clipped to
$\pm1$:
\[
\begin{aligned}
S=\{&-1,\ -0.851742595657,\ -0.736824703878,\ -0.613813277108,\ -0.482142151007,\\
&-0.302344720442,\ -0.156784657421,\ -0.101082326206,\ 0.082963712286,\ 0.178485628518,\\
&0.383142634684,\ 0.511450683791,\ 0.614492885775,\ 0.760291423688,\ 0.868283060941,\ 1\}.
\end{aligned}
\]
It has $\delta_S=0.0557$, $\dth=\dsym=0.0562$ and $\Lam=719$, and
$\norm{q_t}_\infty$ reaches $513$ for $t\in[0,60]$. The construction of Theorem~\ref{thm:kernel_f} gives
$\norm{q_m}_\infty\le1$ for every $m$ and node errors decaying like $1/m$, about
$0.3$ times the bound $\pi^2V/(2(m+2))$ (Fig.~\ref{fig:gap}). At $m=4096$ the error
is $0.82\times10^{-2}$ for $t=10^3$ ($V=20.1$) and $1.2\times10^{-2}$ for
$t=10^6$ ($V=33.7$); both velocities are below $\pi/\dth=55.9$. The
minimal-degree reductions have sup norm $264$ and $362$.

\paragraph{E7: phase velocity and lower bound.} Fig.~\ref{fig:vel} shows $V(S,t)$
and the lower bound of Corollary~\ref{cor:exp_lower}(2) (with $\eps=10^{-2}$) for three
spectra. Both grow like $t$ and saturate: $\sup_tV=\pi/\dth=24.0$, $36.1$, $55.9$
and the lower bound reaches $(1-\eps)/\sin(\dth/2)=15.1$, $22.8$, $35.2$ for the
Chebyshev ($d=24$), equispaced ($d=24$) and jittered ($d=16$) spectra.

\paragraph{E8: bands.} $H=H_0+\eta V$ with $\spec(H_0)$ on the $d=8$ Chebyshev
roots ($\Lam=2.287$), $N=256$, random multiplicities and a Haar-random
eigenbasis, and $V$ a random Hermitian (GUE) matrix normalised to $\norm V=1$
(seed 2026). Fig.~\ref{fig:routes} applies to $H$ the three polynomials built from
$\spec(H_0)$ alone, for $\eta=10^{-4},10^{-3},10^{-2}$ and $241$ times
log-spaced in $[10^{-1},10^5]$: (a)~the minimal-degree interpolant
$q_t=I_{S_0}[e^{-itx}]$ (degree $7$, $140$ queries); (b)~the dual-certificate
interpolant of Theorem~\ref{thm:dual_f} at the proven degree $f_c=128$
($512$ queries); (c)~the kernel approximant of Theorem~\ref{thm:kernel_f} of
degree $m=256$ ($1024$ queries), whose Chebyshev coefficients are those of the
$\theta$-affine interpolant of the node data (midpoint rule with $2^{14}$
points), damped by the Fej\'er--Korovkin factors $\rho_k$. Since $p(H)$ and
$e^{-itH}$ are functions of $H$, the operator-norm error is
$\max_i|p(\mu_i)-e^{-it\mu_i}|$ over the eigenvalues $\mu_i$ of $H$; the
operator-level and scalar errors coincide to $10^{-15}$. The bands have
half-width $0.385\,\eta$. The error of the minimal-degree route is far below the
bound for $t\lesssim d$ (there $q_t$ tracks $e^{-itx}$ between the nodes), grows
as $0.38\,\eta t$ for $t\gg d$ (log--log slope $1.000$) and saturates at $2$ when
$\eta t\gtrsim5$ (Fig.~\ref{fig:routes}(a)). The bounds of
Theorem~\ref{thm:band} hold throughout, with largest ratio error/bound between
$0.43$ and $0.49$ for the three routes. For the bounded reduction of
Theorem~\ref{thm:dual_f} (at $f_c=18$, just above the empirical threshold $f_c=16$, as well as at the
proven $f_c=128$) the derivative term is tiny, since the dual-certificate polynomial has
$p'(\lambda_j)=0$ at the nodes (the condition $q'(\psi)=0$ in
Fact~\ref{fact:dual}); the numerical band derivative is far smaller than the
Bernstein and Markov estimates (e.g.\ $0.09$ versus $92.5$ and $324$ at
$\eta=10^{-4}$), while the node error of the kernel approximant of
Theorem~\ref{thm:kernel_f} ($m=256$) is a floor of $0.002$--$0.05$ for $t\ge1$
(Fig.~\ref{fig:routes}(c)). Here $\dsym=\dth$, so $\hat\delta=\dsym$, and Fig.~\ref{fig:routes}(b) uses the polynomial without contraction.

\paragraph{Spin-chain example.} For $H_0=g(\frac1n\sum_jZ_j)$ with Chebyshev levels (the function $g$ places the $n+1$ levels of $\frac1n\sum_jZ_j$ at Chebyshev nodes, Sec.~\ref{sec:examples}) and $V\propto\sum X_jX_{j+1}+\sum Y_j$ on a periodic chain of $n=10$ sites, normalised to $\norm V=1$ (not shown): the
spectrum forms $d=11$ bands of half-width $\le\eta$ while the distinct-eigenvalue
count is $\sim600$ ($598$ for $\eta=10^{-2}$ and $540$ for $\eta=10^{-3}$, counting gaps above $10^{-12}$; an open chain gives $1024$); the error is exactly linear in $\eta$ (slope $1.00$) and in
$t$, confirming Theorem~\ref{thm:band}; and the cost is the fixed number of
Theorem~\ref{thm:min} ($200$ queries for $d=11$, $\Lam\approx2.5$).

\paragraph{E9: stability.} For 384 random perturbations $E$ ($d\in\{8,16,32,64\}$,
$\mu\in[0.1,0.99]$; dense, single-mode, top-heavy and decaying coefficient
profiles) all three statements of Theorem~\ref{thm:stab} hold. The derivative
bound (ii) and the separation bound (i) are attained up to factors $1.002$ and
$1.0000$, so they cannot be improved; the Lebesgue bound (iii) is loose, with
$\max\Lam/\text{bound}=0.24$. Fig.~\ref{fig:stab} shows $P=T_d+\mu T_{d'}$ for
$d=32$: $\Lam$ is smooth for all $\mu<1$ ($\Lam=5.57$ at $\mu=0.7$ for $d'=d/2$) and
grows like $(1-\mu)^{-1/2}$ as $\mu\to1$ when roots collide ($d'=0$, $d'=d/2$),
while for $d'=d-1$ it stays below $3.6$.

\paragraph{E10: degree--norm trade-off.} (a)~The profile $B_m(S_d,t_\star)$ for the
equispaced spectrum was computed by linear programming (real data; sup norm
re-evaluated on a $20\times$ finer grid). It collapses from $\Lam$ to within a few per cent of $1$ as $m$
goes from $d$ to about $\pi/\dth\approx\frac\pi2d$ (Fig.~\ref{fig:profile};
Table~\ref{tab:profile}). The cost proxy $mB_m$ is minimised near $m=\pi/\dth$,
where it is below the minimal-degree value by factors $3\times10^2$,
$4\times10^4$ and $8\times10^6$ for $d=16,24,32$. The lower bound
$B_m\ge1/\sin(m\dth/2)$ of Proposition~\ref{prop:half} holds for every $m$ (it is
loose at intermediate $m$). The decrease in $m$ need not be strict: symmetric
data and nodes can leave $B_m$ unchanged for several degrees (for $d=5$,
$B_5=B_4=1.667$).

\begin{table}[t]\centering\small
\begin{tabular}{@{}rrrrrrr@{}}
\toprule
$d$ & $\pi/\dth$ & $B_{d-1}$ & $B_m\!\le\!2$ & $B_m\!\le\!1.05$ & $\min mB_m$ & $(d{-}1)B_{d-1}$\\
\midrule
16 & 23.5 & $5.12\times10^{2}$ & 21 & 23 & 24.1 & $7.7\times10^{3}$\\
24 & 36.1 & $7.29\times10^{4}$ & 33 & 37 & 37.4 & $1.7\times10^{6}$\\
32 & 48.7 & $1.27\times10^{7}$ & 45 & 49 & 50.3 & $3.9\times10^{8}$\\
\bottomrule
\end{tabular}
\caption{E10(a): degree--norm profile of the equispaced spectrum at the resonant
time; columns 4--5 give the least degree $m$ with the stated $B_m$.}
\label{tab:profile}
\end{table}

(b)~The squared-Fej\'er construction of Fact~\ref{fact:dual} was implemented for six cases
(Table~\ref{tab:kernel}). At $f_c=4\pi/\dsym$ it always produces an exact
interpolant (node residual $\le8\times10^{-15}$) with sup norm $1$; in fact it
succeeds from $f_c\approx1.5$--$2\pi/\dsym$, well below the proven threshold.

\begin{table*}[t]\centering\small\begin{tabular}{@{}lrrrrr@{}}
\toprule
spectrum & $t$ & $\norm{q_t}_\infty$ & $\pi/\dsym$ & $f_c$ used & least ratio\\
\midrule
jittered, $d{=}16$ & $10^3$ & 264 & 55.9 & 224 & 1.5\\
jittered, $d{=}16$ & $10^6$ & 362 & 55.9 & 224 & 1.75\\
equispaced, $d{=}16$ & $t_\star$ & 512 & 23.5 & 96 & 1.5\\
equispaced, $d{=}24$ & $t_\star$ & $7.29\times10^4$ & 36.1 & 146 & 1.5\\
Chebyshev, $d{=}16$ & $10^3$ & 1.36 & 16.0 & 64 & 2.0\\
Chebyshev, $d{=}24$ & $10^6$ & 1.72 & 24.0 & 96 & 2.0\\
\bottomrule
\end{tabular}
\caption{E10(b): bounded exact interpolants from the squared-Fej\'er kernel.
$\norm{q_t}_\infty$ refers to the minimal-degree reduction; ``$f_c$ used'' is the
least even integer $\ge4\pi/\dsym$; ``least ratio'' is the smallest tested value of
$f_c\dsym/\pi$ for which the sup norm is $\le1$.}
\label{tab:kernel}
\end{table*}

(c)~Operator-level check. For the jittered spectrum at $t=10^6$ the polynomial
$p_t$ of degree $224$ has $\norm{p_t}_\infty=1$ (attained at the nodes) and
$\norm{p_t(H)-e^{-itH}}=4\times10^{-12}$ on a random $256$-dimensional $H$
(Clenshaw evaluation). The
minimal-degree reduction has degree $15$ and sup norm $362$; ordinary simulation
would need degree $\approx t$.

\paragraph{E11: encodings.} Tables~\ref{tab:alpha} and \ref{tab:johnson} and
Fig.~\ref{fig:encodings} were computed from the encoded spectra alone. All
Lebesgue constants of E11 were evaluated in the logarithmic domain (log-sum-exp
of $\log|\ell_j|$), which removes overflow; for the
Chebyshev roots the result agrees with Fact~\ref{fact:leb}(i) and for $d=24$
equispaced nodes with E1. The bounded-route
thresholds were measured with the squared-Fej\'er construction of
App.~\ref{app:proofs61}, scanning $f_c=r\pi/\dsym$ in steps $\Delta r=0.05$ and
accepting the least even $f_c$ whose sup norm, on a grid of $\ge32f_c$ points on
the circle, is $\le1+10^{-9}$ for every tested $t$; node residuals were
$\le2\times10^{-13}$. The proven cost $Q_{\rm bdd}$ uses $\hat\delta$ (Lemma~\ref{lem:transfer}), which equals $\dsym$ in both tables and in Fig.~\ref{fig:encodings} except in panel~(a) for $0<r<1.07\times10^{-3}$: there $\hat\delta=\delta^*=0.093$ and $Q_{\rm bdd}=544$, whereas $\dsym$ alone would give up to $1784$ queries (at $r=10^{-4}$). For $J(2k,k)$, the analytic bounds of
Proposition~\ref{prop:johnson} were checked against the computed gaps for
$k=2,\dots,128$ (e.g.\ $\dth(\mathrm{J3})\sqrt{k(k+1)}/2=1.034$ and $1.004$ at
$k=15$ and $128$), and the phases of (J4) at $\tau=\pi/2^r$ have separation exactly
$2\pi/2^r$ for every $k$ tested. At $k=15$ ($d=16$) this is the largest
separation that $16$ points on the circle can have; a grid search over
$\tau\in(0,\pi)$ finds it also at $\tau=15\pi/16$.

\paragraph{E12: the certificate.} Fig.~\ref{fig:cert} tests the certificate of
Sec.~\ref{sec:certify} on spectra whose nodes are known.

\emph{Panel (a).} Each spectrum is a set of nodes $\lambda_j$ with weights
$w_j=\operatorname{mult}(\lambda_j)/N$, affinely rescaled so that its hull is
$[-1,1]$ (as the criterion of Sec.~\ref{sec:certify} requires). Its exact
Chebyshev moments $\chi_k=\sum_jw_jT_k(\lambda_j)$, $k<2d$, are passed to the
modified-Chebyshev algorithm \cite{Gautschi04}, which returns
$(\alpha_k,\beta_k)_{k<d}$; the horizontal axis is the deviation
$\max_k\{|\alpha_k|,|\beta_k-\beta_k^{\rm arc}|\}$ from the arcsine values
$\alpha_k=0$, $\beta_1=\frac12$, $\beta_k=\frac14$, and the vertical axis is $\Lam$
computed directly from the nodes. The spectra are:
\begin{itemize}
\item \emph{Chebyshev}, \emph{Gauss--Legendre} and \emph{equispaced} nodes,
$d=24$, equal weights;
\item the \emph{Hamming graph} $H(16,2)$ (the $16$-dimensional hypercube):
eigenvalues $16-2j$ with multiplicities $\binom{16}j$, $j=0,\dots,16$, so $d=17$
equispaced nodes with binomial weights;
\item the \emph{Johnson graph} $J(30,15)$ of Sec.~\ref{sec:examples}: eigenvalues
$\lambda_j=225-j(31-j)$ with multiplicities $\binom{30}j-\binom{30}{j-1}$,
$j=0,\dots,15$, so $d=16$ nodes whose gaps $2(15-j)$ shrink linearly towards
the bottom of the spectrum, while the weights are smallest at the top (the
largest eigenvalue has relative weight $\binom{30}{15}^{-1}\approx6\times10^{-9}$);
\item the \emph{Petersen graph}: eigenvalues $3,1,-2$ with multiplicities
$1,5,4$, $d=3$;
\item a \emph{random} spectrum: $16$ nodes uniform on $[-1,1]$ (seed 2026), equal
weights.
\end{itemize}
The grey band is the one-parameter family
$x_j(s)=(1-s)\,x_j^{\rm Cheb}+s\,x_j^{\rm equi}$, $d=24$, $s\in[0,1]$ ($41$
values), from Chebyshev ($s=0$) to equispaced ($s=1$) nodes.
Table~\ref{tab:cert} lists the values. The Chebyshev point does not sit at zero
deviation because rescaling the hull of the Chebyshev roots to $[-1,1]$ moves
the nodes off the roots of $T_{24}$. The deviation separates the
well-conditioned spectra (Chebyshev and Gauss--Legendre, deviation
$\le5\times10^{-2}$, $\Lam<4$) from the ill-conditioned ones, but it saturates at
$O(1)$ while $\Lam$ ranges over six decades, and a small set such as the
Petersen spectrum ($d=3$) has a large deviation with small $\Lam$. It therefore
orders spectra coarsely; the quantitative measure is $\Lam$ computed from the
recovered nodes, which the same algorithm provides. The Golub--Welsch nodes
agree with the true ones to the accuracy in the last column: nodes of tiny
weight (Johnson) or with close neighbours (random) are recovered least
accurately.

\begin{table}[t]\centering\small
\begin{tabular}{@{}lrrrr@{}}
\toprule
spectrum & $d$ & deviation & $\Lam$ & node error\\
\midrule
Chebyshev & 24 & $2.2\times10^{-3}$ & 2.56 & $6\times10^{-16}$\\
Gauss--Legendre & 24 & $4.8\times10^{-2}$ & 3.89 & $7\times10^{-16}$\\
equispaced & 24 & 0.23 & $7.3\times10^{4}$ & $2\times10^{-7}$\\
Hamming $H(16,2)$ & 17 & 0.44 & 935 & $2\times10^{-11}$\\
Johnson $J(30,15)$ & 16 & 0.88 & $1.9\times10^{6}$ & $9\times10^{-5}$\\
Petersen & 3 & 0.60 & 1.45 & $2\times10^{-16}$\\
random & 16 & 0.59 & $9.9\times10^{5}$ & $4\times10^{-5}$\\
\bottomrule
\end{tabular}
\caption{E12: the spectra of Fig.~\ref{fig:cert}(a), with hull rescaled to
$[-1,1]$. ``Node error'' is the largest difference between the nodes recovered
from exact Chebyshev moments and the true nodes.}
\label{tab:cert}
\end{table}

\emph{Panel (b).} Chebyshev roots, $d=12$, equal weights. The Chebyshev moments
$\chi_k$ and the power moments $m_k=\sum_jw_j\lambda_j^k$ ($k<24$) are each
perturbed by independent Gaussian noise of standard deviation
$N_{\rm sh}^{-1/2}$, the shot noise of $N_{\rm sh}$ measurements, for
$N_{\rm sh}=10^4,\dots,10^{12}$; the plotted error is the median over $20$
draws of the largest node error. The Chebyshev route uses the modified-Chebyshev
and Golub--Welsch algorithms; the power route uses Prony's method \cite{Prony1795,PT14}, i.e.\ the
generalised eigenvalues of the Hankel pencil $([m_{i+j+1}],[m_{i+j}])_{i,j<d}$
(errors capped at $2$, the width of the interval). The Chebyshev route gives
$4.3\times10^{-3}$ at $N_{\rm sh}=10^4$ and $3.8\times10^{-7}$ at $10^{12}$,
proportional to $N_{\rm sh}^{-1/2}$ (dotted line); Prony's method gives
$0.33$--$0.37$ at every $N_{\rm sh}$, because the Hankel matrix has condition
number $7.2\times10^7$, so even noise $10^{-6}$ is amplified to $O(1)$.

\paragraph{E13: distance-regular Hamiltonians.} Fig.~\ref{fig:family} uses only
the $(D+1)\times(D+1)$ intersection matrices of Sec.~\ref{sec:examples}, never
the $N\times N$ adjacency matrix. For a distance-regular graph of diameter $D$
with intersection numbers $(b_i,a_i,c_i)$, the tridiagonal matrix $\widehat B$
with diagonal $a_i$, superdiagonal $b_i$ and subdiagonal $c_{i+1}$ has the $D+1$
distinct adjacency eigenvalues as its spectrum, and $(\widehat B^k)_{00}=\frac1N\tr A^k$.
All spectra are rescaled so that their hull is $[-1,1]$, i.e.\ to the tight
affine (walk) encoding; $\delta_S=\min_j\Delta\lambda_j$ and $\Lam$ refer to the
rescaled nodes, and $\Lam$ is evaluated in the logarithmic domain. The four
families are:
\begin{itemize}
\item \emph{Johnson graphs} $J(2k,k)$: vertices are the $k$-subsets of a
$2k$-set, adjacent when they share $k-1$ elements, i.e.\ the XY hopping
Hamiltonian on $n=2k$ qubits at half filling. $D=k$, $b_i=(k-i)^2$, $c_i=i^2$,
$a_i=k^2-b_i-c_i$; the eigenvalues $k^2-j(2k+1-j)$, $j=0,\dots,k$, have gaps
$2k-2j$, so after rescaling $1/\delta_S=k(k+1)/4$ exactly, while the
nodes crowd at the bottom of the spectrum and $\Lam$ grows exponentially;
\item \emph{Hamming graphs} $H(D,2)$, the $D$-dimensional hypercubes: $b_i=D-i$,
$c_i=i$, $a_i=0$; eigenvalues $D-2j$, $j=0,\dots,D$, equispaced, so
$1/\delta_S=D/2$ and $\Lam$ is that of $D+1$ equispaced nodes;
\item \emph{cycles} $C_n$, $n$ odd ($D=(n-1)/2$): $b_0=2$, $b_i=c_i=1$
otherwise, $a_i=0$ except $a_D=1$; eigenvalues $2\cos(2\pi j/n)$,
$j=0,\dots,D$, nearly equally spaced in $\theta=\arccos x$ like the Chebyshev
extrema, so $\Lam=O(\log n)$, but the gap at the top of the spectrum is
$2-2\cos(2\pi/n)=\Theta(n^{-2})$, so $1/\delta_S=\Theta(n^2)$;
\item the \emph{Petersen graph} ($D=2$, intersection array $\{3,2;1,1\}$):
eigenvalues $3,1,-2$.
\end{itemize}
\emph{Panel (a)}: $J(2k,k)$ for $k=2,\dots,20$ ($n=4,\dots,40$, $d=k+1$); the
eigenvalues are computed from $\widehat B$, and the curves are $d\Lam$, the
prefactor of the minimal-degree route, $1/\delta_S$, that of the gap route, and the
Hilbert-space dimension $\binom{n}{n/2}$ of the half-filling sector. At $n=30$
they are $3.1\times10^7$, $60$ and $1.6\times10^8$; at $n=40$, $2.5\times10^{10}$,
$105$ and $1.4\times10^{11}$: $d\Lam$ follows the dimension, whereas
$1/\delta_S$ is quadratic in $n$. The certificate itself was also run: the
moments $\chi_q=(T_q(\widehat B'))_{00}$, $q<2d$, of the rescaled matrix
$\widehat B'$ were computed by the three-term recurrence and passed to the
modified-Chebyshev and Golub--Welsch algorithms. The recovered eigenvalues match
to $5\times10^{-10}$ for $d\le12$, to $6\times10^{-6}$ at $d=16$ and only to
$0.2$ at $d=21$, because the relative weight $\binom{2k}{k}^{-1}$ of the extreme
eigenvalue falls below the rounding error of the moments; in exact or
extended-precision arithmetic, which a $(k+1)\times(k+1)$ matrix permits, this
limitation disappears. \emph{Panel (b)}: $\Lam$ against $1/\delta_S$ for
$J(2k,k)$ with $k=2,\dots,15$ ($\Lam$ from $1.67$ to $1.9\times10^6$, $1/\delta_S$
from $1.5$ to $60$), $H(D,2)$ with $D=2,\dots,16$ ($\Lam$ from $1.25$ to $935$,
$1/\delta_S$ from $1$ to $8$), $C_n$ with $n=5,7,\dots,41$ ($\Lam$ from $1.5$ to
$2.9$, $1/\delta_S$ from $1.3$ to $85$) and the Petersen graph ($\Lam=1.45$,
$1/\delta_S=1.25$). The two routes are complementary: for cycles the
minimal-degree route is cheap and the gap route expensive, for Hamming and
Johnson graphs the reverse, and the certificate reports whichever is cheaper.

\paragraph{E14: circuit simulations of the query counts.} The circuits of
Fact~\ref{fact:qsvt}, Fact~\ref{fact:oaa} and Proposition~\ref{prop:sym} were
assembled gate by gate, with computed rotation angles, for a general
(non-Hermitian) and for a Hermitian $U_H$, on registers of total dimension at
most $64$; a counter was incremented at every gate that contains $U_H$ or
$U_H^\dagger$. The results hold for the sizes simulated and not beyond.
(a)~Fact~\ref{fact:qsvt}: the bounded route ($d=4,5$; $f_c=16,20$), the
minimal-degree route, normalised by $\norm{q_t}_\infty\le2$ and amplified with $k=1$ ($d=4,6,8$), the kernel route ($d=4$,
$m=20$), Jacobi--Anger truncations ($r=5,7$) and the time-evolution oracle
($f_c=16,20$). In all $21$ circuits the counts are $4m$, $(2k+1)\cdot4(d-1)$ and,
for the oracle, $2f_c$ (half of the first two for a Hermitian $U_H$), and the
block is within $3\times10^{-13}$ of the polynomial.
(b)~Proposition~\ref{prop:sym}: Jacobi--Anger truncations with odd
$r=5,\dots,13$ ($10$ circuits, counts $2(r+2)$ and $r+2$, block within
$3\times10^{-13}$ of the truncation); minimal-degree interpolants of $e^{-itx}$
on the Chebyshev roots with $d=4,5,6,8$, with $10,14,14,18$ queries per use and
$30,42,42,54$ after amplification with $k=1$ (circuit error
$\le2\times10^{-13}$); and the certificate of Theorem~\ref{thm:dual_f} in six cases
(symmetric spectra with $d=4,5,6$, $f_c$ between $16$ and $32$), with $38$ to
$70$ queries against $64$ to $128$ for Fact~\ref{fact:qsvt} and blocks within
$3\times10^{-14}$ of the implemented polynomial, which is the certificate multiplied by $1-2\times10^{-12}$ so that $1-|q|^2$ has no zero on the unit circle ($12$ circuits). For this last
group the completing polynomials and the rotation angles were computed with
$150$ to $300$ decimal digits: in double precision the angle recurrence returned
errors between $10^{-6}$ and $10^{-2}$ for the same polynomials, whereas double
precision was sufficient in~(a) and in the other cases of~(b). No circuit was
simulated at the proven floor $f_c=128$.

\paragraph{Methods.} All experiments except E14(b) use double precision. Lebesgue functions
and interpolants are evaluated in barycentric form \cite{ATAP} on every interval
of $\{-1\}\cup S\cup\{1\}$, with Brent refinement, and in the logarithmic domain
when $\Lam$ is large (E11); matrix polynomials are evaluated by Clenshaw's
recurrence, and perturbed Hamiltonians are diagonalised exactly (E8). The
degree--norm profile is a linear programme (E10(a)).
\paragraph{Code availability.} The MATLAB scripts that produce every figure
of this paper, and print the numbers quoted in E1, E2, E4, E6--E9, E10(a) and
E11--E13, are available at \url{https://github.com/XabierGutierrez/eigenphase_geometry}, whose
\texttt{README.md} describes each script. They run in MATLAB (R2020a or later)
or GNU Octave (7 or later) and use fixed seeds (2026); the jittered spectrum of
E6, E7 and E10 is hard-coded, since the random number generators of MATLAB and
Octave differ, and is listed in E6.

\end{document}